\documentclass[pdflatex,sn-mathphys-num]{sn-jnl}

\usepackage{graphicx}%
\usepackage{multirow}%
\usepackage{amsmath,amssymb,amsfonts}%
\usepackage{amsthm}%
\usepackage{mathrsfs}%
\usepackage[title]{appendix}%
\usepackage{xcolor}%
\usepackage{textcomp}%
\usepackage{manyfoot}%
\usepackage{booktabs}%
\usepackage{subcaption}%
\usepackage{algorithm}%
\usepackage{algorithmicx}%
\usepackage{algpseudocode}%
\usepackage{listings}%
\usepackage{float}   
\usepackage{caption}
\theoremstyle{thmstyleone}%
\theoremstyle{thmstyletwo}%

\theoremstyle{thmstylethree}%

\begin{document}

\title[Article Title]{Probing the Density-Dependent MIT Bag Model in Hybrid Stars: Structural, Rotational, and Oscillation Signatures}


\author[1]{\fnm{Monmoy} \sur{Molla}}\email{monmoy.phys.rs@aliah.ac.in}

\author*[2]{\fnm{Mehedi} \sur{Kalam}}\email{mehedikalam.phys@aliah.ac.in}

\author[3]{\fnm{Masum} \sur{Murshid}}\email{masum.murshid@wbcte.ac.in}

\affil[1,2,3]{\orgdiv{Department of Physics}, \orgname{Aliah University}, \orgaddress{\street{Action Area IIA/27, New Town}, \city{Kolkata}, \postcode{700160}, \state{West Bengal}, \country{India}}}



\abstract{We study how a density-dependent MIT bag pressure in the quark phase imprints on the observable properties of hybrid stars (HSs). The hadronic sector is described by the stiff MPA1 equation of state (EoS) and the hadron--quark transition is implemented via a Maxwell construction. Varying the asymptotic bag parameter, the vacuum shift, and  the Gaussian decay parameter controlling the density dependence, we compute stellar sequences and confront them with current constraints from $2\,M_{\odot}$ pulsars, GW170817 tidal-deformability bounds, and NICER mass--radius credible regions. Beyond static structure (mass--radius relation, compactness, tidal Love number and tidal deformability), we analyze slow-rotation observables (moment of inertia, angular momentum, observed angular frequency) and the dynamical response through the fundamental radial mode and the quadrupolar non-radial $f$-mode. We find that the bag-model parameters primarily act by shifting the deconfinement onset and modifying the stiffness of the post-transition branch, producing characteristic plateaus and extrema in rotational quantities around the transition and a pronounced post-transition enhancement in the squared fundamental radial frequency before it vanishes at the maximum mass. These correlated trends highlight which measurements are most sensitive to the presence and growth of a quark core in density-dependent bag-model HSs.}




\maketitle

\section{Introduction}\label{sec:1}

Compact stars like neutron stars (NSs) or hybrid stars (HSs) provide a unique environment to study cold matter at densities several times the nuclear saturation value, $\rho_0 \simeq 0.16\ \mathrm{fm^{-3}}$. Such conditions are beyond the reach of terrestrial experiments and lattice QCD calculations~\cite{Lattimer2004,Lattimer2007,Oertel2017,Baym2018}.
The composition of their inner core is still uncertain. In addition to nucleons, hyperons and $\Delta$ baryons could emerge, and at sufficiently high densities a deconfinement transition may transform hadronic matter into quark matter, leading to HSs~\cite{Glendenning2000,Weber2005,Alford2008}. During the last decade, astrophysical data have increasingly constrained this framework. The measured masses of PSR J0348+0432, PSR J1614$-$2230, and PSR J0740+6620 imply that the NS equation of state (EoS) must support a maximum mass ($M_{max}$) of at least $2\,M_{\odot}$~\cite{Demorest2010,Antoniadis2013,Cromartie2020,Fonseca2021}. The GW170817 gravitational-wave (GW) observation constrained the dimensionless tidal deformability ($\Lambda$) of a $1.4\,M_{\odot}$ NS to $70\lesssim\Lambda_{1.4}\lesssim580$~\cite{Abbott2017,Abbott2018,Abbott2019}, thereby placing limits on its radius~\cite{Annala2018,Most2018}. NICER X-ray timing observations of PSR J0030+0451 and PSR J0740+6620 infer radii of roughly $12$--$13$ km, with uncertainties of about $1$--$1.3$ km~\cite{Riley2019,Miller2019,Riley2021,Miller2021}. Taken together, these constraints still allow for a first-order phase transition, provided that the quark-matter phase is sufficiently stiff to sustain a $2\,M_{\odot}$ star. This has motivated numerous investigations of HS and twin-star scenarios~\cite{Alford2013,Christian2018,Blaschke2021,Huth2022}.

The MIT bag model~\cite{Chodos1974,Farhi1984} provides a minimal description of deconfined quark matter, where the bag constant $B$ represents the energy-density difference between the perturbative and the true QCD vacuum. It is commonly treated as a free parameter, although this vacuum difference---and thus $B$---is expected to disappear in the asymptotically free regime.
Burgio et al.~\cite{Burgio2002a,Burgio2002b} therefore introduced a Gaussian density dependence,
$B(\rho)\,=\,B_{as}\,+(B_0-B_{as})\,\exp[-\beta(\rho/\rho_0)^2]$,
defined by an asymptotic value $B_{as}$, a zero-density value $B_0$, and a decay parameter $\beta$. Sen et al.~\cite{Sen2021} coupled this parametrization to an effective chiral hadronic model and showed that a density-dependent bag constant affects both the maximum mass and the stellar stability. Subsequent studies by the same group used this bag model to investigate twin stars, the I--Love--$Q$ relations, and the stability of strange quark stars~\cite{Sen2022,Sen2022b,Pal2023}. Podder et al.~\cite{Podder2024} subsequently constrained $(B_{as},\Delta B,\beta)$, with $\Delta B=B_0-B_{as}$, using NICER measurements of PSR J0030+0451 together with the GW170817 tidal-deformability bound and the massive-pulsar constraint. They found that, within this bag-model setup, strange quark stars cannot satisfy all constraints, while HSs based on the NL3$\omega\rho$6 hadronic EoS are compatible only in a narrow region, $B_{as}\simeq 10\, MeVfm^{-3}$, $\beta\simeq0.2$, and $550\lesssim\Delta B\lesssim850\, MeVfm^{-3}$.

Two issues remain unaddressed. First, the constraints of Ref.~\cite{Podder2024} were obtained for one rather soft hadronic EoS. Second, the analysis was limited to static properties. Quark cores are also expected to affect observables relevant for future measurements, such as the moment of inertia and angular momentum of slowly rotating stars~\cite{Hartle1967,Lattimer2005,Yagi2013}, as well as the oscillation spectrum probed by inspiral and post-merger gravitational-wave signals~\cite{Kokkotas1999,Andersson1998,Lau2010,Wen2019,Pratten2020}. In particular, the fundamental radial mode provides a sensitive indicator of stability and goes to zero at the maximum mass~\cite{Chandrasekhar1964,Gondek1997}, while the fundamental non-radial mode is correlated with the tidal deformability~\cite{Lau2010,Chan2014}. Pretel et al.~\cite{pretel2026structure} recently computed these modes for NSs admixed with dark energy, providing a useful template for extending oscillation analyses to stars containing an additional component. For HSs with sharp interfaces, the oscillation properties depend on the response of the phase boundary~\cite{Pereira2018,Sotani2011,Kumar2024}, making them a valuable complement to static constraints.
In this work we tackle both points. We couple the stiff MPA1 hadronic EoS to the density-dependent bag model and implement the phase transition via a Maxwell construction, as expected when the surface tension is large~\cite{maruyama2007hadron}. We consider eight parameter choices designed to disentangle the roles of $B_{as}$, $\Delta B$, and $\beta$. We compute (i) mass--radius curves together with the tidal deformability, Love number, and compactness, (ii) the moment of inertia, angular momentum, and angular velocity in the slow-rotation regime, and (iii) the fundamental radial and $\ell=2$ non-radial oscillation modes across the onset of a quark core. The results are compared with massive pulsar observation, GW170817 and NICER constraints. In an appendix we test the robustness of the observed trends by repeating the analysis with the softer FSU2R EoS~\cite{Tolos2017}.

The paper is organized as follows. In Sec.~\ref{sec:2} we describe the hadronic EoS, the density-dependent MIT bag model, and the phase-transition construction. Sec.~\ref{sec:3} presents the methodology for computing the stellar structure, the tidal deformability, the slowly rotating configurations, and the radial and non-radial oscillation modes. Sec.~\ref{sec:4} presents the results and discussion, and we summarize and conclude in Sec.~\ref{sec:Conclusions}. A robustness check using the softer FSU2R hadronic EoS is provided in Appendix~\ref{app:fsu2r}. Throughout the paper, we use units with $G=c=1$ and $\hbar c=197.327\ \mathrm{MeV\,fm}$.

\section{Equation of state of hybrid star matter}\label{sec:2}
\subsection{Pure hadronic phase}\label{sec:2.1}
To construct the EoS for hybrid-star matter (HSM), we take the hadronic phase to consist of $\beta$-equilibrated matter described within the relativistic Brueckner--Hartree--Fock (RBHF) framework~\cite{muther1987nuclear}, namely the MPA1 model. In this approach, the nucleon--nucleon interaction is mediated by $\pi$- and $\rho$-meson exchange. This stiff hadronic EoS yields NSs with a maximum mass $M_{\max}\simeq 2.4\,M_{\odot}$, a canonical radius $R_{1.4}\simeq 12.6\,\mathrm{km}$, and a tidal deformability $\Lambda_{1.4}\simeq 516$, consistent with the current observational bounds discussed in Sec.~\ref{sec:1}. Theory indicates that, at the high densities expected in compact-star interiors, hyperons could appear, which would typically soften the EoS and lower the maximum supported stellar mass~\cite{Glendenning2000}. However, in this study, following Refs.~\cite{bozzola2019maximum,liu2022symmetry}, we neglect hyperonic degrees of freedom in the hadronic phase. This choice is motivated by the current lack of conclusive experimental or observational evidence for hyperons in NS cores. For the quark phase, we employ the density-dependent  MIT bag model, as described in Sec.~\ref{sec:2.2}.

\subsection{Pure quark phase and hadron quark phase transition}\label{sec:2.2}

In the deconfined phase, we model matter with the MIT bag model~\cite{Chodos1974}, consisting of $u$, $d$, and $s$ quarks in $\beta$-equilibrium with electrons. The masses of the $u$ and $d$ quarks are much smaller than the strange-quark mass ($m_s \simeq 95\,\mathrm{MeV}$) ~\cite{yao2006review,nakazato2008astrophysical}. In the simplest version of the model, quarks are deconfined from hadrons but move freely only inside a finite region of space (the ``bag''). The bag constant $B$ encodes this confinement and sets an effective pressure, which can be interpreted as the difference in energy density between the true QCD vacuum and the perturbative vacuum~\cite{Burgio2002a,Burgio2002b}. It is commonly assumed to be density independent, and its numerical value is crucial in setting the bulk properties of both HSs and strange quark stars. Previous studies~\cite{steiner2000quark,BUBALLA2005205,Baym2018} typically quote $B^{1/4}\sim (100\text{--}300)\,\mathrm{MeV}$, whereas lattice-QCD calculations suggest $B^{1/4}\sim 210\,\mathrm{MeV}$~\cite{benhar2005stability}. Using the GW170817 constraints, Ref.~\cite{zhou2018constraints} inferred, within an MIT-bag-model description of self-bound quark stars, $B^{1/4}=(134.1\text{--}141.4)\,\mathrm{MeV}$ for a low-spin prior, and $B^{1/4}=(126.1\text{--}141.4)\,\mathrm{MeV}$ for a high-spin prior. Refs.~\cite{nandi2018constraining,rather2020constraining,nandi2021finding} likewise reported comparable upper limits on $B^{1/4}$ for hybrid stars, using several standard hadronic models to describe the hadronic phase. It is well known that increasing the bag constant shifts the deconfinement onset to higher
density and shortens the hybrid branch ~\cite{logoteta2012quark,yudin2014special,li2015massive,sen2019effects}.

As noted in Sec.~\ref{sec:1}, in this work we adopt a density-dependent bag pressure, following the prescription of Refs.~\cite{Burgio2002a,Burgio2002b}. The density dependence mimics the expected restoration of the perturbative vacuum as the density increases towards the core of the HS. The density-dependent bag pressure $B(\rho)$ gains finite values $B_0$ at $\rho=0$ and approaches $B_{as}$ in the asymptotic high-density limit. The density dependence of $B$ is modeled by a Gaussian distribution expressed in terms of $B_0$ and $B_{as}$ \cite{Burgio2002a,Burgio2002b}:
\begin{equation}
B(\rho) = B_{as} + (B_0 - B_{as})\exp\left[-\beta(\rho/\rho_0)^2\right]
\label{eq:1}
\end{equation}
where $\beta$ governs how rapidly $B(\rho)$ decreases as the density $\rho$ increases. $\rho_0$ is nuclear saturation density.This Gaussian parametrization of the density-dependent bag pressure captures the asymptotic behavior of quark matter at the high densities characteristic of hybrid-star cores. We consider the amplitude of the second term of RHS of equation (\ref{eq:1}) as $\Delta B\,=\,B_{0}\,-B_{as}$ . 

We aim to demonstrate the influence of the three parameters  ($B_{as}$, $\Delta B$ and $\beta$) on the structural, rotational, and oscillation properties of hybrid stars, in light of current observational constraints. In particular, we focus on the maximum mass $M_{max}$, the radius $R_{1.4}$, and the tidal deformability $\Lambda_{1.4}$ of a $1.4\,M_{\odot}$ compact star. Since we focus on how the three parameters ($B_{as}$, $\Delta B$ and $\beta$) governing the density dependence of the bag pressure affect these observables, we do not include additional effects such as perturbative corrections, repulsive quark interactions, or gluon-exchange contributions. In addition, various studies have highlighted that the impact of perturbative corrections to quark-matter interactions on the properties of compact stars can equivalently be captured by adjusting the bag constant \cite{Glendenning2000}.

 Within the MIT bag model, the quark-matter energy density and pressure are written as \cite{Glendenning2000}
\begin{equation}
\varepsilon_{QM} = B(\rho) + \sum_f \frac{3}{4\pi^2}\left[\mu_f k_f\left(\mu_f^2 - \frac{1}{2}m_f^2\right) - \frac{1}{2}m_f^4 \ln\left(\frac{\mu_f + k_f}{m_f}\right)\right],
\label{eq:2}
\end{equation}
and
\begin{equation}
P_{QM} = -B(\rho) + \sum_f \frac{1}{4\pi^2}\left[\mu_f k_f\left(\mu_f^2 - \frac{5}{2}m_f^2\right) + \frac{3}{2}m_f^4 \ln\left(\frac{\mu_f + k_f}{m_f}\right)\right],
\label{eq:3}
\end{equation}
where the chemical potential for each flavor is
\begin{equation}
\mu_f = (k_f^2 + m_f^2)^{1/2},
\label{eq:4}
\end{equation}
and the total baryon number density is
\begin{equation}
\rho = \sum_f \frac{k_f^3}{3\pi^2}.
\label{eq:5}
\end{equation}
Here $f=u,d,s$ labels the quark flavors; charge neutrality and $\beta$-equilibrium are imposed to determine the corresponding number densities.

In this work, we model the hadron--quark first-order phase transition using the Maxwell construction (MC), assuming a sufficiently large surface tension at the interface \cite{maruyama2007hadron}. Accordingly, we impose the Maxwell condition of local charge neutrality, i.e., each phase is required to be separately charge neutral \cite{sen2019effects,lenzi2012hybrid,logoteta2012quark,gomes2019constraining,ferreira2020neutron}. The transition point is obtained by requiring equality of the pressure and baryon chemical potential in the two phases. This condition typically produces a discontinuous jump in the energy density and baryon number density across the transition.

\section{Theoretical Formalism}\label{sec:3}
\subsection{Hydrostatic Configuration}\label{sec:3.1}
The line element for a static, spherically symmetric spacetime can be written as
\begin{equation}
ds^2= -e^{\nu(r)}dt^2 + e^{\lambda(r)}dr^2 + r^2 d\theta^2 + r^2\sin^2{\theta}\,d\phi^2,
\label{eq:6}
\end{equation}
from which one obtains the stellar structure equations for non-rotating NSs/HSs, namely the Tolman--Oppenheimer--Volkoff (TOV) equation \citep{OV1939}:
\begin{equation}
\frac{dp}{dr}=- \frac{M(r)+4\pi r^3 p(r)}{r^2 \left(1-\frac{2M(r)}{r}\right)}\left[\epsilon(r) + p(r)\right].
\label{eq:7}
\end{equation}
The corresponding mass-continuity equation, describing how the enclosed mass grows with radius, is
\begin{equation}
 \frac{dM}{dr}=4\pi r^2 \epsilon(r).
 \label{eq:8}
\end{equation}
Here $M(r)$ denotes the gravitational mass enclosed within radius $r$, and $\epsilon(r)$ is the energy density at $r$; the metric function $\lambda(r)$ is related to $M(r)$ via $e^{-\lambda(r)}=1-\frac{2M(r)}{r}$. The radial derivative of $\nu(r)$ is given by
\begin{equation}
\frac{d\nu}{dr}=\frac{2\left(M(r)+4\pi p(r)r^3\right)}{r^2 \left(1-\frac{2M(r)}{r}\right)}.
\label{eq:9}
\end{equation}
The boundary conditions at the stellar center are $M(0)=0$ and $\epsilon(0)=\epsilon_c$, where $\epsilon_c$ is the central energy density.In the figures we quote the corresponding central mass density $\rho_c=\varepsilon_c/c^2$ in $\mathrm{g\,cm^{-3}}$. At the surface $r=R$, the pressure vanishes, $p(R)=0$, and the metric satisfies $e^{\nu(R)}=1-\frac{2M}{R}$, with $M=M(R)$ the total gravitational mass. Solving Eqs.~(\ref{eq:7})--(\ref{eq:8}) for a given hybrid EoS yields the static stellar properties, in particular the gravitational mass $M$ and radius $R$.

\subsection{Tidal deformability and tidal Love number}\label{sec:3.2}

One of the most important astrophysical probes of HSs is based on their tidal response in compact binaries. The external tidal field generated by the companion induces a deformation of the star, producing an induced quadrupole moment characterized by the tidal deformability $\lambda$. It is defined as the (linear) ratio between the induced mass quadrupole moment tensor $Q_{ij}$ and the applied external tidal field tensor $\epsilon_{ij}$:
\begin{equation}
\lambda=-\frac{Q_{ij}}{\epsilon_{ij}}.
\label{eq:10}
\end{equation}
For non-rotating stars, the computation of $\lambda$ and the associated Love number has been discussed extensively in the literature \citep{hinderer2008tidal,damour2009relativistic,postnikov2010tidal}. The quadrupolar tidal Love number $k_2$ can be written as
\begin{align}
k_2 &= \frac{8}{5} C^5 (1-2C)^2 \left[2 - y_R + 2C (y_R - 1)\right] \times \Bigg[ \notag \\
&\quad 2C \left( 6 - 3y_R + 3C (5y_R - 8) \right) \notag \\
&\quad + 4C^3 \left( 13 - 11y_R + C(3y_R - 2) + 2C^2 (1 + y_R) \right) \notag \\
&\quad + 3 (1-2C)^2 \left( 2 - y_R + 2C (y_R - 1) \right) \log(1 - 2C) \Bigg]^{-1},
\label{eq:11}
\end{align}
where $C = M/R$ is the stellar compactness and $y_R \equiv y(r)\vert_{r=R}$ with
$y(r)= r H'(r)/H(r)$. The function $H(r)$ satisfies the differential equation
\begin{equation}
H^{\prime\prime}(r)+H^{\prime}(r)F(r)+H(r)Q(r)=0,
\label{eq:12}
\end{equation}
with
\begin{equation}
F(r)=\frac{2}{r}+e^{\lambda(r)}\left(\frac{2M(r)}{r^2}+4\pi r\,[p(r)-\epsilon(r)]\right),
\label{eq:13}
\end{equation}
and
\begin{equation}
Q(r)=-\frac{6e^{\lambda(r)}}{r^2}+4\pi e^{\lambda(r)}\left(5\epsilon(r)+9p(r)+\frac{\epsilon(r)+p(r)}{dp/d\epsilon}\right)-\left(\nu'(r)\right)^2.
\label{eq:14}
\end{equation}
Here primes denote derivatives with respect to $r$, and the metric function $\lambda(r)$ is given by
\begin{equation}
e^{\lambda(r)}=\left(1-\frac{2M(r)}{r}\right)^{-1}.
\label{eq:15}
\end{equation}
In terms of $y(r)$, Eq.~(\ref{eq:12}) can be recast as
\begin{equation}
\begin{aligned}
    r y'(r) + y^2(r) &+ y(r) e^{\lambda(r)} \bigl[ 1 + 4 \pi r^2 (p(r) - \epsilon(r)) \bigr]
    + r^2 Q(r) = 0,
\end{aligned}
\label{eq:16}
\end{equation}
with the regularity condition $y(0)=2$. By solving the perturbation equations in the interior and exterior regions and matching the solutions at the stellar surface, one obtains the Love number $k_2$ in Eq.~(\ref{eq:11}). Since $\epsilon_{ij}$ has units of inverse length squared while $Q_{ij}$ has units of length cubed \citep{poisson2014gravity}, the tidal deformability can be expressed as
\begin{equation}
    \lambda=\frac{2}{3}k_{2}R^5,
\label{eq:17}
\end{equation}
where $R$ is the stellar radius. It is also common to use the dimensionless tidal deformability
\begin{equation}
\Lambda \equiv \frac{\lambda}{M_{}^5}
=\frac{2}{3}k_2\frac{R^5}{M_{}^5}
=\frac{2}{3}k_2C^{-5},
\label{eq:18}
\end{equation}
where $C=M/R$ and $M$ is the total gravitational mass of the star.
\subsection{Slow rotation}\label{sec:3.3}
Working to linear order in the rotation rate~\cite{Hartle1967,Hartle1968}, we introduce the frame-dragging combination $\bar\omega(r)\equiv\Omega-\omega(r)$ and the auxiliary angular-momentum function
$J(r)\equiv \tfrac16 r^4 j\, d\bar\omega/dr$, where $j=e^{-\frac{\nu(r)}{2}}\sqrt{1-2M(r)/r}$.These quantities satisfy
\begin{equation}
\frac{dJ}{dr}=\frac{8\pi}{3}\,r^4(\varepsilon+P)\,\frac{e^{-\frac{\nu(r)}{2}}}{\sqrt{1-2M(r)/r}}\,\bar\omega,\qquad
\frac{d\bar\omega}{dr}=\frac{6\,e^{\frac{\nu(r)}{2}}}{r^4\sqrt{1-2M(r)/r}}\,J,
\label{eq:19}
\end{equation}
and are integrated outward alongside the TOV equations.
Since the equations are linear, we may choose an arbitrary normalization and set $\bar\omega(0)=10~\mathrm{rad\,s^{-1}}$. Integrating to the surface then yields the total angular momentum $J=J(R)$, as well as the angular velocity measured at infinity,
$\omega_{\rm obs}\equiv\Omega=\bar\omega(R)+2J/R^3$. The moment of inertia is given by $I=J/\Omega$. The moment of inertia $I$ is independent of the specific choice of $\bar\omega(0)$, whereas $J$ and $\omega_{\rm obs}$ scale with this normalization. Therefore, the absolute values of $J$ and $\omega_{\rm obs}$ correspond to the adopted value of $\bar\omega(0)$ and only their relative trends are
physically meaningful. Across the quark interface, both $J$ and $\bar\omega$ remain continuous.

\subsection{Radial and non-radial oscillations}\label{sec:3.4}
\subsubsection{Non-radial oscillations}\label{sec:3.4.1}
Within the Cowling approximation~\cite{Sotani2011}, computing non-radial oscillation frequencies---especially the fundamental ($f$) mode---is particularly important, since this mode is tightly linked to the bulk properties of compact stars~\cite{Andersson1998,Lau2010,Chan2014,Pretel_2024} while remaining largely unaffected by the gravitational perturbations omitted in the approximation. Moreover, the $f$-mode typically dominates the gravitational-wave (GW) emission during dynamical processes, which makes it a promising candidate for observational detection. Consequently, even within the simplified Cowling framework, analyzing the fundamental mode can still provide meaningful information about the stellar interior and the EoS of ultra-dense matter, offering a practical bridge between theoretical modeling and astrophysical observations. This motivates us to investigate non-radial oscillations in our  work and to assess how various parameters of the Bag model ($B_{as}$, $\Delta B$, $\beta$) affect the fundamental non-radial oscillation frequency, $f_{\mathrm{fnr}}$, i.e., the lowest-order non-radial mode, which is node-free.
In the Cowling approximation, nonradial perturbations of relativistic compact stars are governed by the coupled first-order differential equations~\cite{Sotani2011,10.1093/mnras/stae834,zhang2024radial}
\begin{align}
\frac{dW}{dr} &= \frac{1}{v_s^{2}}\left[\frac{\omega_{nr}^{2}\,r^{2}V}{e^{2\Phi-\Psi}}+\Phi' W\right]-\ell(\ell+1)e^{\Psi}V, \label{eq:20}\\
\frac{dV}{dr} &= 2\Phi' V-\frac{e^{\Psi}W}{r^{2}}. \label{eq:21}
\end{align}

where $W(r)$ and $V(r)$ are the perturbation variables, $v_s^2=dp/d\varepsilon$ is the squared speed of sound, and $\omega_{nr}$ is the non-radial eigenfrequency to be determined.  Here it is convenient to write $\Phi(r)\equiv\nu(r)/2$ and $\Psi(r)\equiv\lambda(r)/2$, so that $e^{2\Phi(r)}=e^{\nu(r)}$ and $e^{2\Psi(r)}=e^{\lambda(r)}$.
The above system is integrated from the stellar center to the surface. The regularity in the center requires
$W = a\,r^{\ell+1}$ and $V = -a\,r^{\ell}/\ell$, where $a$ is an arbitrary constant that sets the general normalization of the non-radial eigenfunctions, and $\ell$ denotes the spherical-harmonic index. Non-radial fluid modes satisfy $\ell\ge 2$, with $\ell=2$ being of primary astrophysical interest because GW emission is directly linked with the  quadrupole modes. At the stellar surface, imposing a vanishing Lagrangian pressure perturbation yields the boundary condition
\begin{equation}
\frac{\omega_{nr}^2\,V}{e^{2\Phi}}+\frac{\Phi' W}{e^{\Psi}r^2}=0.
\label{eq:22}
\end{equation}
We solve this eigenvalue problem with the standard shooting method: for a sequence of trial values of the nonradial frequency $\omega_{nr}$, we integrate Eqs.(\ref{eq:20}) and (\ref{eq:21}) and identify the admissible eigen-frequencies as those that satisfy the surface boundary condition (\ref{eq:22}) at $r=R$.
\subsubsection{Radial oscillations}\label{sec:3.4.2}
In compact stars, nonradial oscillations depart from spherical symmetry and produce angular deformations in the fluid; this is especially important since modes with $\ell \ge 2$ produce GW emission and provide direct insight into the star's overall properties. In contrast, radial oscillations---while not directly detectable via GWs---are essential for assessing a compact star's dynamical stability against collapse or expansion, since the fundamental radial mode typically goes to zero at the maximum-mass configuration. Accordingly, examining the radial mode spectrum is important to recognize the stability domain of stellar configurations and to verify that the nonradial models under consideration represent equilibrium stars that are physically stable~\cite{Chandrasekhar1964}.

In particular, the squared frequency of the fundamental radial mode, $\omega_{fr}^2$, provides a straightforward stability diagnostic: configurations with $\omega_{fr}^2>0$ are dynamically stable, $\omega_{fr}^2=0$ identifies the threshold of marginal stability (usually at the maximum-mass configuration), and $\omega_{fr}^2<0$ indicates an instability leading to gravitational collapse. Introducing $\zeta$ from the Lagrangian displacement $\xi$ via $\zeta=\xi/r$, and denoting by $\Delta p$ the Lagrangian perturbation of the fluid pressure, adiabatic radial pulsations of compact stars in Einstein gravity satisfy the coupled first-order differential equations:~\cite{zhang2024radial,Gondek1997,pretel2020stability,bora2021radial,hong2023impacts}
\begin{align}
\frac{d\zeta}{dr} &= \mathcal{I}\zeta + \mathcal{K}\Delta p, \tag{23} \label{eq:23} \\
\frac{d(\Delta p)}{dr} &= \mathcal{X}\zeta + \mathcal{Y}\Delta p, \tag{24} \label{eq:24}
\end{align}
with the coefficients given by
\begin{align}
\mathcal{I} &= -\Phi' - \frac{3}{r}, \tag{25} \label{eq:25} \\
\mathcal{K} &= -\frac{1}{r\gamma p}, \tag{26} \label{eq:26} \\
\mathcal{X} &= r(\epsilon + p)\left[ \omega_r^2 e^{2(\Psi - \Phi)} - 8\pi p e^{2\Psi} + \Phi'^2 \right] - 4p', \tag{27} \label{eq:27} \\
\mathcal{Y} &= -\Phi' - 4\pi(\epsilon + p)re^{2\Psi}, \tag{28} \label{eq:28}
\end{align}

and $\gamma=(1+\epsilon/p)\,v_s^2$ is the adiabatic index. At the center of the HS, the integration is started by imposing the regularity conditions $\Delta p\big|_{r=0} = -3\,\zeta\,\gamma p\big|_{r=0}$ together with the normalization $\zeta(0)=1$.
As in the non-radial eigenvalue problem, one considers a sequence of trial values of $\omega_r^2$ and selects as eigenfrequencies those for which the surface boundary condition $\Delta p=0$ is satisfied at $r=R$. Solving this problem produces a discrete set of eigenvalues; the fundamental mode is the most relevant, as it governs radial stability and is typically the first to signal the onset of an instability in the compact star.

\section{Result and discussions}\label{sec:4}

\begin{figure}[H]
    \centering
    \begin{tabular}{@{}cc@{}}
        \begin{subfigure}{0.54\textwidth}
            \centering
            \includegraphics[width=\textwidth]{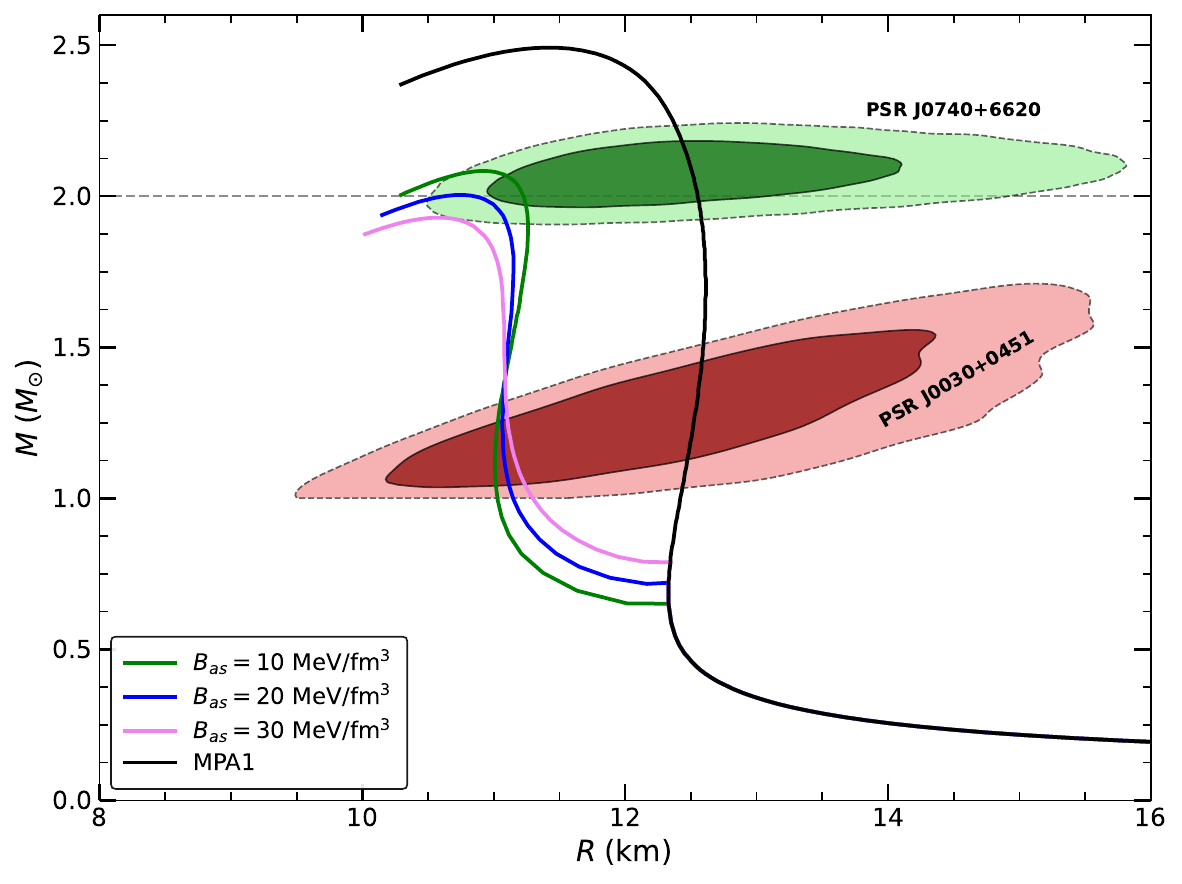}
            \caption{}
            \label{fig:2a}
        \end{subfigure}
        &
        \begin{subfigure}{0.54\textwidth}
            \centering
            \includegraphics[width=\textwidth]{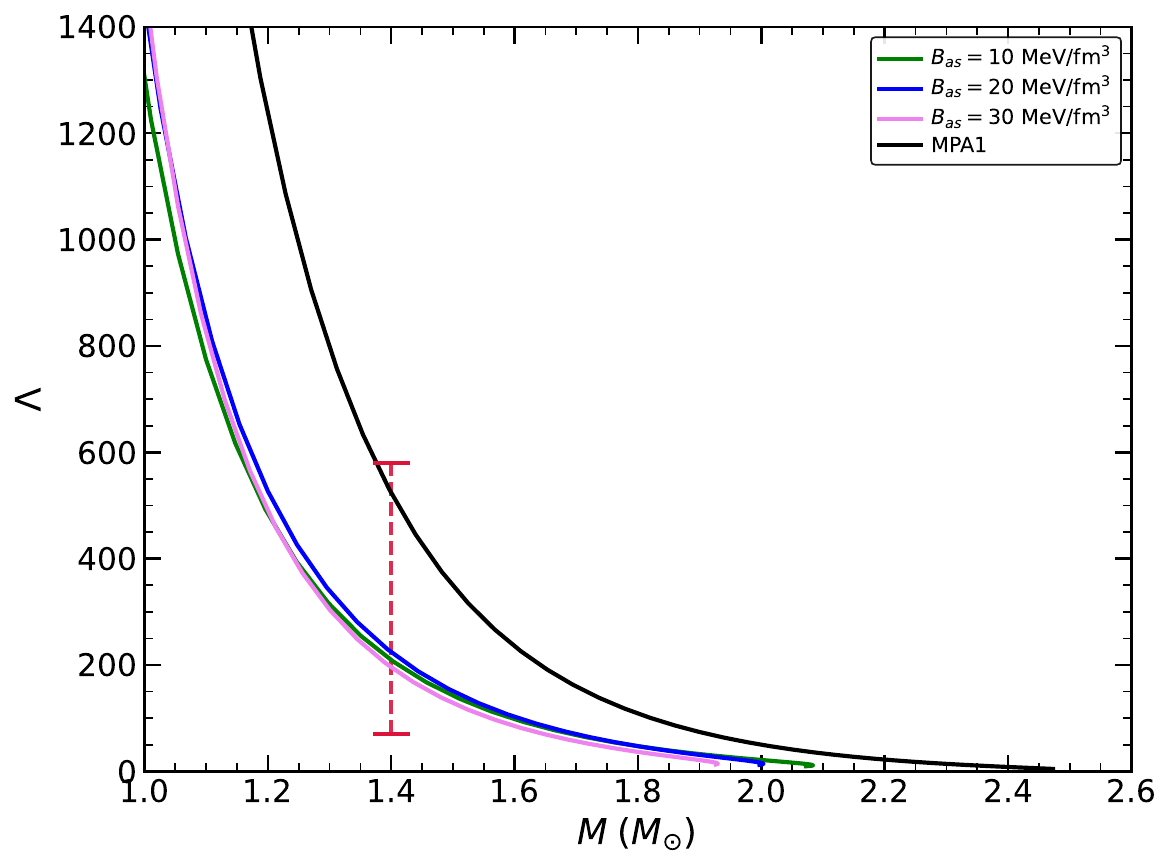}
            \caption{}
            \label{fig:2b}
        \end{subfigure}
        \\[6pt]   
        \begin{subfigure}{0.54\textwidth}
            \centering
            \includegraphics[width=\textwidth]{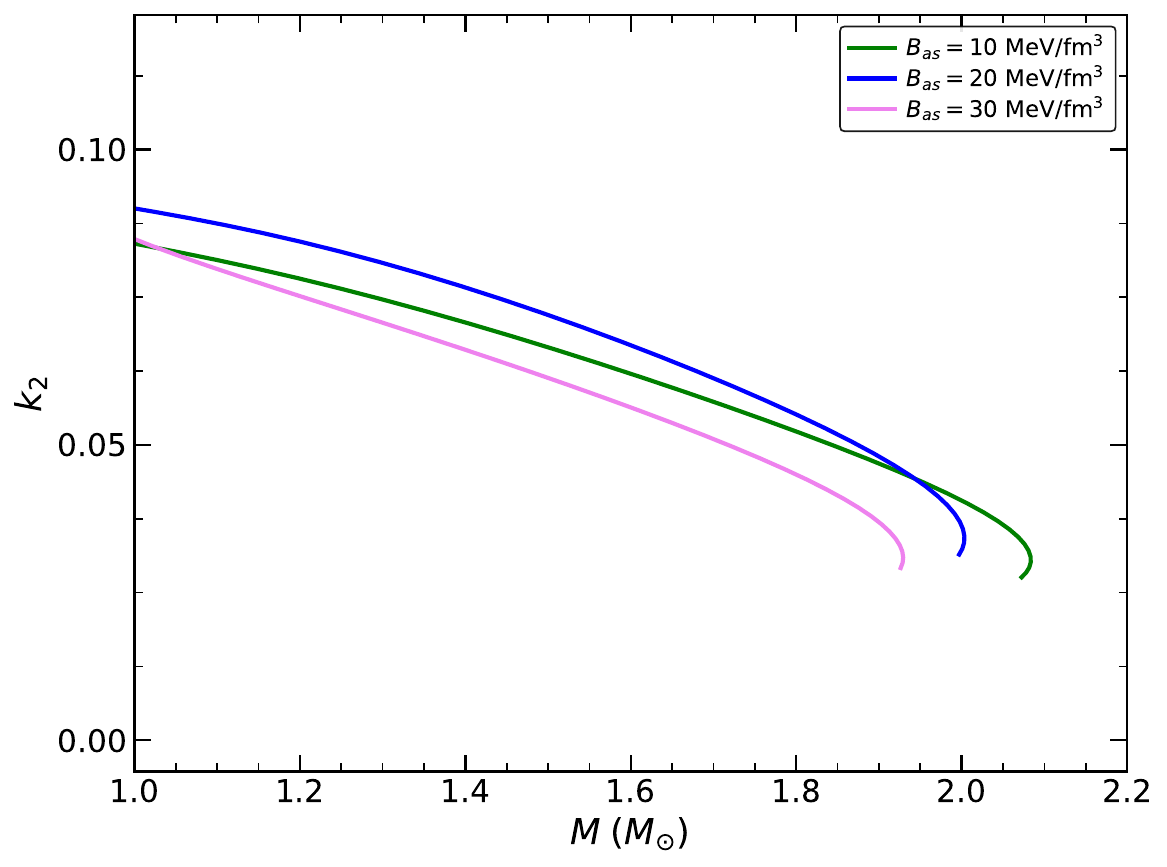}
            \caption{}
            \label{fig:2c}
        \end{subfigure}
        &
        \begin{subfigure}{0.54\textwidth}
            \centering
            \includegraphics[width=\textwidth]{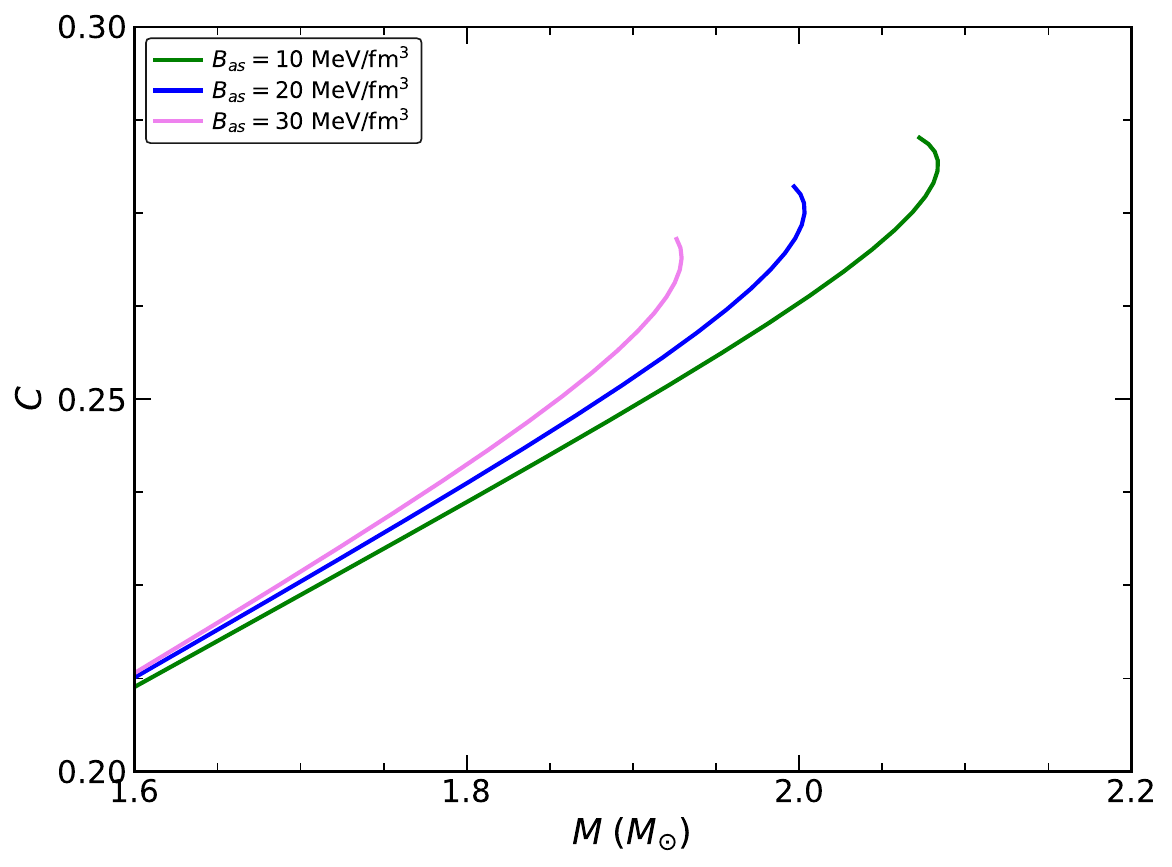}
            \caption{}
            \label{fig:2d}
        \end{subfigure}
    \end{tabular}
    \caption{(a) Mass--radius relations for HSs obtained with a density-dependent bag pressure for several choices of $B_{as}$, with $\Delta B=550\,\mathrm{MeV\,fm^{-3}}$ and $\beta=0.2$ held fixed. The gray dashed horizontal line at $2.0\,M_\odot$ marks the observational lower limit on the maximum mass of HSs. Dark (light) red and dark (light) green shaded regions show the $1\sigma$ ($2\sigma$) NICER credible intervals for PSR~J0030+0451 and PSR~J0740+6620, respectively. (b) Corresponding tidal deformability versus mass; the red vertical dashed line indicates the GW170817 bound on $\Lambda_{1.4}$. (c) Tidal Love number $k_2$ as a function of mass for the same models. (d) Compactness $C=M/R$ versus mass for the same models.}
    \label{fig:2}
\end{figure}

The hadronic EoS has been described in Section~\ref{sec:2.1}. We then allow the hadronic-matter EoS to undergo a phase transition to quark matter to investigate the properties of HSs.
\begin{figure}[!th]
    \centering
    \begin{tabular}{cc}
       \includegraphics[scale=0.50]{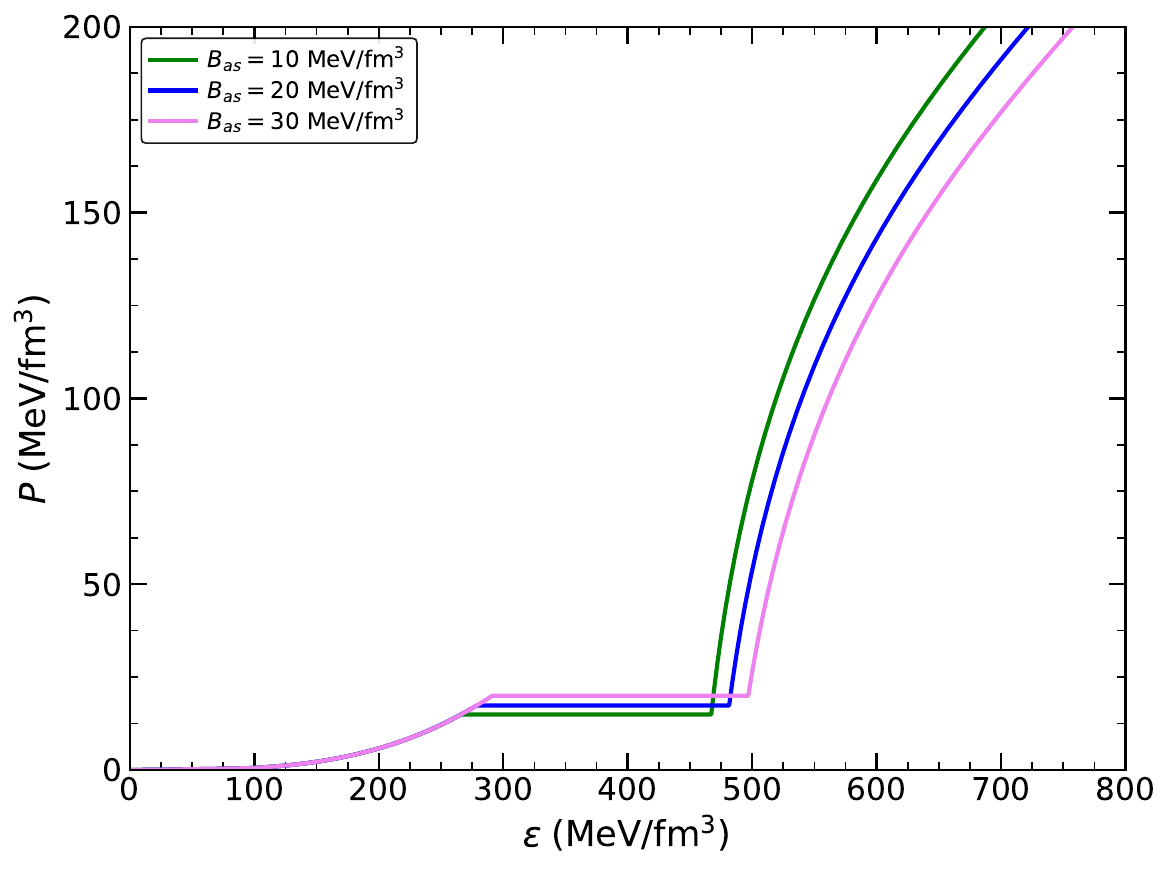}    
    \end{tabular}
    \caption{Hybrid-star (HS) equations of state (EoSs) with density-dependent bag pressure, showing the effect of varying $B_{as}$ at fixed $\Delta B=550\,\mathrm{MeV\,fm^{-3}}$ and $\beta=0.2$.}
    \label{fig:1}
\end{figure}
Fig.~\ref{fig:1} shows the HS EoS for different choices of $B_{as}$, with $\Delta B=550\,\mathrm{MeV\,fm^{-3}}$ and $\beta=0.2$ held fixed. The transition density depends only weakly on $B_{as}$, increasing slightly as $B_{as}$ increases; however, immediately after the transition the EoS becomes noticeably stiffer for smaller $B_{as}$.  Fig.~\ref{fig:2a} shows that, for $(\Delta B,\beta)=(550,0.2)$, $M_{\max}$ increases as $B_{as}$ decreases, while both the transition density and the transition mass $M_t$ decrease with decreasing $B_{as}$.  Among the considered models, only $B_{as}=30\,\mathrm{MeV\,fm^{-3}}$ fails to satisfy the maximum-mass constraint on the $M$--$R$ plane, while $B_{as}=10$ and $20\,\mathrm{MeV\,fm^{-3}}$ satisfy both the maximum-mass requirement and the other $M$--$R$ constraints.
As seen in Fig.~\ref{fig:2b}, the GW170817 bound on $\Lambda_{1.4}$ is satisfied by the HS configurations for all the considered values of $B_{as}$. Fig.~\ref{fig:2c} and Fig.~\ref{fig:2d} show how varying $B_{as}$ affects the tidal Love number $k_2$ and the compactness $C$ of HS configurations respectively. For a fixed mass, the compactness increases as $B_{as}$ increases.

\begin{figure}[H]
    \centering
    \begin{tabular}{@{}cc@{}}
        \begin{subfigure}{0.52\textwidth}
            \centering
            \includegraphics[width=\textwidth]{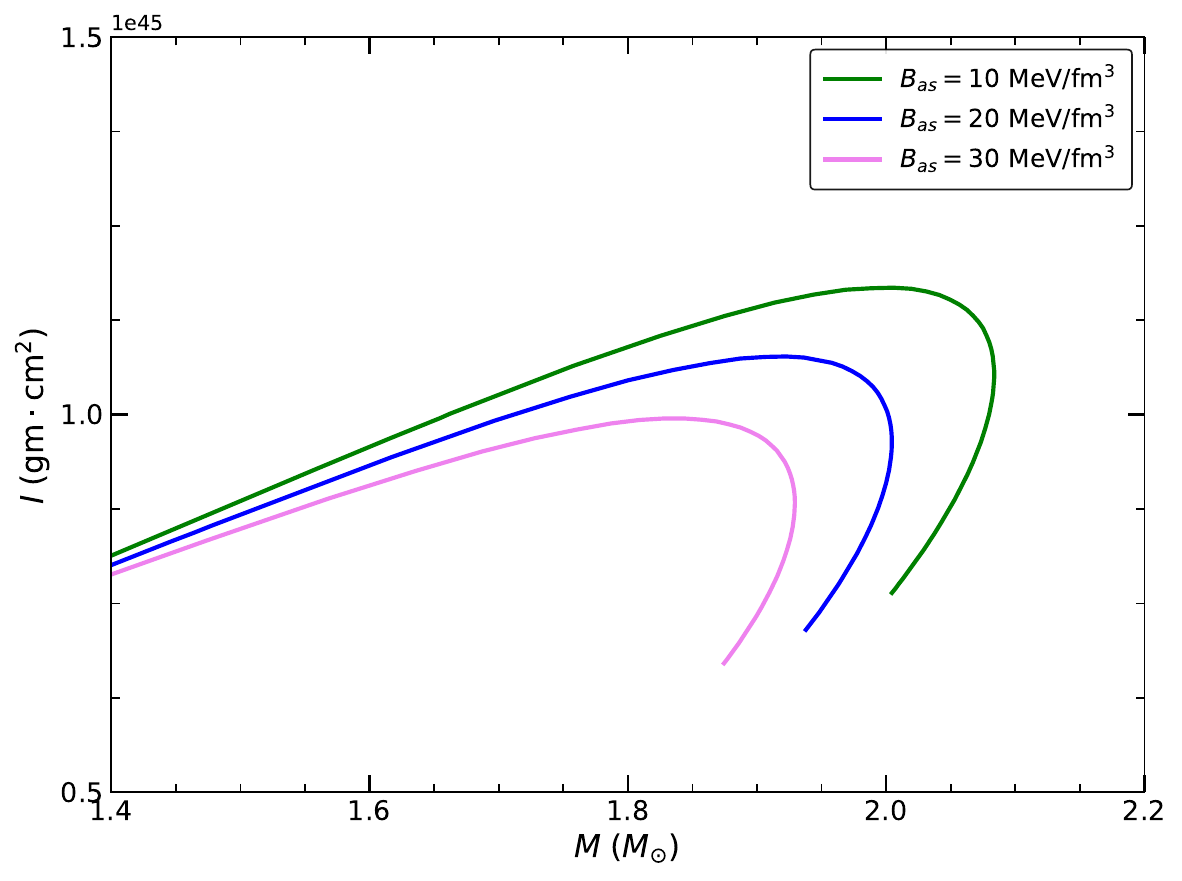}
            \caption{}
            \label{fig:3a}
        \end{subfigure}
        &
        \begin{subfigure}{0.52\textwidth}
            \centering
            \includegraphics[width=\textwidth]{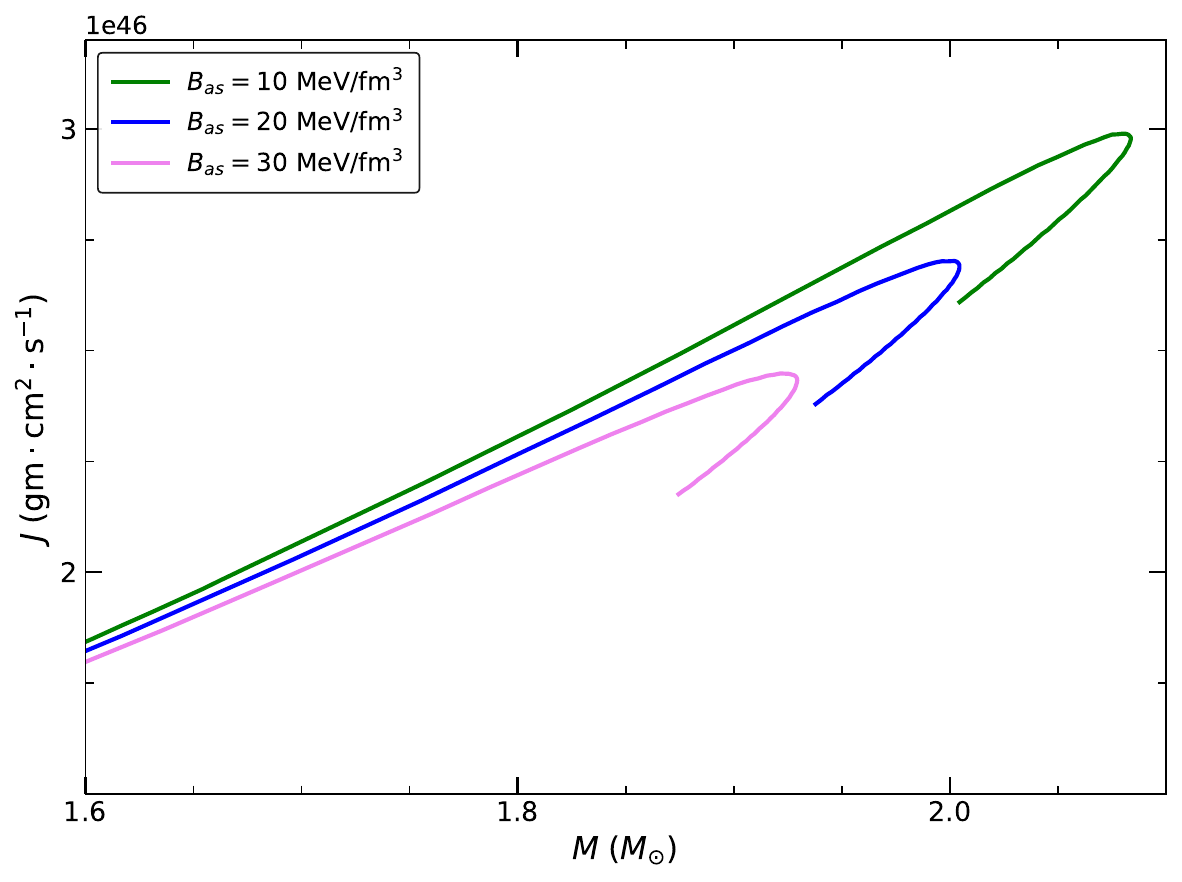}
            \caption{}
            \label{fig:3b}
        \end{subfigure}
        \\[6pt]   
        \begin{subfigure}{0.52\textwidth}
            \centering
            \includegraphics[width=\textwidth]{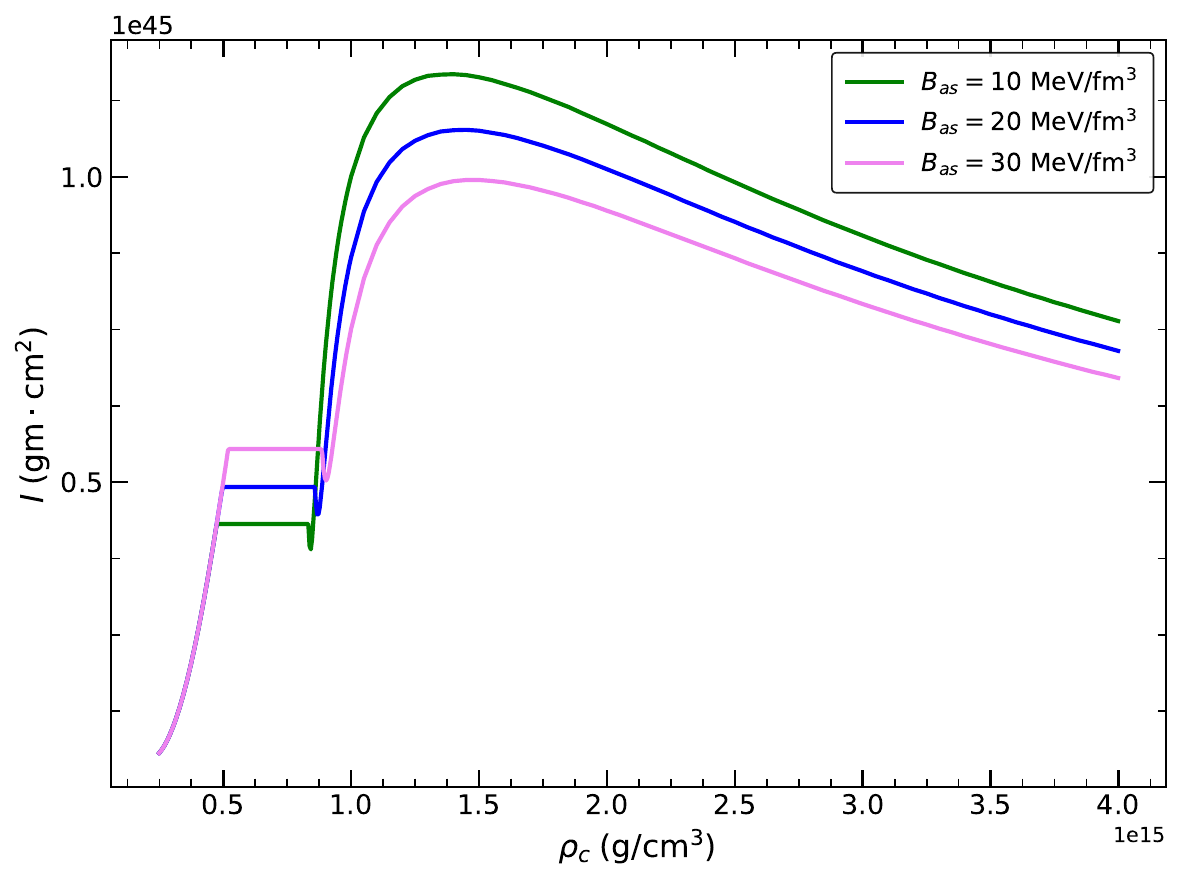}
            \caption{}
            \label{fig:3c}
        \end{subfigure}
        &
        \begin{subfigure}{0.52\textwidth}
            \centering
            \includegraphics[width=\textwidth]{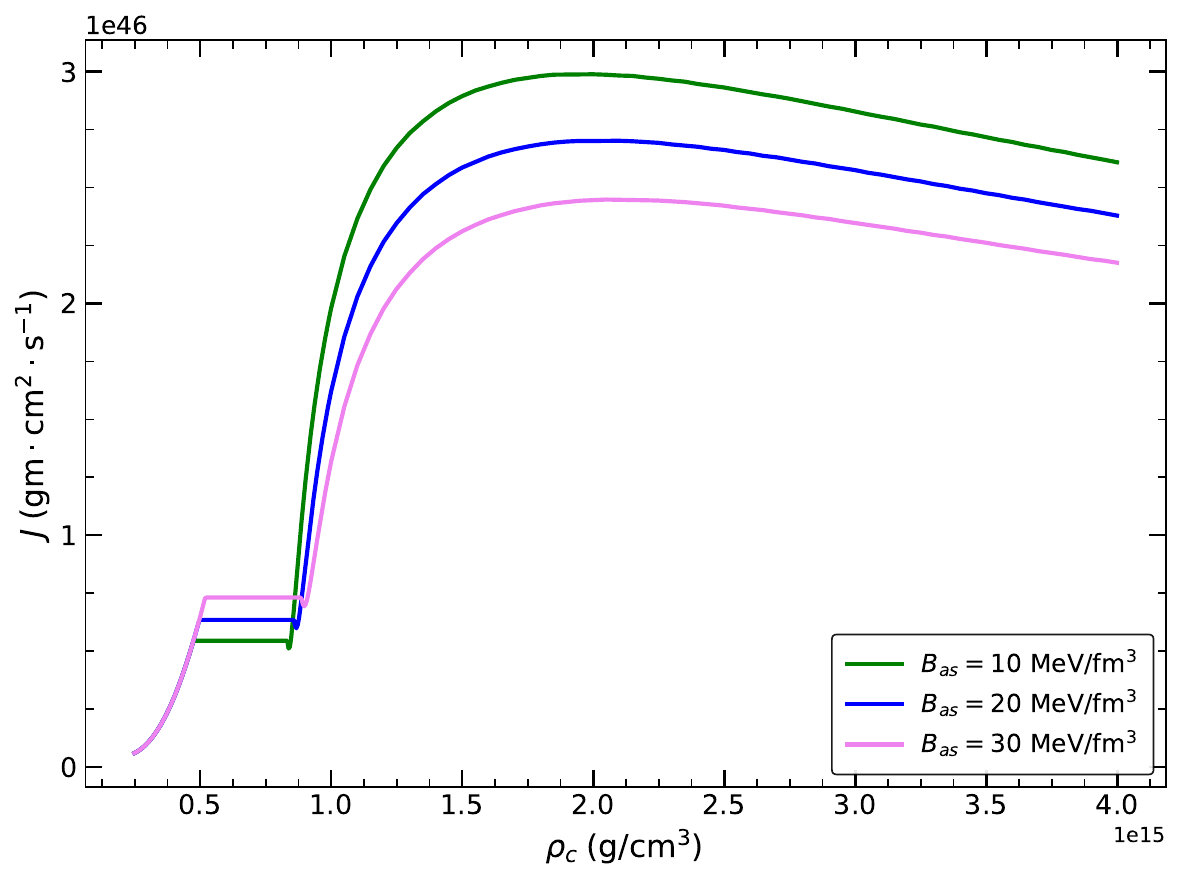}
            \caption{}
            \label{fig:3d}
        \end{subfigure}
    \end{tabular}
    \caption{(a) Moment of inertia (I) as a function of mass for HS sequencess obtained with a density-dependent bag pressure for several choices of $B_{as}$, with $\Delta B=550\,\mathrm{MeV\,fm^{-3}}$ and $\beta=0.2$ held fixed. (b) Angular momentum (J) vs mass for HS configurations for same set of models.  (c) Moment of inertia vs central density ($\rho_c$) and (d) angular momentum vs central density of HS configurations for same set of models. }
    \label{fig:3}
\end{figure}
Figures~\ref{fig:3a} and \ref{fig:3b} show that, at fixed mass, stars with larger $B_{as}$ have a smaller moment of inertia  and a smaller angular momentum, since larger $B_{as}$ corresponds to more compact configurations. Each curve in Figs.~\ref{fig:3a} and \ref{fig:3b} increases to a peak near the maximum-mass configuration and then turns back along the unstable branch, as expected. Moreover, the parameter sets yielding larger $M_{\max}$ attain larger angular momentum and moment of inertia.
Figures~\ref{fig:3c} and \ref{fig:3d} display, respectively, the moment of inertia and the angular momentum as functions of the central density $\rho_c$. The curves initially increase along the hadronic branch and then develop a plateau, signaling the onset of the hadron--quark transition; the plateau level is higher for larger $B_{as}$.

\begin{figure}[!th]
    \centering
    \begin{tabular}{cc}
       \includegraphics[scale=0.52]{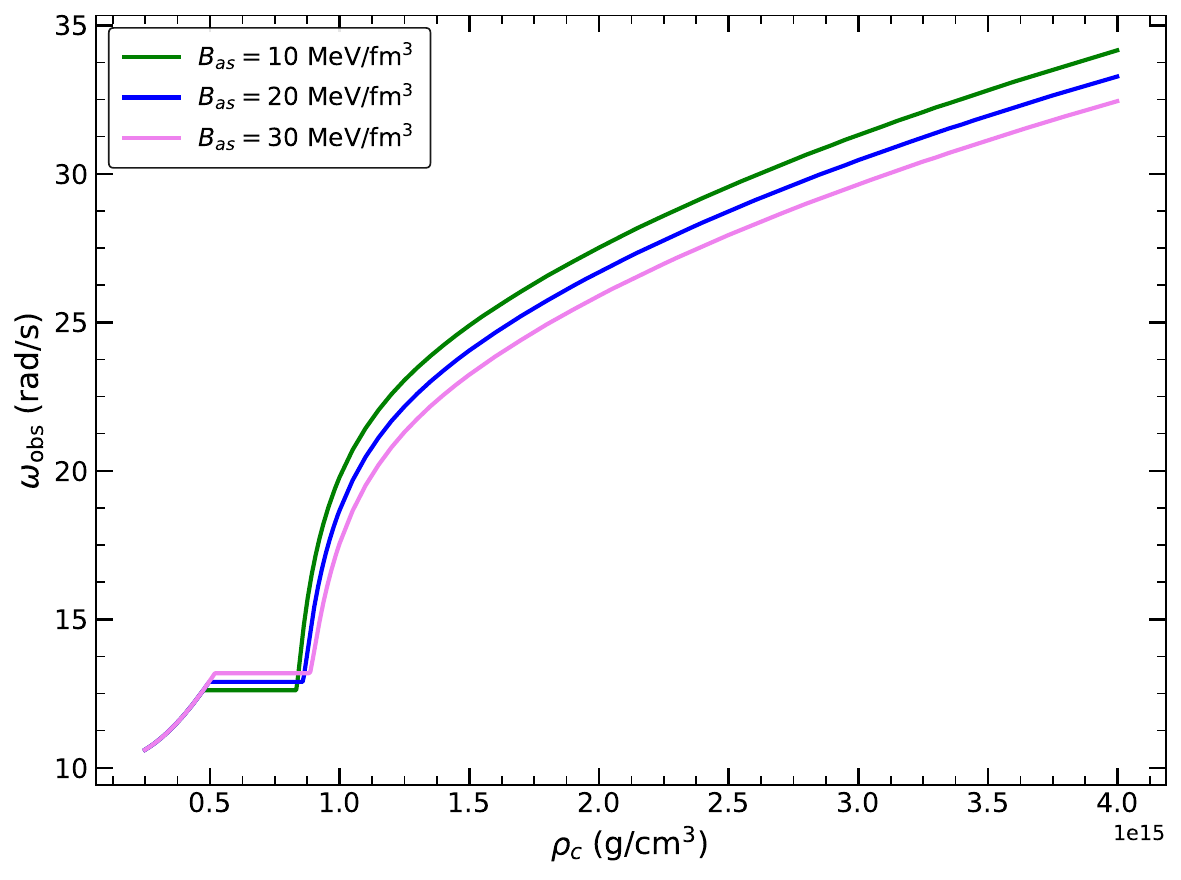}    
    \end{tabular}
    \caption{Observed angular frequency ($\omega_{obs}$) as a function of central density ($\rho_c$) of HS sequences with varying $B_{as}$ at fixed $\Delta B\,=\,550\,\mathrm{MeV\,fm^{-3}}$ and $\beta=0.2$ (for $\bar\omega(0)=10\,\mathrm{rad\,s^{-1}}$).}
    \label{fig:4}
\end{figure}

Immediately after the transition, the curves show a mild dip as small quark cores first appear, followed by a steep rise to a broad maximum, and then a decrease with 
increasing $\rho_c$ along the unstable branch. The rapid rise reflects the fast growth of the stellar mass (accompanied by a decrease in radius) once a quark core is present. Fig.~\ref{fig:4} shows the angular velocity of the HS as measured at infinity, computed for a fixed central value of $\overline{\omega}$. It increases monotonically with the central density $\rho_c$, exhibiting a plateau associated with the hadron--quark transition followed by a sharp rise immediately afterward. Since $\Omega=\overline{\omega}(R)+\frac{2J}{R^3}$, this rapid increase reflects enhanced frame dragging as the star becomes more compact. On the plateau, larger $B_{as}$ corresponds to a higher observed angular frequency at fixed $\rho_c$, whereas beyond the transition the trend reverses and smaller $B_{as}$ gives a slightly higher $\omega_{\rm obs}$.

\begin{figure}[H]
    \centering
    \begin{subfigure}{0.33\textwidth}
        \centering
        \includegraphics[width=\textwidth]{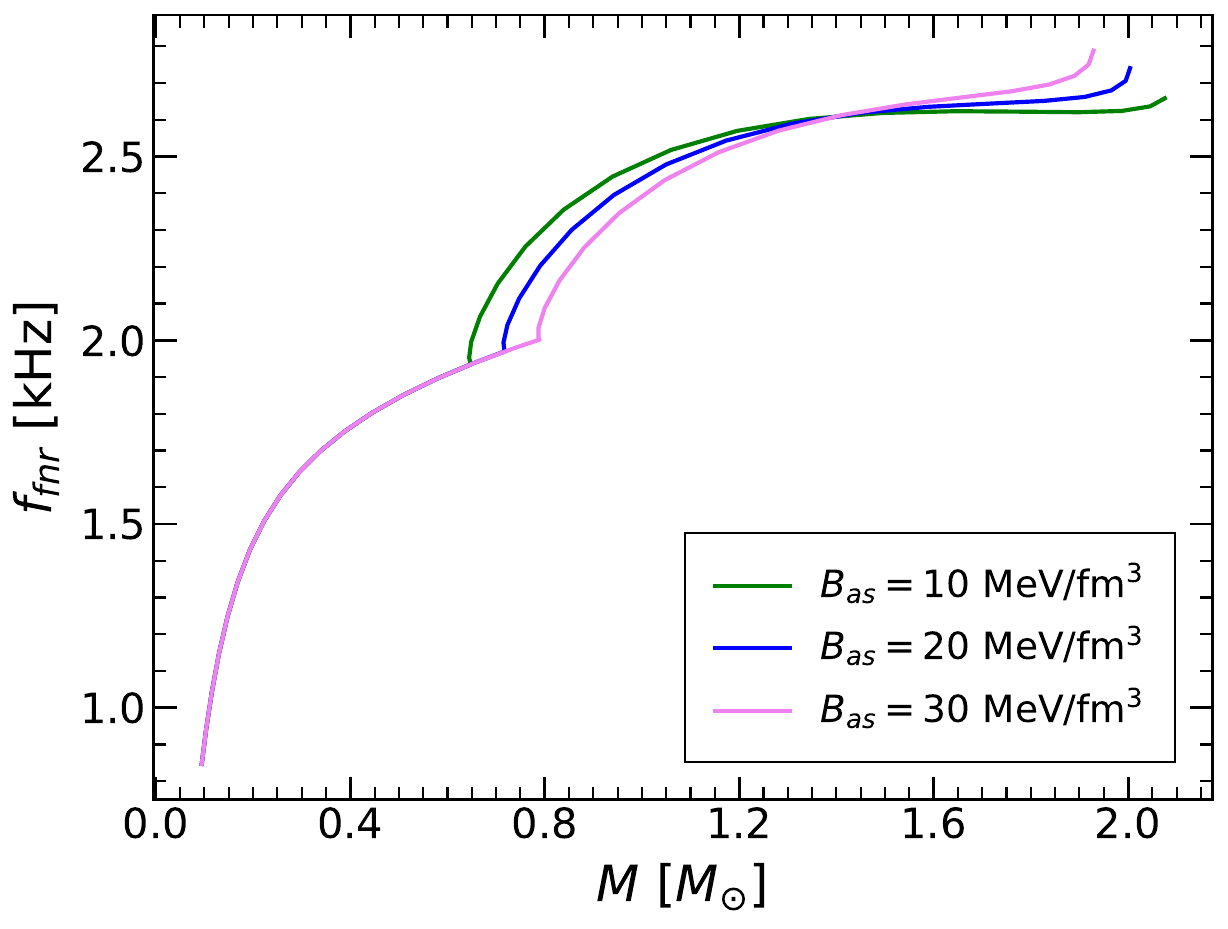}
        \caption{}
        \label{fig:5a}
    \end{subfigure}\hfill
    \begin{subfigure}{0.33\textwidth}
        \centering
        \includegraphics[width=\textwidth]{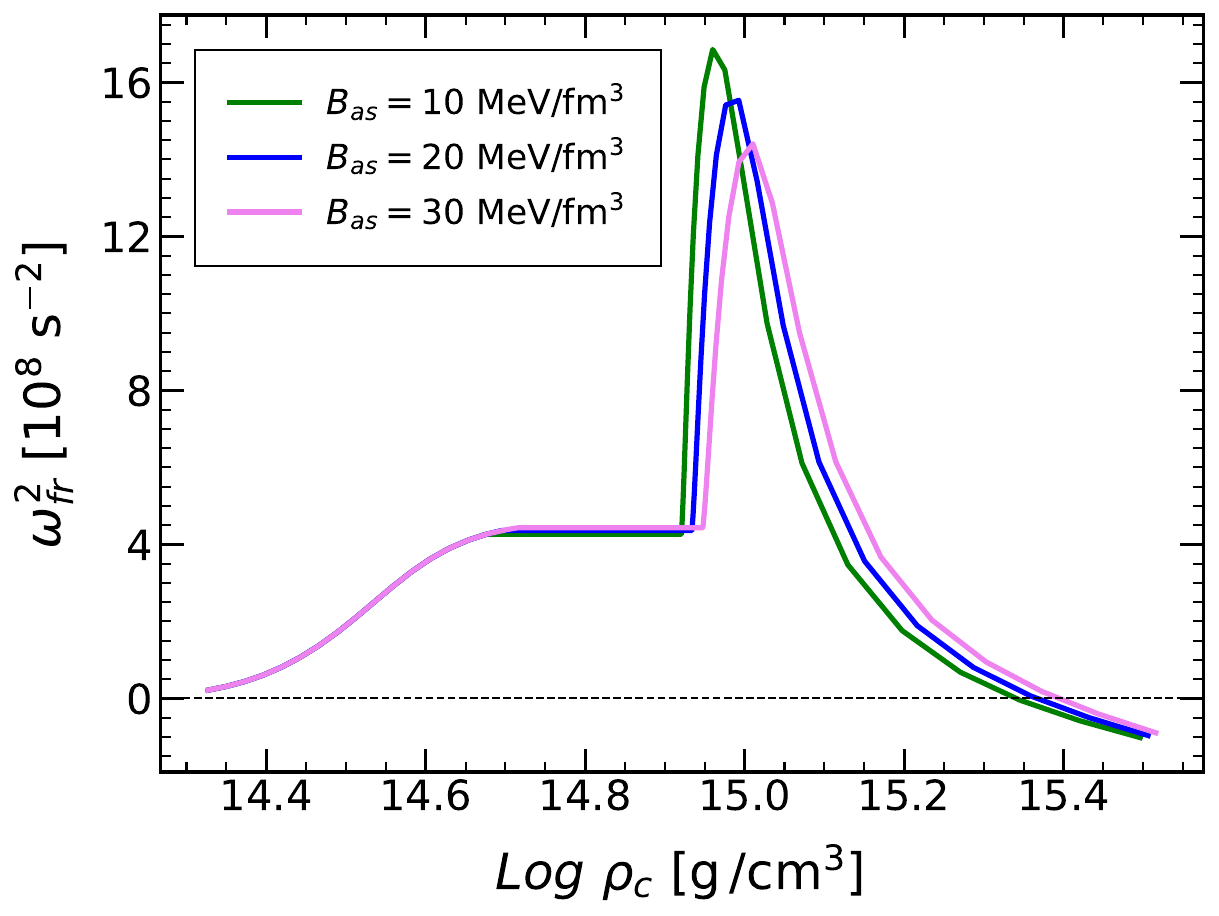}
        \caption{}
        \label{fig:5b}
    \end{subfigure}\hfill
    \begin{subfigure}{0.33\textwidth}
        \centering
        \includegraphics[width=\textwidth]{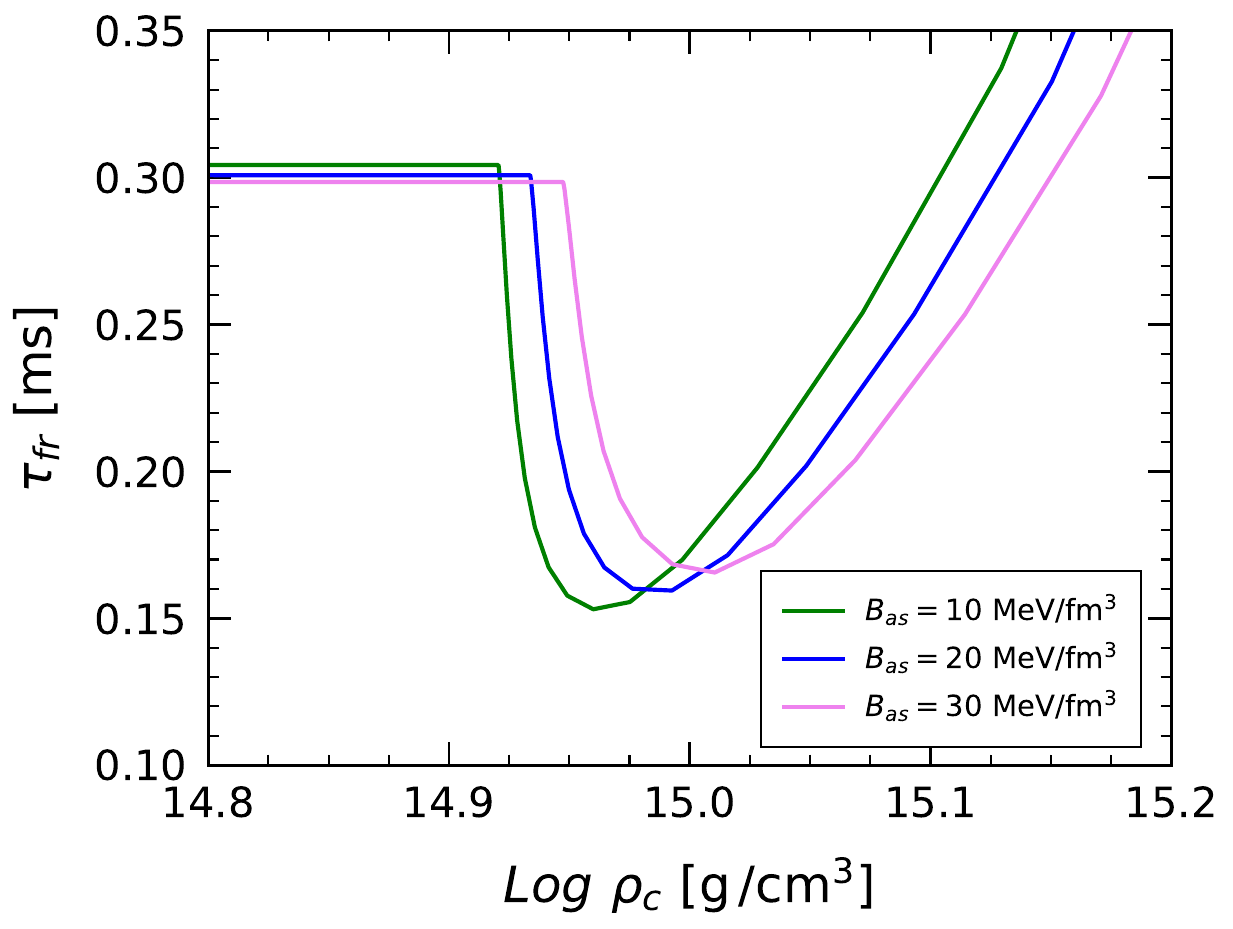}
        \caption{}
        \label{fig:5c}
    \end{subfigure}
    \caption{(a) Fundamental non-radial frequency as a function of mass for HSs obtained with a density-dependent bag pressure for several choices of $B_{as}$, with $\Delta B=550\,\mathrm{MeV\,fm^{-3}}$ and $\beta=0.2$ held fixed.(b) Squared frequency of the fundamental radial pulsation mode ($w_{fr}^2$) as a function of central density $\rho_c$ for same choices of bag model parameters. (c) Radial oscillation period ($\tau_{fr}$) as a function of central density $\rho_c$ for same choices of bag model parameters. }
    \label{fig:5}
\end{figure}

Fig.~\ref{fig:5a} shows the fundamental non-radial mode frequency,
$f_{\mathrm{fnr}}=\omega_{\mathrm{fnr}}/(2\pi)$, as a function of the gravitational mass. All curves begin on the same purely hadronic branch: $f_{\mathrm{fnr}}$ increases from $\sim 0.85\,\mathrm{kHz}$ at $0.1\,M_{\odot}$ to $\sim 1.9\,\mathrm{kHz}$ at $0.65\,M_{\odot}$, and remains identical for all EoSs up to the appearance of a quark core. At the transition, $f_{\mathrm{fnr}}$ stays continuous, but its mass dependence becomes significantly steeper because the quark core renders the star more compact, increasing the mean density. After the rise the curves saturate at $2.4-2.8$ kHz. Increasing $B_{as}$ shifts the phase transition to higher masses and reduces the extent of the hybrid branch. At $M=1.0\,M_{\odot}$, we obtain $f_{\mathrm{fnr}}=2.48$, $2.44$, and $2.39\,\mathrm{kHz}$ for $B_{as}=10$, $20$, and $30\,\mathrm{MeV\,fm^{-3}}$, respectively. Fig.~\ref{fig:5b} shows the squared frequency of the fundamental radial mode, $\omega_{\mathrm{fr}}^{2}$, as a function of the central  density. Along the hadronic branch, $\omega_{\mathrm{fr}}^{2}$ increases monotonically from zero to $\sim 4.3\times 10^{8}\,\mathrm{s^{-2}}$ at the onset density, and remains nearly constant through the transition region.
\begin{figure}[!th]
    \centering
    \begin{tabular}{cc}
       \includegraphics[scale=0.54]{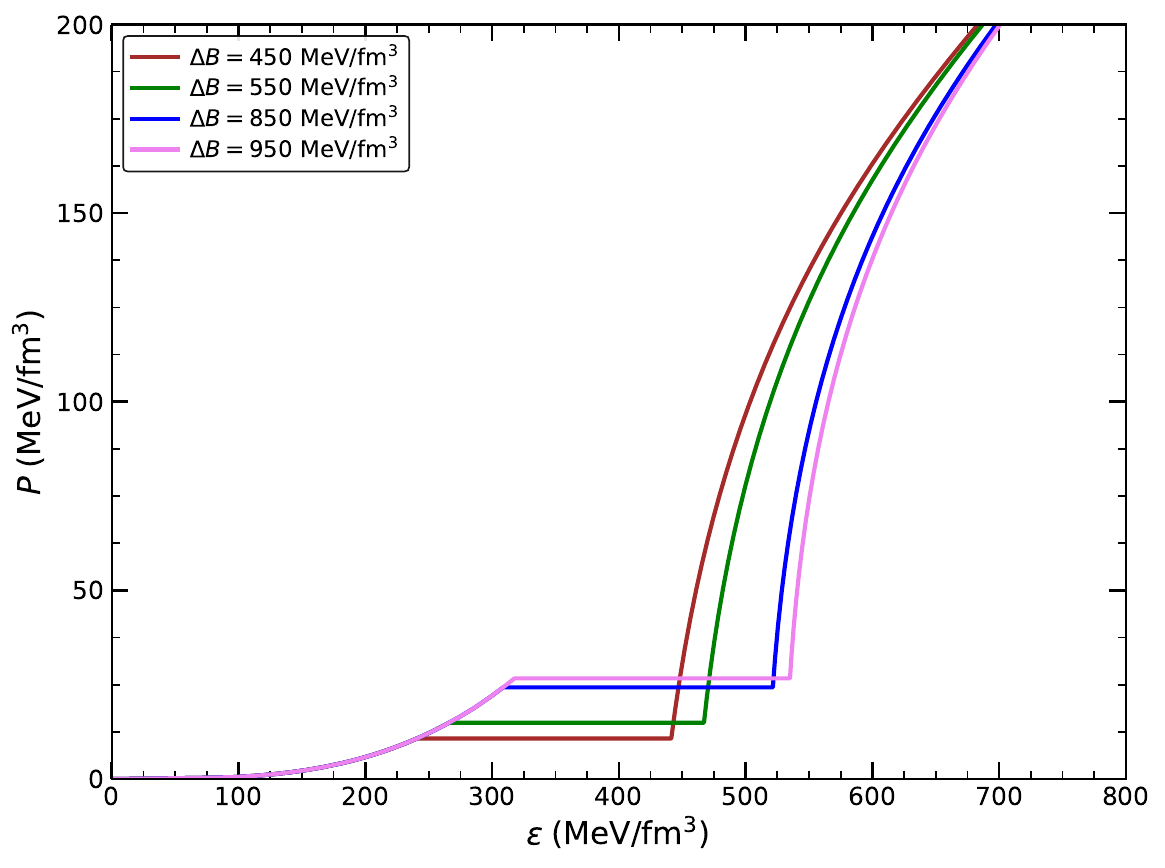}    
    \end{tabular}
    \caption{HS EoSs with density-dependent bag pressure, showing the effect of varying $\Delta B$ at fixed $B_{as}\,=\,10\,\mathrm{MeV\,fm^{-3}}$ and $\beta=0.2$.}
    \label{fig:6}
\end{figure}
Just beyond the transition, $\omega_{\mathrm{fr}}^{2}$ rises rapidly over a narrow interval, $\Delta\,log\,\rho_c\simeq 0.01$--$0.03$, reaching a pronounced maximum that is about $3$--$4$ times the hadronic value. It then decreases and crosses zero at the central density corresponding to the maximum-mass configuration. Models beyond this transition point are radially unstable. As $B_{as}$ increases, the peak height decreases and the critical central density for the stability--instability transition shifts to larger values. The prominent peak is associated with the increased compactness of quark-core stars, while the small range in $\rho_c$ reflects the large jump in energy density. Fig.~\ref{fig:5c} displays the timescale for a radial pulsation of each HS, i.e., the period of the fundamental oscillation mode, $\tau_{fr}=\frac{2\pi}{\omega_{fr}}$, expressed in milliseconds over the explored range of central densities. With increasing central density, $\tau_{fr}$ remains nearly unchanged throughout the transition region and beyond the transition it attains a minimum and then diverges as the configurations approach radial instability with a qualitative behavior that does not depend on the value of $B_{as}$. The minimum in $\tau_{fr}$ shifts to higher central densities for larger values of $B_{as}$. Overall, smaller $B_{as}$ produces the shortest-period oscillations and brings the onset of instability to lower $\rho_c$, whereas larger $B_{as}$ shifts both to higher $\rho_c$.

Fixing $(B_{as},\beta)=(10,0.2)$, we next determine suitable values of $\Delta B$ for which the HS configurations satisfy the relevant astrophysical constraints. The corresponding HS EoSs are shown in Fig.~\ref{fig:6}. In contrast to the variations with $B_{as}$ shown in Fig.~\ref{fig:1}, Fig.~\ref{fig:6} indicates that $\Delta B$ has a more pronounced impact on the transition density, which decreases as $\Delta B$ is reduced. In the quark phase beyond the transition, the EoS exhibits a notable behavior: it becomes stiffer for smaller $\Delta B$ up to a certain density, after which the EoSs for different $\Delta B$ converge, signaling the onset of an asymptotic regime.

\begin{figure}[H]
    \centering
    \begin{tabular}{@{}cc@{}}
        \begin{subfigure}{0.52\textwidth}
            \centering
            \includegraphics[width=\textwidth]{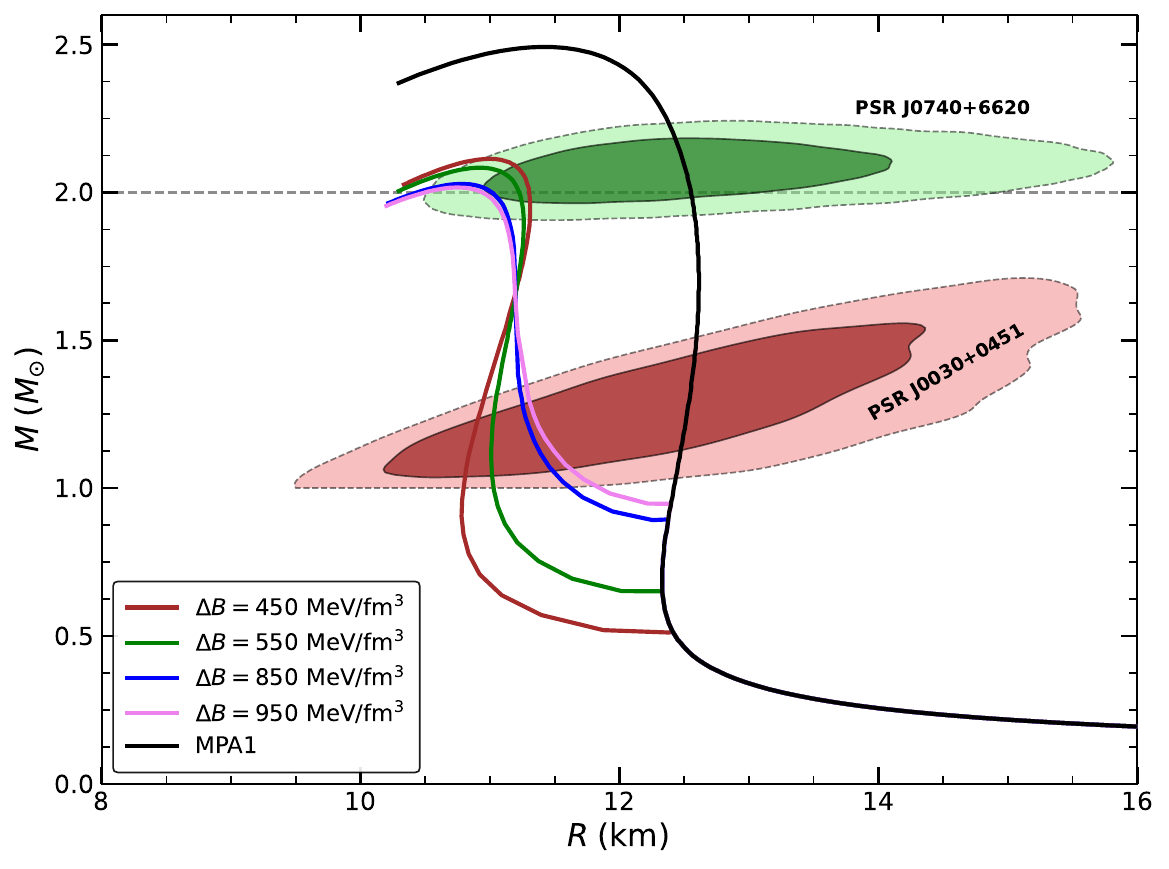}
            \caption{}
            \label{fig:7a}
        \end{subfigure}
        &
        \begin{subfigure}{0.52\textwidth}
            \centering
            \includegraphics[width=\textwidth]{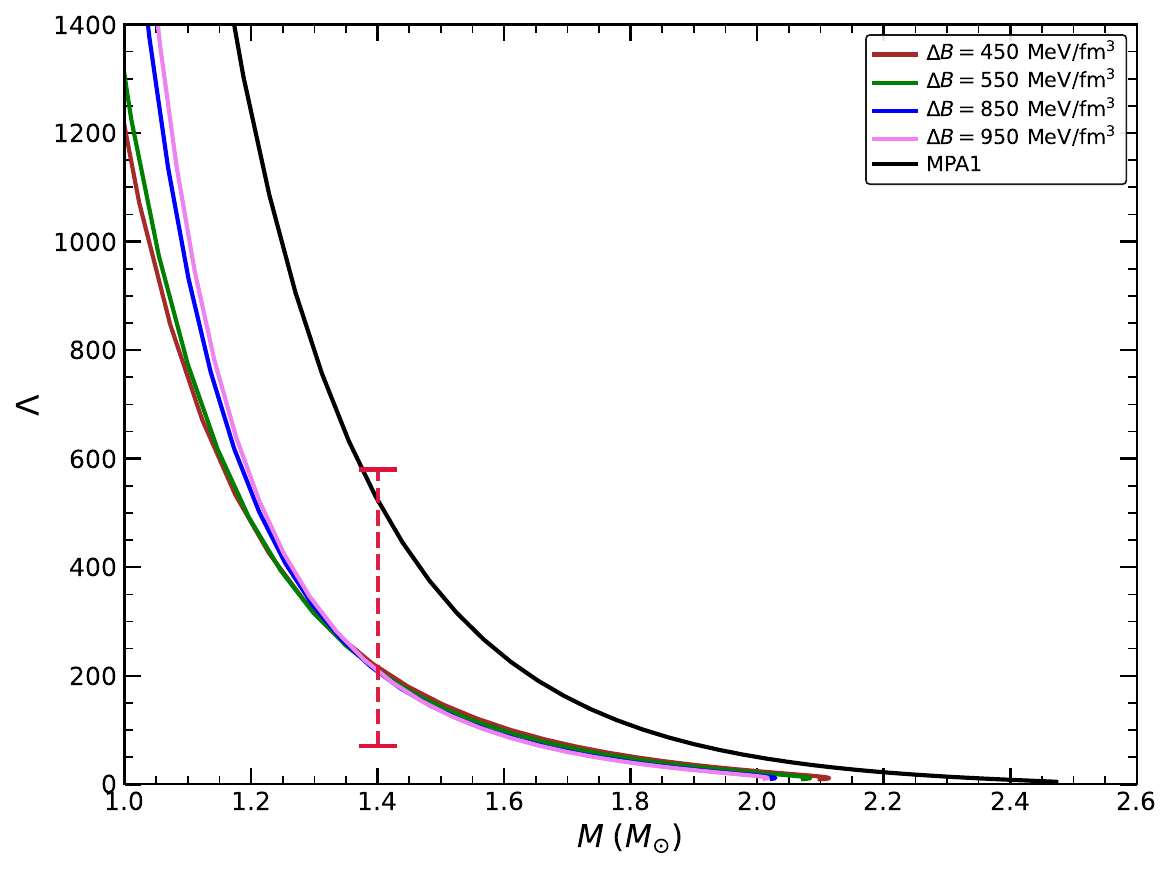}
            \caption{}
            \label{fig:7b}
        \end{subfigure}
        \\[6pt]   
        \begin{subfigure}{0.52\textwidth}
            \centering
            \includegraphics[width=\textwidth]{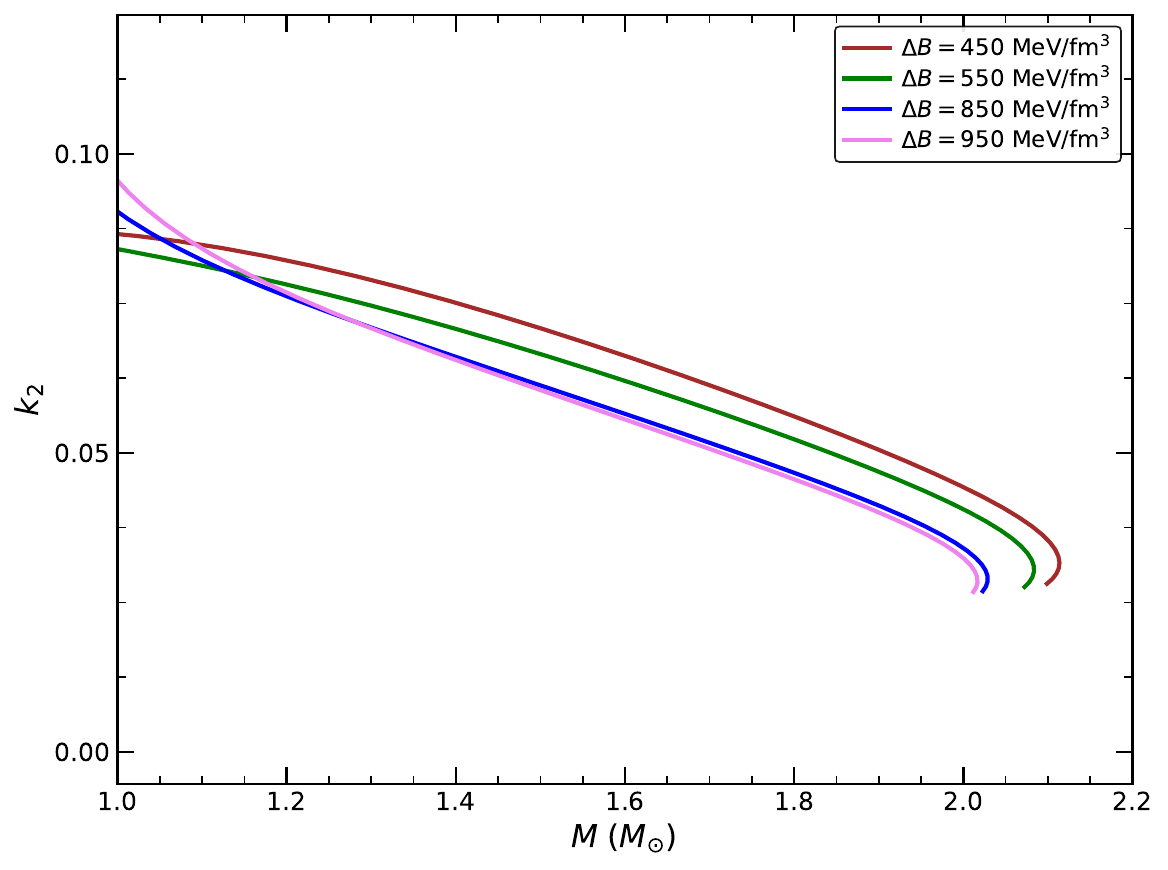}
            \caption{}
            \label{fig:7c}
        \end{subfigure}
        &
        \begin{subfigure}{0.52\textwidth}
            \centering
            \includegraphics[width=\textwidth]{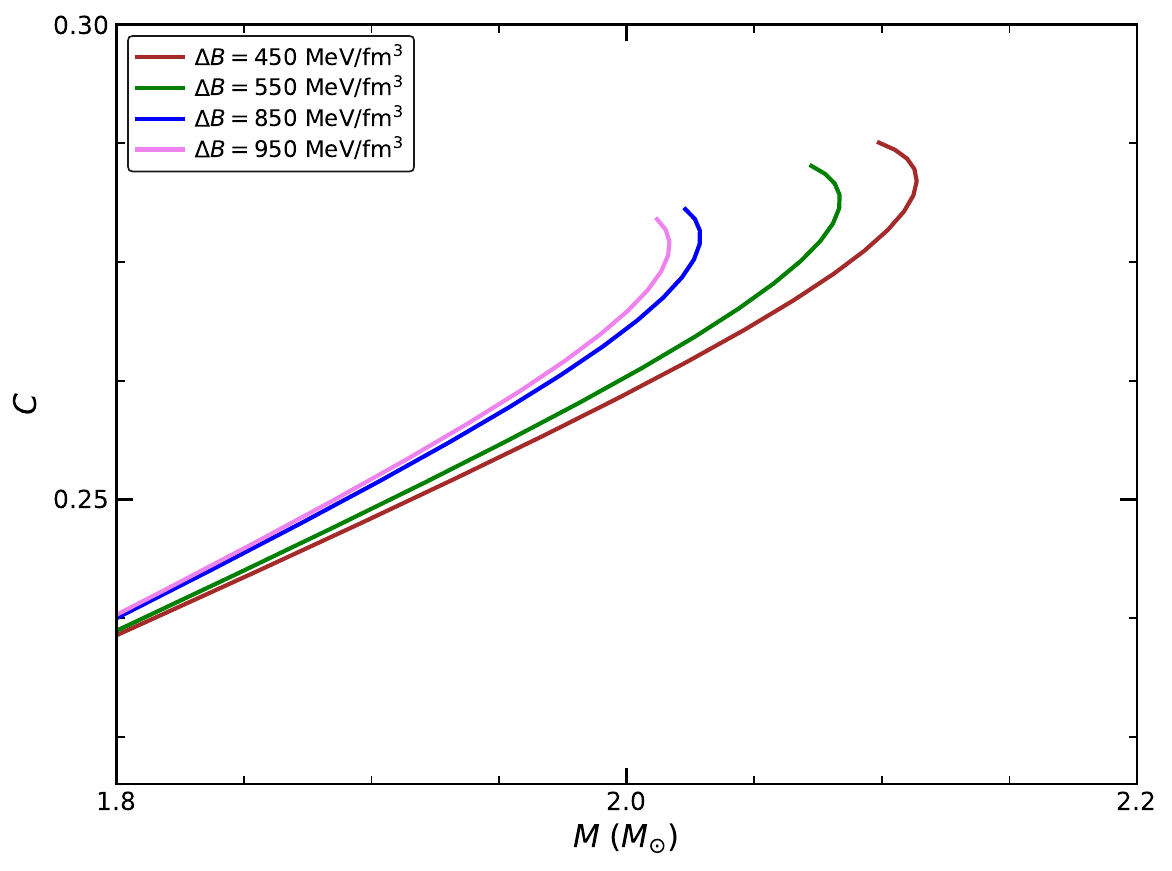}
            \caption{}
            \label{fig:7d}
        \end{subfigure}
    \end{tabular}
    \caption{(a) Mass--radius relations for HSs obtained with a density-dependent bag pressure for several choices of $\Delta B$, with $B_{as}=10\,\mathrm{MeV\,fm^{-3}}$ and $\beta=0.2$ held fixed. The gray  dashed horizontal line at $2.0\,M_\odot$ marks the observational lower limit on the maximum mass of HSs. Dark (light) red and dark (light) green shaded regions show the $1\sigma$ ($2\sigma$) NICER credible intervals for PSR~J0030+0451 and PSR~J0740+6620, respectively. (b) Corresponding tidal deformability versus mass; the red vertical dashed line indicates the GW170817 bound on $\Lambda_{1.4}$. (c) Tidal Love number $k_2$ as a function of mass for the same models. (d) Compactness $C=M/R$ versus mass for the same models.}
    \label{fig:7}
\end{figure}

From Fig.~\ref{fig:7a} we observe that, for $(B_{as},\beta)=(10,0.2)$, the maximum mass $M_{\max}$ increases as $\Delta B$ decreases, while both the transition density and the transition mass $M_t$ decrease. Unlike the case of varying $B_{as}$, here all constraints on the $M$--$R$ plane are simultaneously satisfied for all values of $\Delta B$ considered. In the present work the effects of $B_0$ are incorporated through $\Delta B$, and, in contrast to Ref.~\cite{Burgio2002a}, we find that $\Delta B$ influences not only the global structure of HSs but also the transition density. As shown in Fig.~\ref{fig:7b}, for fixed $(B_{as},\beta)=(10,0.2)$ the GW170817 constraint on $\Lambda_{1.4}$ is satisfied by all HS configurations across the explored range of $\Delta B$, including $\Delta B=450$ and $950\,\mathrm{MeV\,fm^{-3}}$. From Fig.~\ref{fig:7d} we also see that, at fixed mass, the compactness $C$ increases with increasing $\Delta B$; that is, larger $\Delta B$ yields more compact HS configurations.

\begin{figure}[H]
    \centering
    \begin{tabular}{@{}cc@{}}
        \begin{subfigure}{0.52\textwidth}
            \centering
            \includegraphics[width=\textwidth]{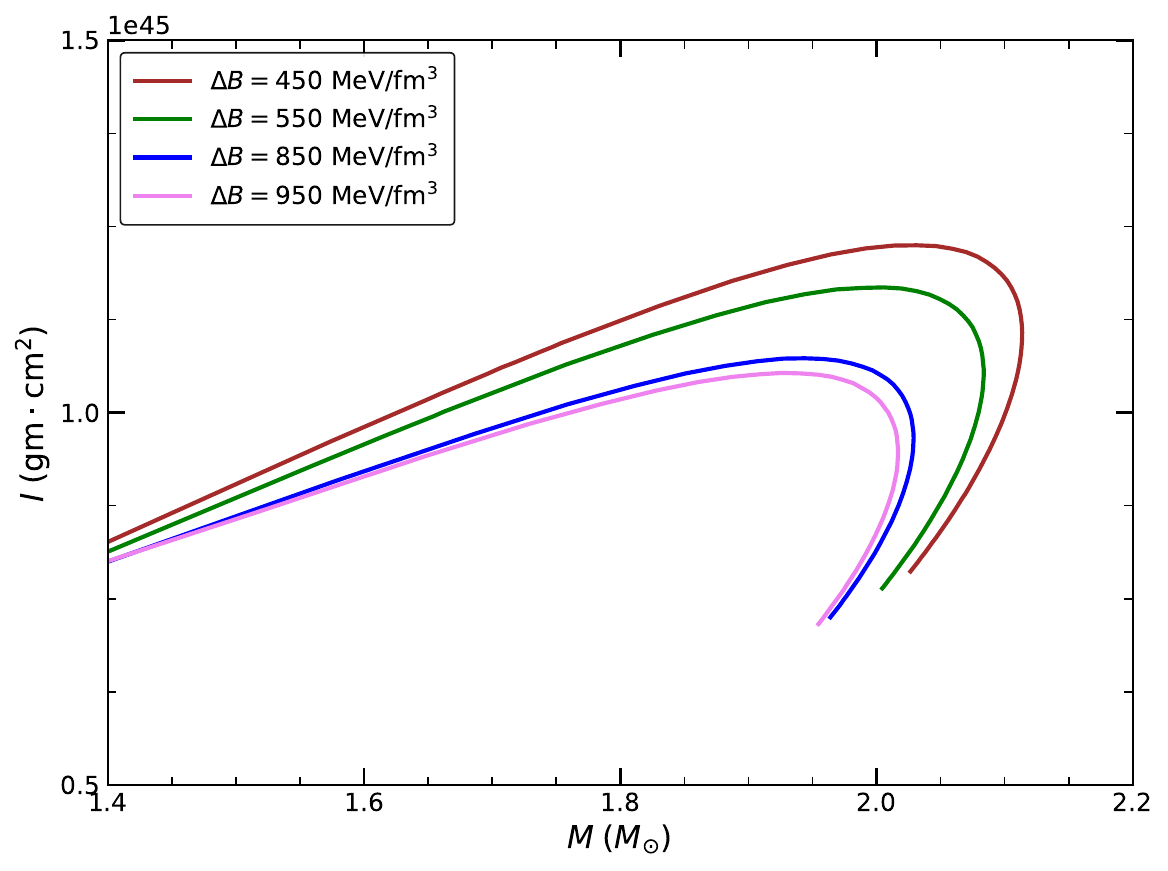}
            \caption{}
            \label{fig:8a}
        \end{subfigure}
        &
        \begin{subfigure}{0.52\textwidth}
            \centering
            \includegraphics[width=\textwidth]{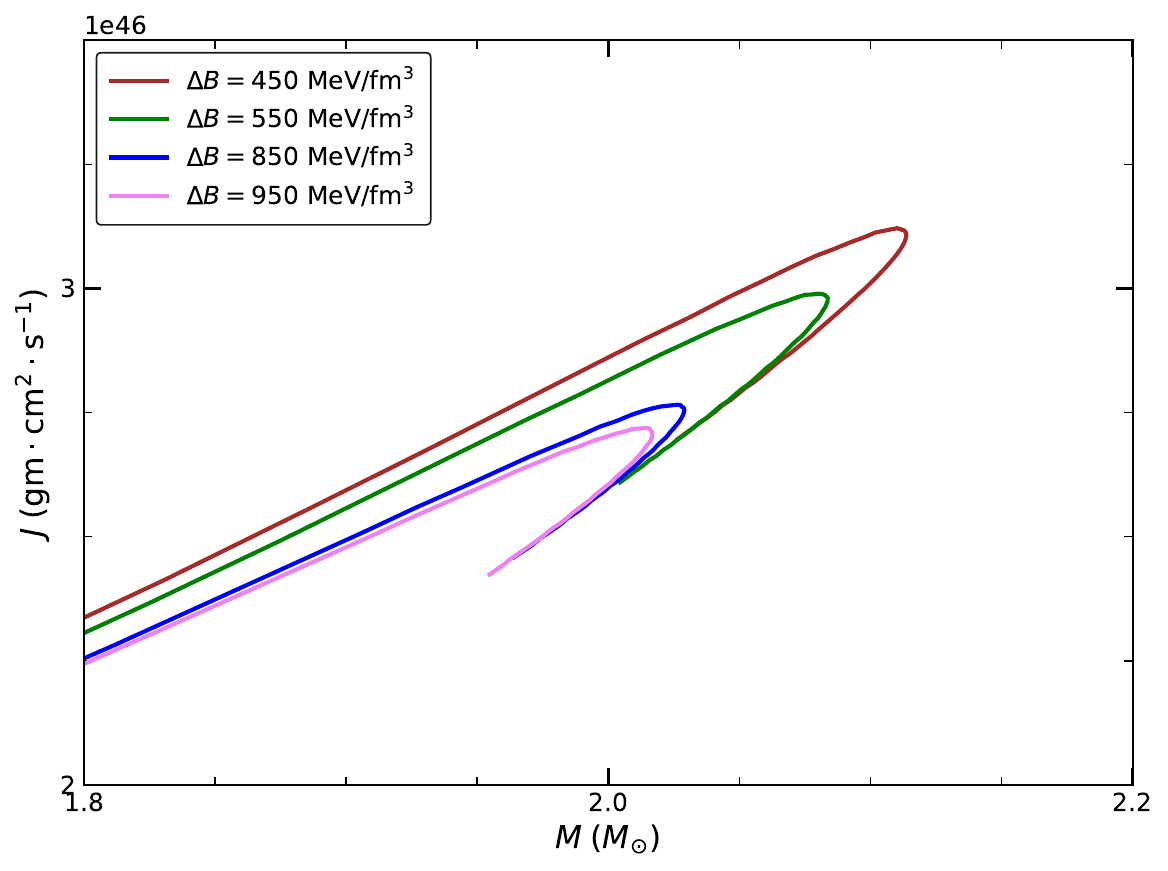}
            \caption{}
            \label{fig:8b}
        \end{subfigure}
        \\[6pt]   
        \begin{subfigure}{0.52\textwidth}
            \centering
            \includegraphics[width=\textwidth]{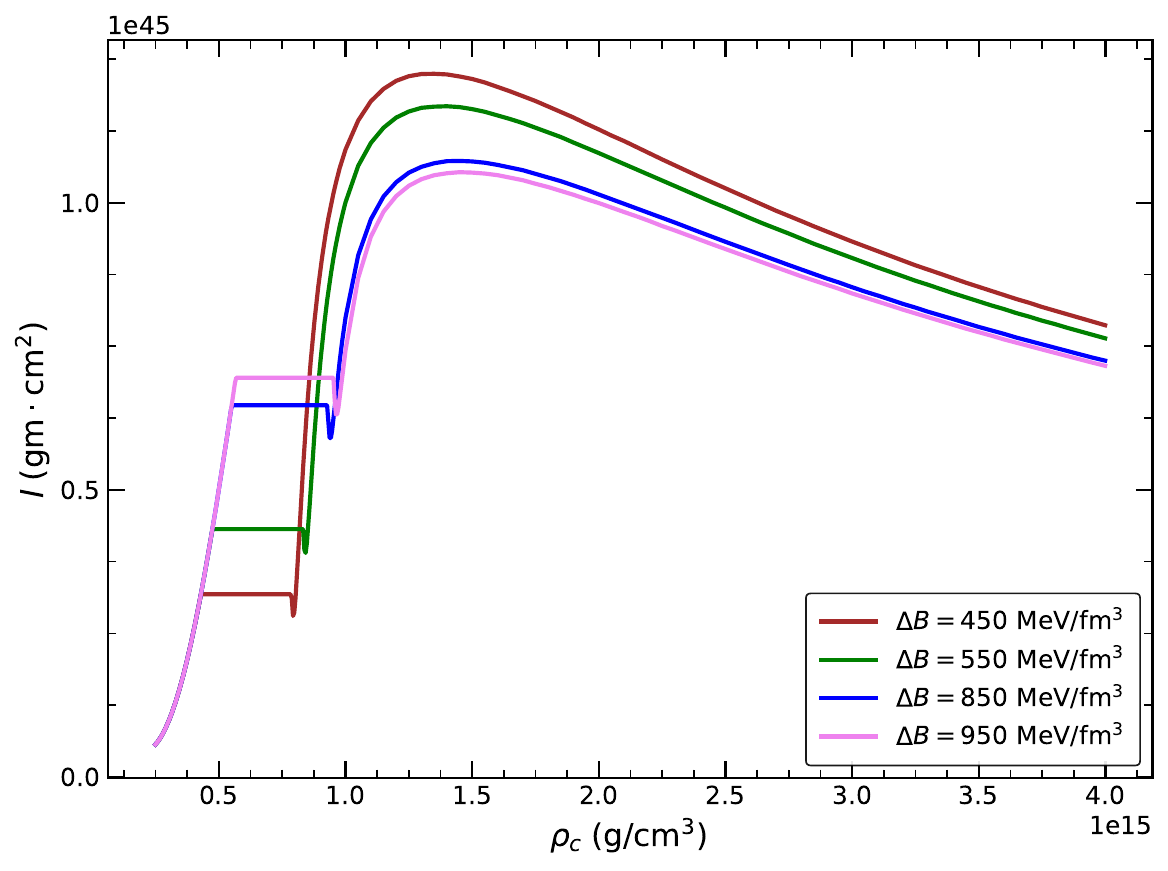}
            \caption{}
            \label{fig:8c}
        \end{subfigure}
        &
        \begin{subfigure}{0.52\textwidth}
            \centering
            \includegraphics[width=\textwidth]{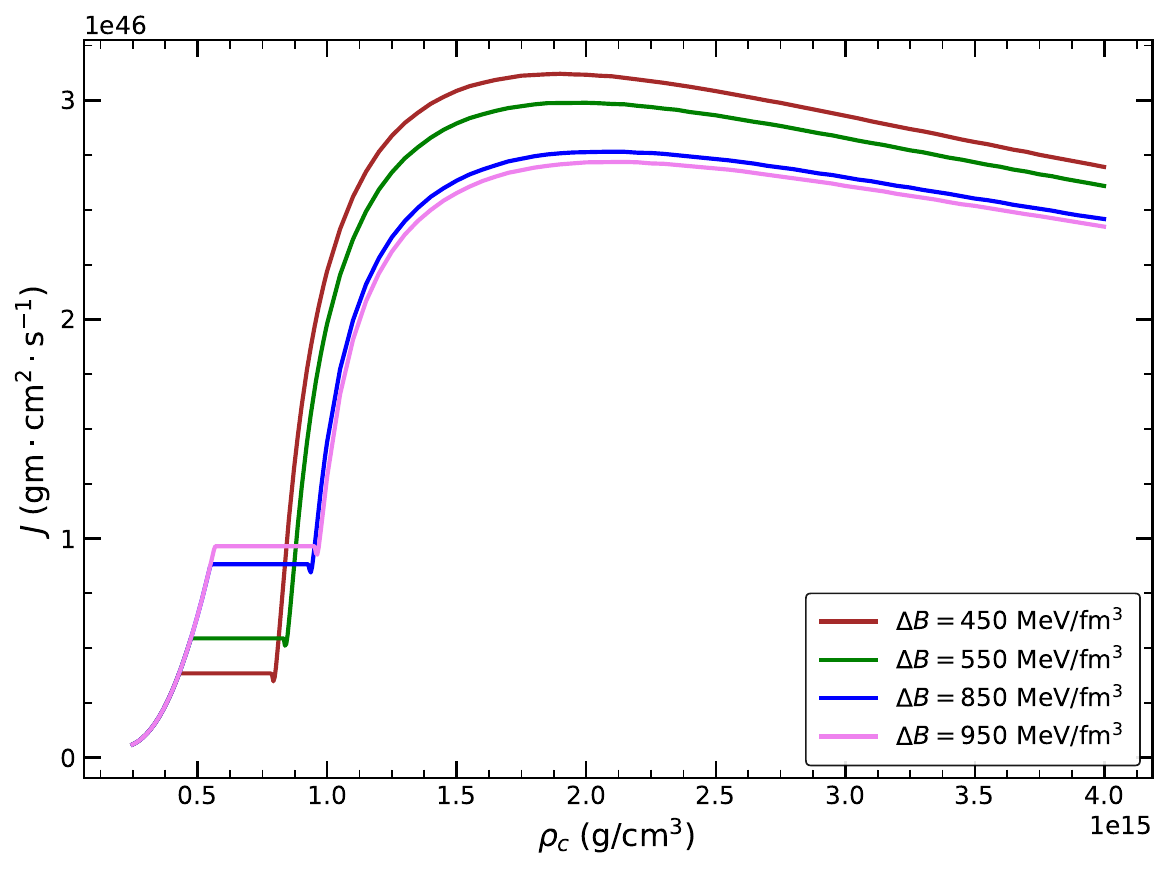}
            \caption{}
            \label{fig:8d}
        \end{subfigure}
    \end{tabular}
    \caption{(a) Moment of inertia as a function of mass for HS sequences obtained with a density-dependent bag pressure for several choices of $\Delta B$, with $B_{as}=10\,\mathrm{MeV\,fm^{-3}}$ and $\beta=0.2$ held fixed. (b) Angular momentum vs mass for HS configurations for same set of models.  (c) Moment of inertia vs central density and (d) angular momentum vs central density of HS configurations for same set of models. }
    \label{fig:8}
\end{figure}

\begin{figure}[!th]
    \centering
    \includegraphics[width=0.8\textwidth]{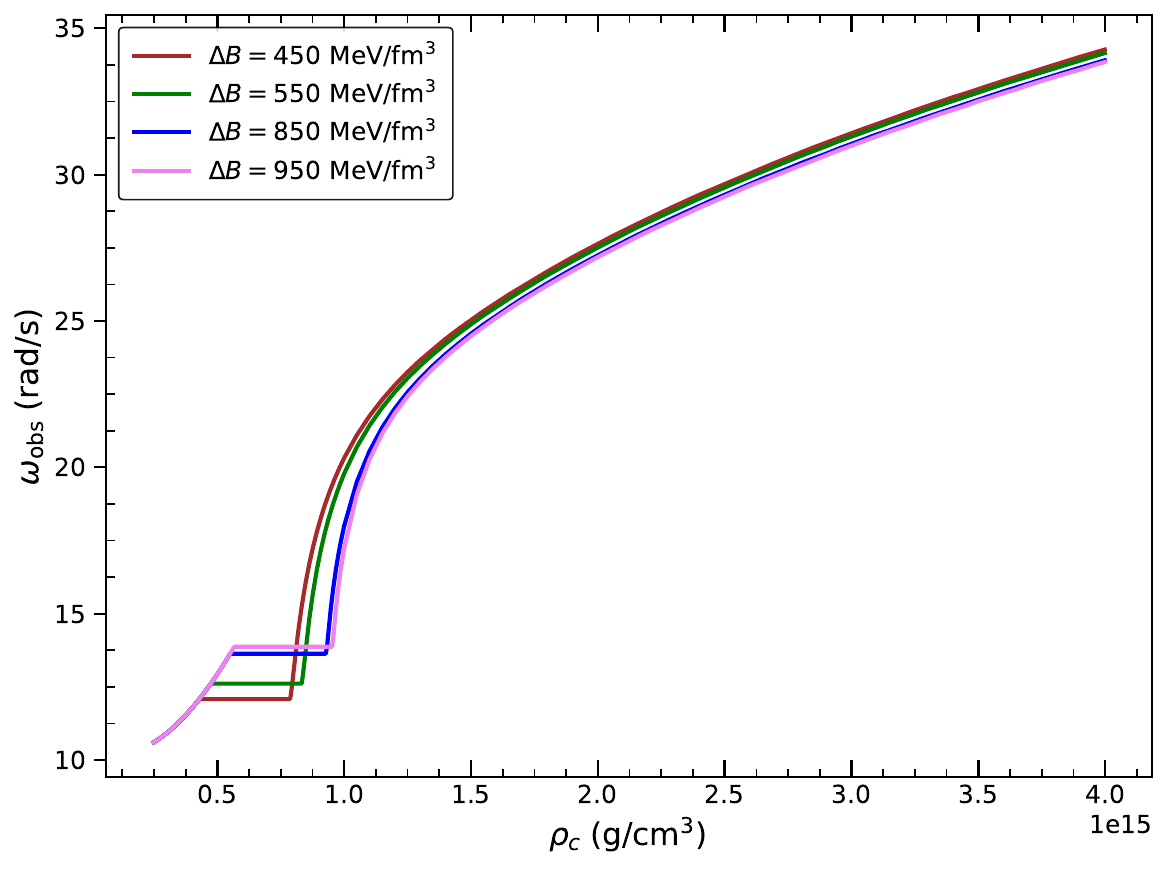}
    \caption{Observed angular frequency as a function of central density of HS sequences with varying $\Delta B$ at fixed
             $B_{as} = 10\,\mathrm{MeV\,fm^{-3}}$ and $\beta = 0.2$ (for $\bar\omega(0)=10\,\mathrm{rad\,s^{-1}}$).}
    \label{fig:9}
\end{figure}

Figs.~\ref{fig:8} and ~\ref{fig:9} illustrate the dependence of the angular momentum, moment of inertia, and observed frequency on $\Delta B$ respectively, in analogy with Figs.~\ref{fig:3} and ~\ref{fig:4}. As shown in Figs.~\ref{fig:8a} and \ref{fig:8b}, increasing $\Delta B$ yields smaller moments of inertia and angular momenta at a given stellar mass, consistent with the more compact configurations found above (Fig.~\ref{fig:7d}). Each sequence reaches a maximum close to the maximum-mass configuration and then bends back along the unstable branch. Figures~\ref{fig:8c} and \ref{fig:8d} show that, after the hadron--quark transition, the curves rise with the central density $\rho_c$,

  attain a peak, and subsequently decrease along the unstable branch. Both the transition density and the plateau level (marking the conversion from hadronic to quark matter) increases with $\Delta B$. Moreover, as a function of the central density the observed frequency $\omega_{\mathrm{obs}}$ (Fig.~\ref{fig:9}) has a higher plateau for larger $\Delta B$, while the curves almost coincide beyond the transition.

\begin{figure}[H]
    \centering
    \begin{subfigure}{0.33\textwidth}
        \centering
        \includegraphics[width=\textwidth]{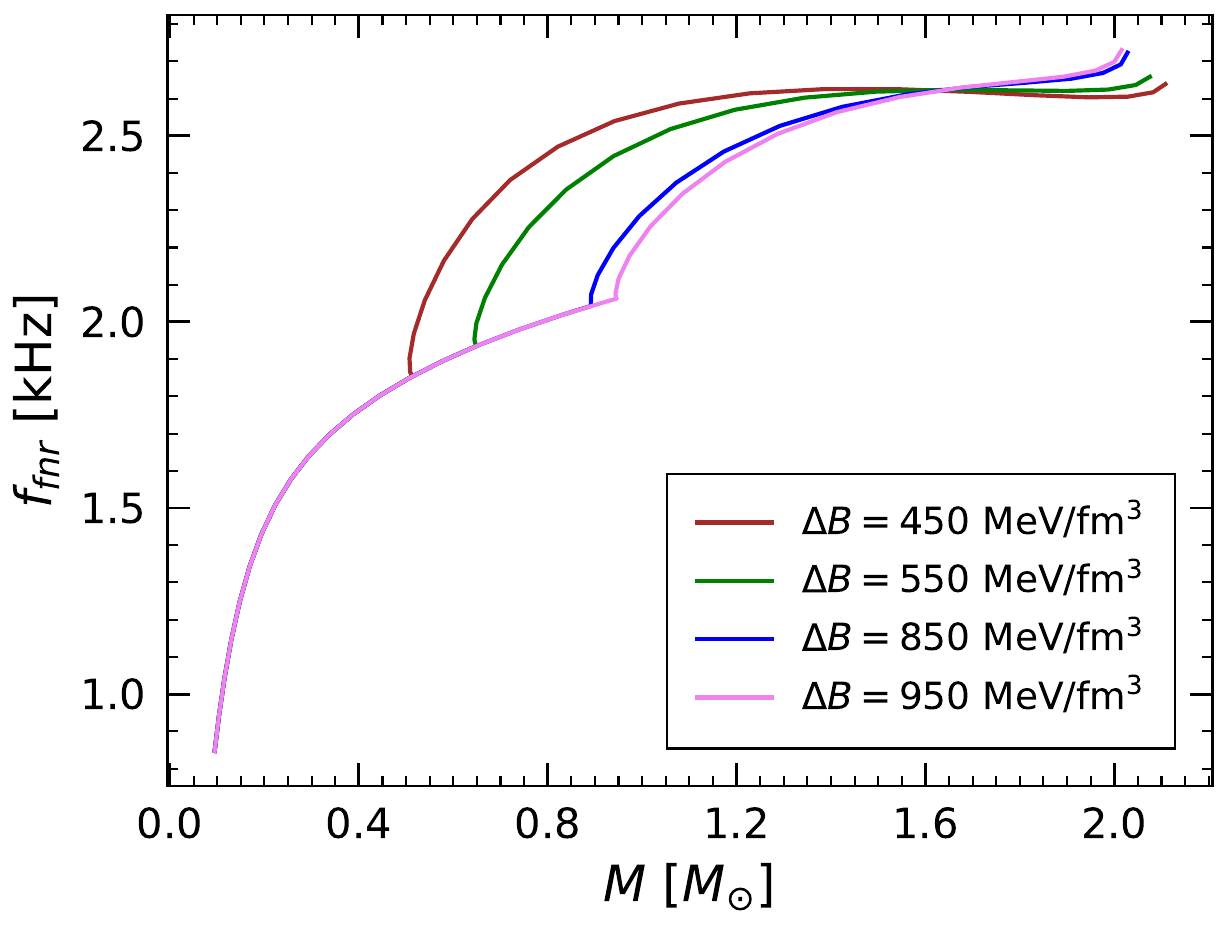}
        \caption{}
        \label{fig:10a}
    \end{subfigure}\hfill
    \begin{subfigure}{0.33\textwidth}
        \centering
        \includegraphics[width=\textwidth]{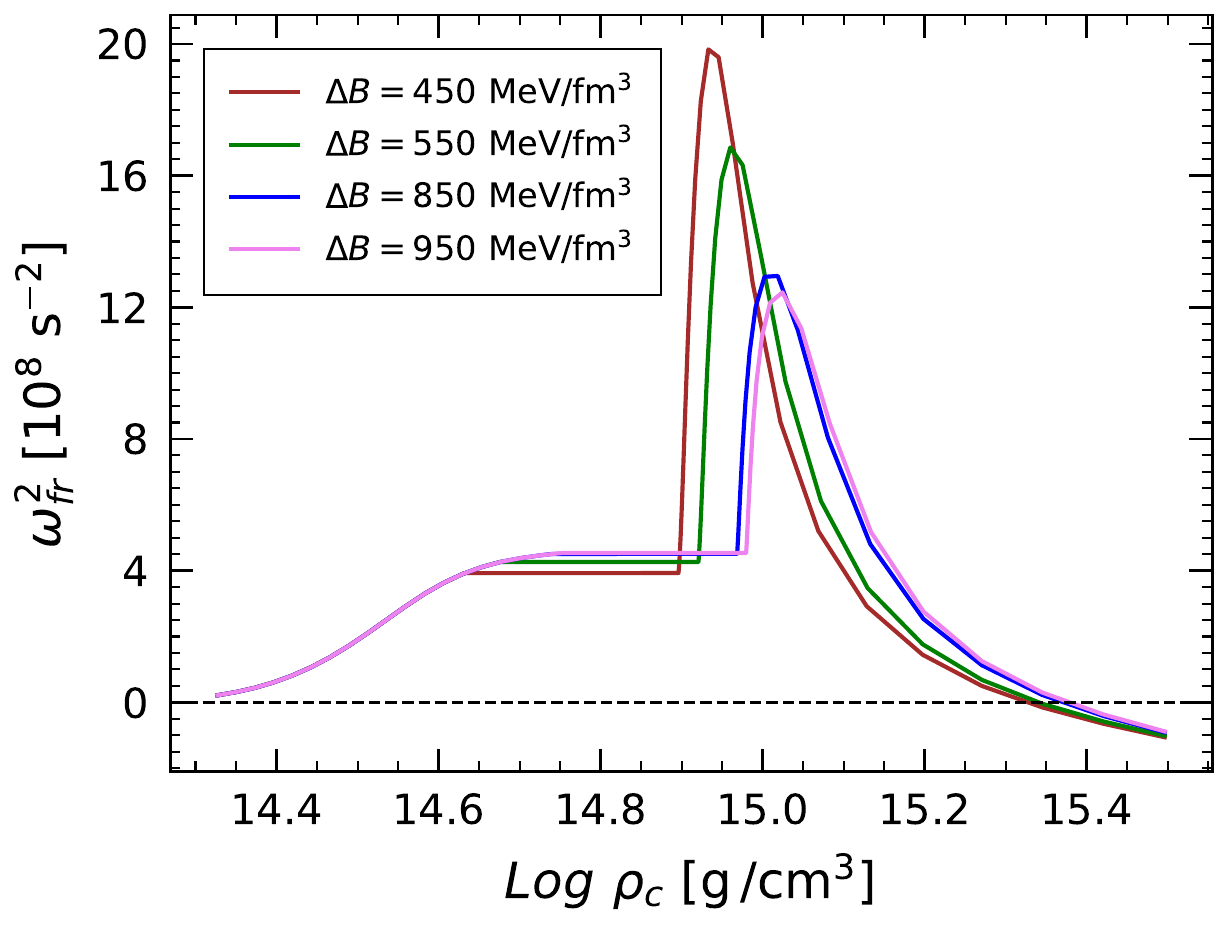}
        \caption{}
        \label{fig:10b}
    \end{subfigure}\hfill
    \begin{subfigure}{0.33\textwidth}
        \centering
        \includegraphics[width=\textwidth]{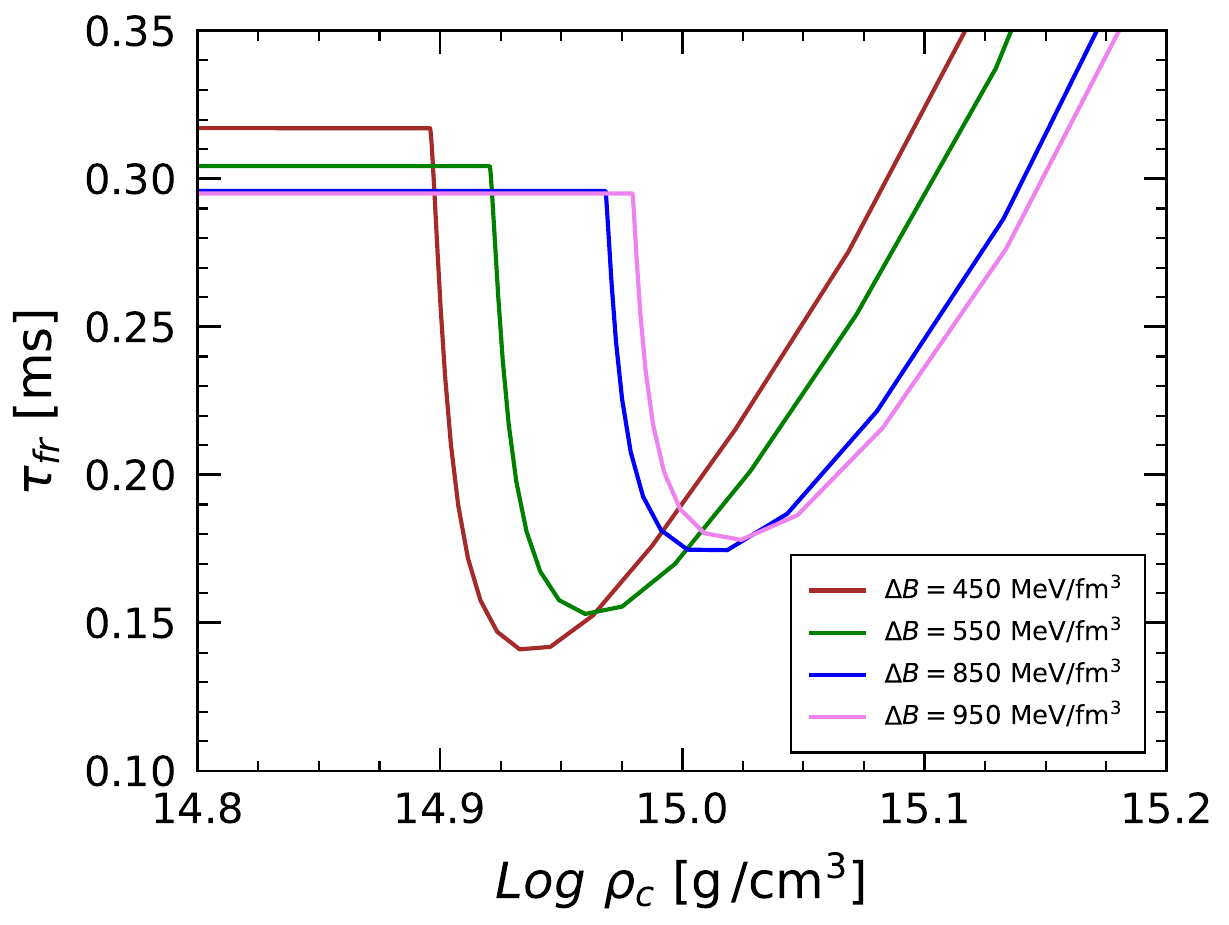}
        \caption{}
        \label{fig:10c}
    \end{subfigure}
    \caption{(a) Fundamental non-radial frequency as a function of mass for HSs obtained with a density-dependent bag pressure for several choices of $\Delta B$, with $B_{as}=10\,\mathrm{MeV\,fm^{-3}}$ and $\beta=0.2$ held fixed.(b) Squared frequency of the fundamental radial pulsation mode ($w_{fr}^2$) as a function of central density $\rho_c$ for same choices of bag model parameters. (c) Radial oscillation period ($\tau_{fr}$) as a function of central density $\rho_c$ for same choices of bag model parameters. }
    \label{fig:10}
\end{figure}

Fig.~\ref{fig:10a} shows the fundamental non-radial mode frequency, $f_{\mathrm{fnr}}$, as a function of gravitational mass for HS sequences computed at fixed $B_{as}=10\,\mathrm{MeV\,fm^{-3}}$ and $\beta=0.2$, while varying $\Delta B$. The qualitative dependence on the phase transition closely mirrors that in Fig.~\ref{fig:5a}. At $M=1.0\,M_{\odot}$, $f_{\mathrm{fnr}}$ decreases from $2.56$ to $2.23\,\mathrm{kHz}$ as $\Delta B$ increases from $450$ to $950\,\mathrm{MeV\,fm^{-3}}$, whereas for $M\gtrsim 1.5\,M_{\odot}$ all curves converge around $2.6$--$2.7\,\mathrm{kHz}$. In Fig.~\ref{fig:10b}, the squared frequency of the fundamental radial mode, $\omega_{\mathrm{fr}}^{2}$, develops a pronounced peak immediately after the hadron--quark transition over a narrow interval in central density, and then drops to zero at the central density corresponding to the maximum-mass configuration, signalling the onset of radial instability, in analogy with Fig.~\ref{fig:5b}. The peak height is typically $\sim 3$--$5$ times the hadronic value. 
Increasing $\Delta B$ reduces the peak amplitude and shifts the critical central density for the stability--instability transition to larger values. Figure~\ref{fig:10c} displays the corresponding radial oscillation period, $\tau_{\mathrm{fr}}=2\pi/\omega_{\mathrm{fr}}$, whose behavior is again similar to that in Fig.~\ref{fig:5c}. After passing through a minimum, $\tau_{\mathrm{fr}}$ increases rapidly and diverges as $\omega_{\mathrm{fr}}^{2}\to 0$. Notably, the minimum of $\tau_{\mathrm{fr}}$ moves to higher central densities as $\Delta B$ is increased, consistent with the transition and the associated stability boundary occurring at larger $\rho_c$ for larger $\Delta B$. Therefore, a smaller $\Delta B$ produces the shortest oscillation periods and triggers instability at lower $\rho_c$, while a larger $\Delta B$ shifts both effects to higher $\rho_c$.
\begin{figure}[H]
    \centering
    \begin{tabular}{cc}
       \includegraphics[scale=0.50]{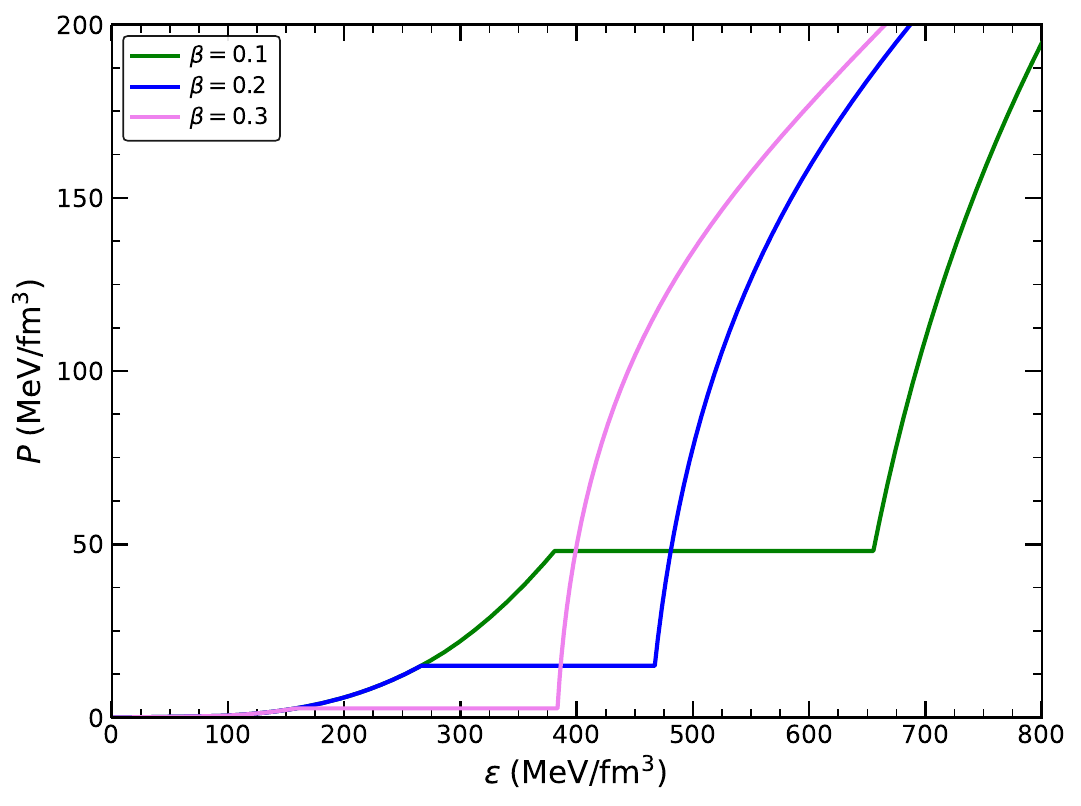}    
    \end{tabular}
    \caption{HS EoSs with density-dependent bag pressure, showing the effect of varying $\beta$ at fixed $B_{as}\,=\,10\,\mathrm{MeV\,fm^{-3}}$ and $\Delta B=550\,MeV.fm^{-3}$.}
    \label{fig:11}
\end{figure}

\begin{figure}[H]
    \centering
    \begin{tabular}{@{}cc@{}}
        \begin{subfigure}{0.52\textwidth}
            \centering
            \includegraphics[width=\textwidth]{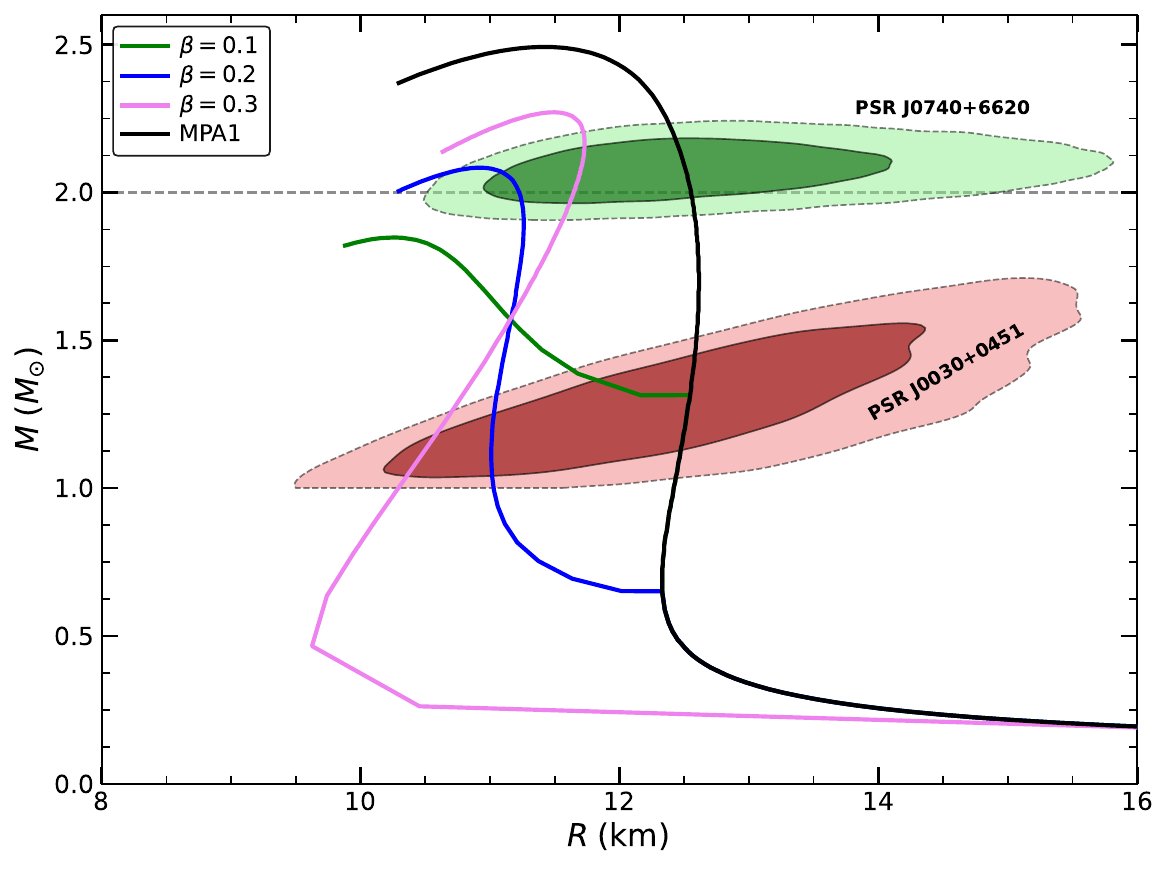}
            \caption{}
            \label{fig:12a}
        \end{subfigure}
        &
        \begin{subfigure}{0.52\textwidth}
            \centering
            \includegraphics[width=\textwidth]{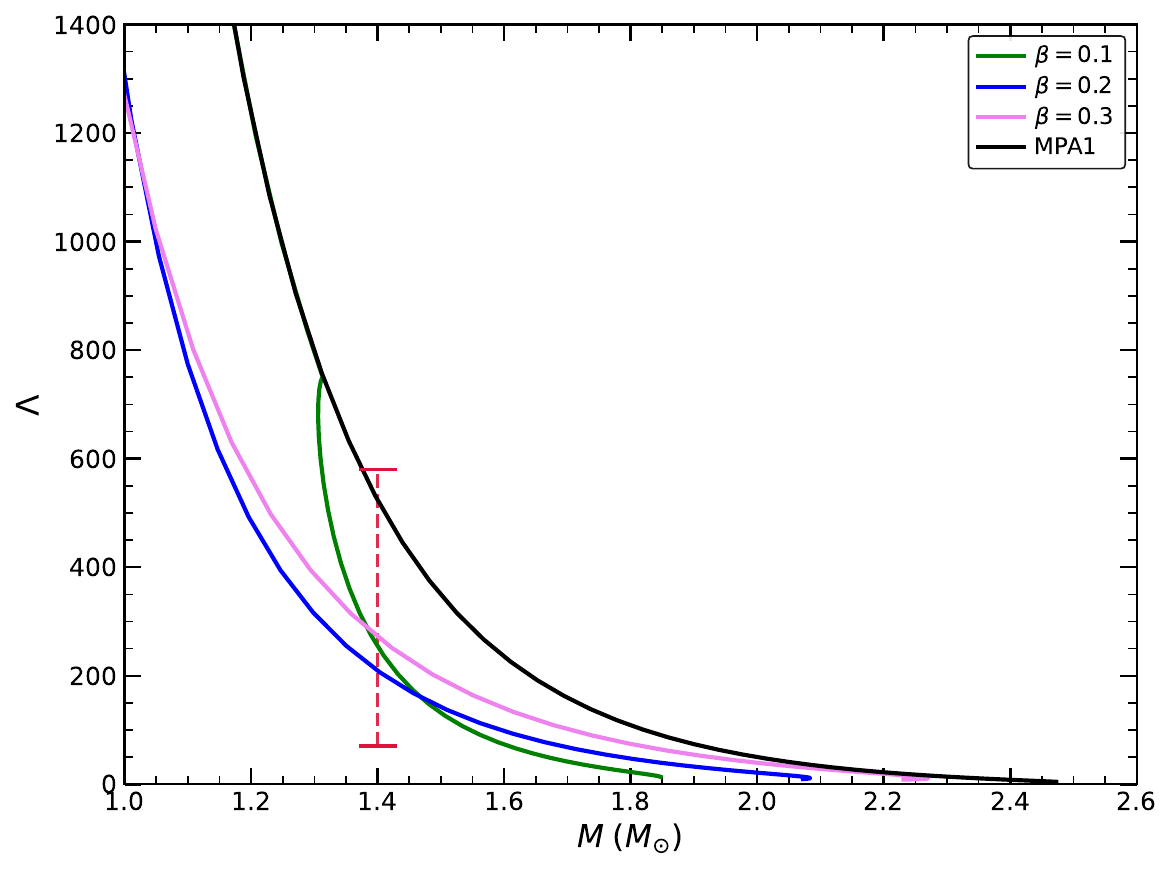}
            \caption{}
            \label{fig:12b}
        \end{subfigure}
        \\[6pt]   
        \begin{subfigure}{0.52\textwidth}
            \centering
            \includegraphics[width=\textwidth]{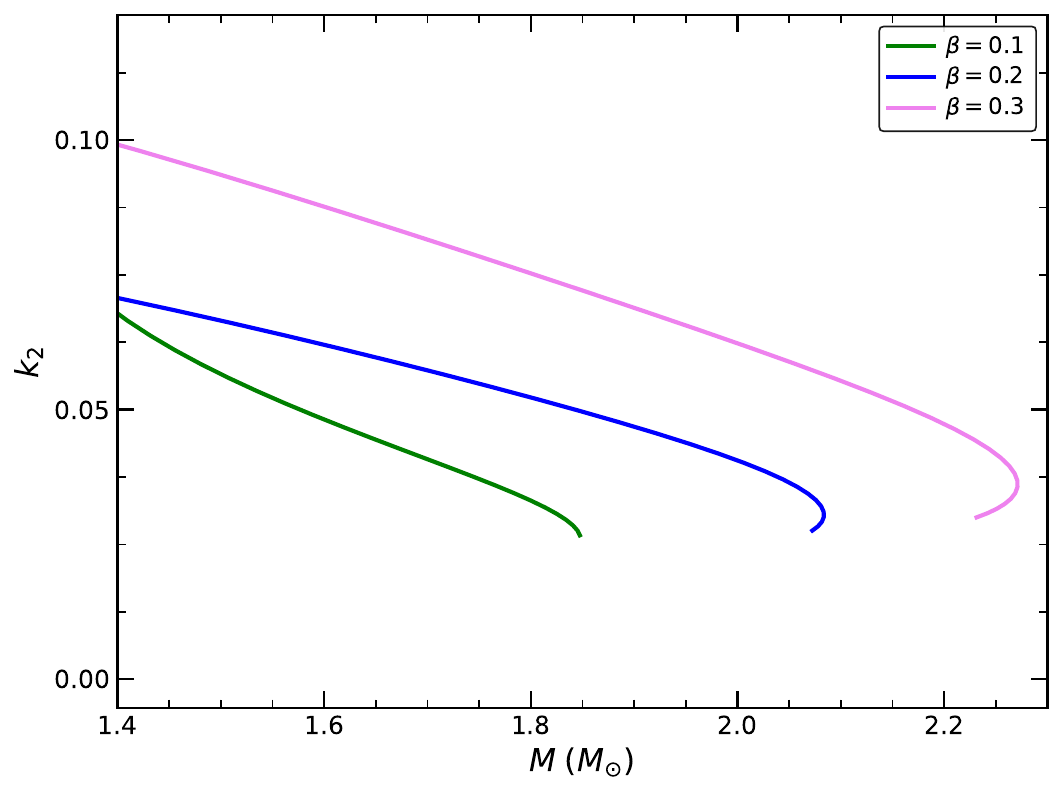}
            \caption{}
            \label{fig:12c}
        \end{subfigure}
        &
        \begin{subfigure}{0.52\textwidth}
            \centering
            \includegraphics[width=\textwidth]{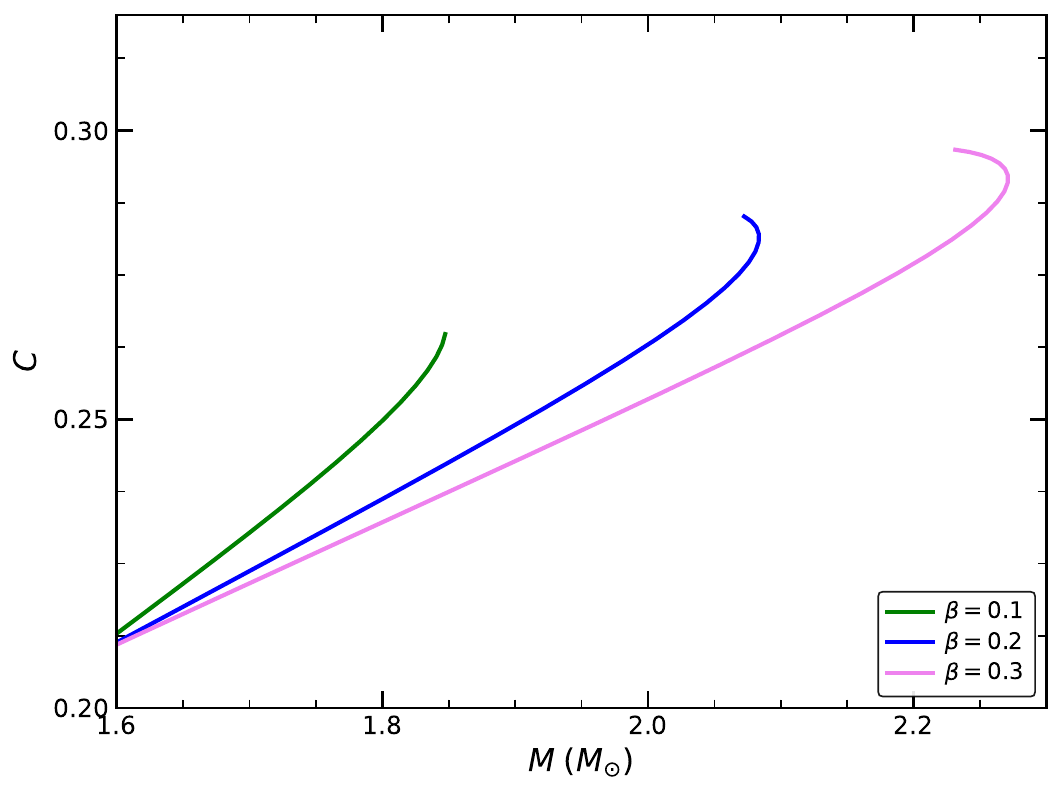}
            \caption{}
            \label{fig:12d}
        \end{subfigure}
    \end{tabular}
    \caption{(a) Mass--radius relations for HSs obtained with a density-dependent bag pressure for several choices of $\beta$, with $B_{as}=10\,\mathrm{MeV\,fm^{-3}}$ and $\Delta B=550\,MeV.fm^{-3}$ held fixed. The dashed horizontal line at $2.0\,M_\odot$ marks the observational lower limit on the maximum mass of HSs. Dark (light) red and dark (light) green shaded regions show the $1\sigma$ ($2\sigma$) NICER credible intervals for PSR~J0030+0451 and PSR~J0740+6620, respectively. (b) Corresponding tidal deformability versus mass; the red vertical dashed line indicates the GW170817 bound on $\Lambda_{1.4}$. (c) Tidal Love number $k_2$ as a function of mass for the same models. (d) Compactness $C=M/R$ versus mass for the same models.}
    \label{fig:12}
\end{figure}

\begin{figure}[H]
    \centering
    \begin{tabular}{@{}cc@{}}
        \begin{subfigure}{0.54\textwidth}
            \centering
            \includegraphics[width=\textwidth]{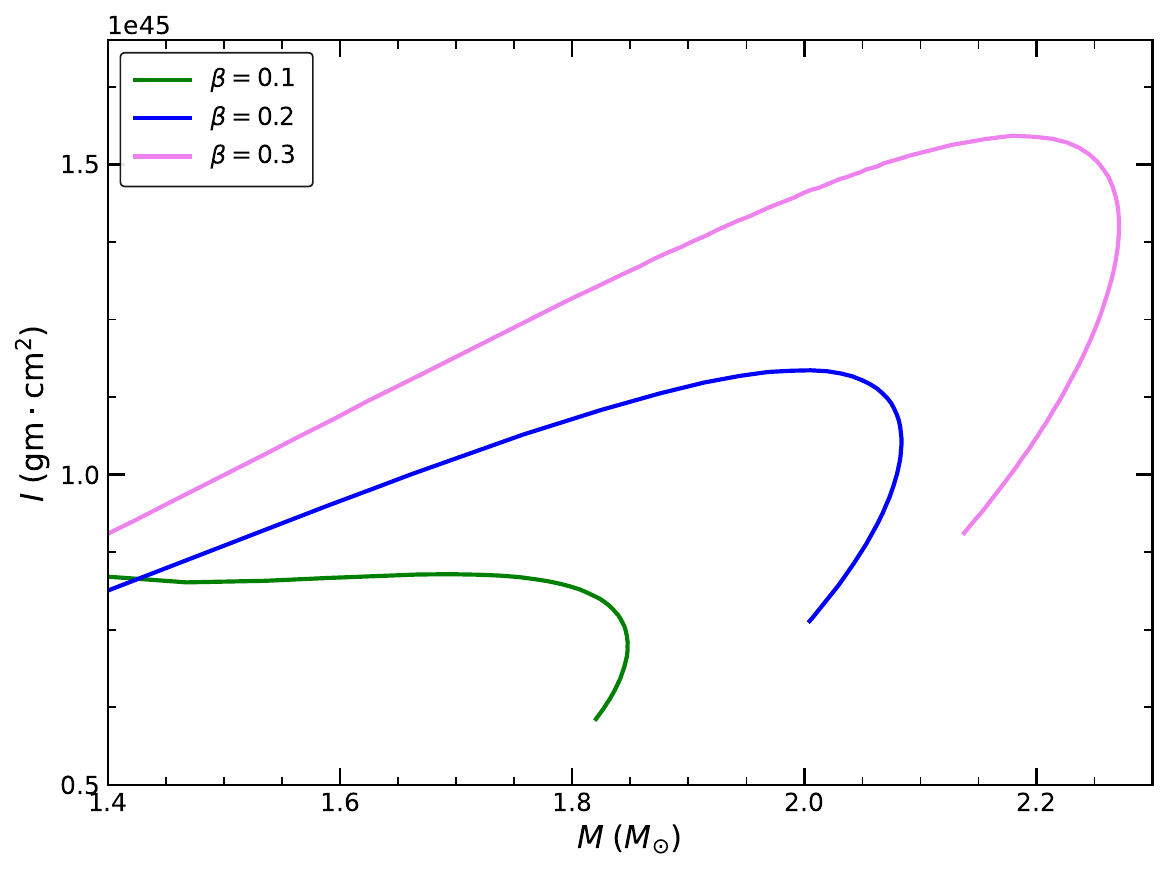}
            \caption{}
            \label{fig:13a}
        \end{subfigure}
        &
        \begin{subfigure}{0.54\textwidth}
            \centering
            \includegraphics[width=\textwidth]{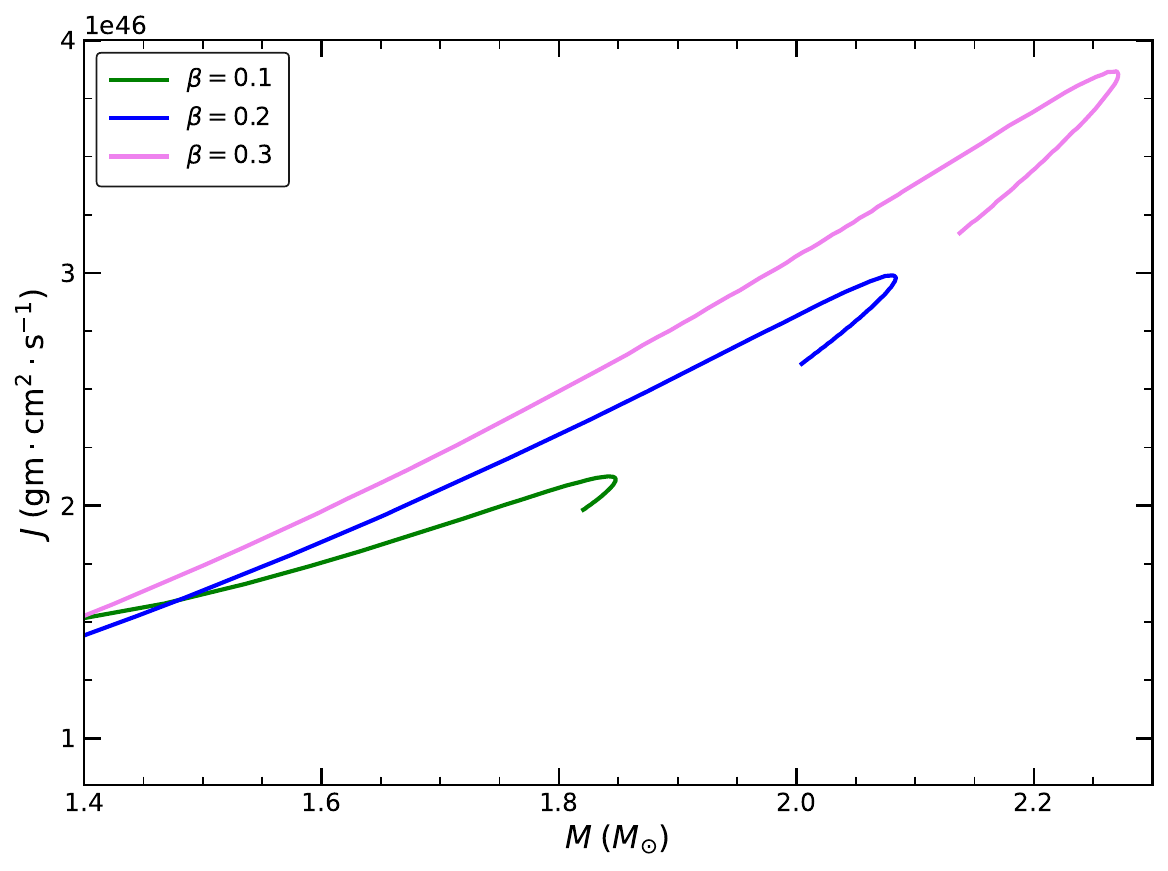}
            \caption{}
            \label{fig:13b}
        \end{subfigure}
        \\[6pt]   
        \begin{subfigure}{0.54\textwidth}
            \centering
            \includegraphics[width=\textwidth]{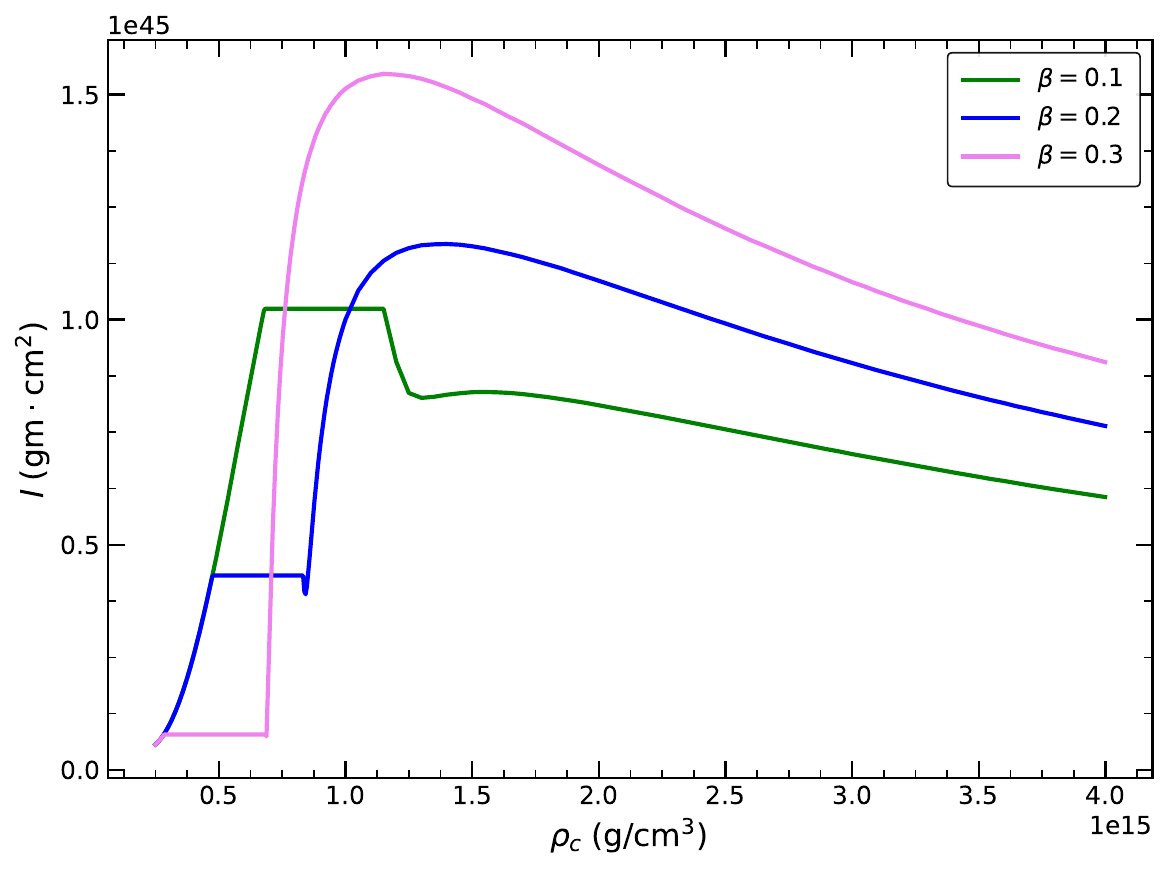}
            \caption{}
            \label{fig:13c}
        \end{subfigure}
        &
        \begin{subfigure}{0.54\textwidth}
            \centering
            \includegraphics[width=\textwidth]{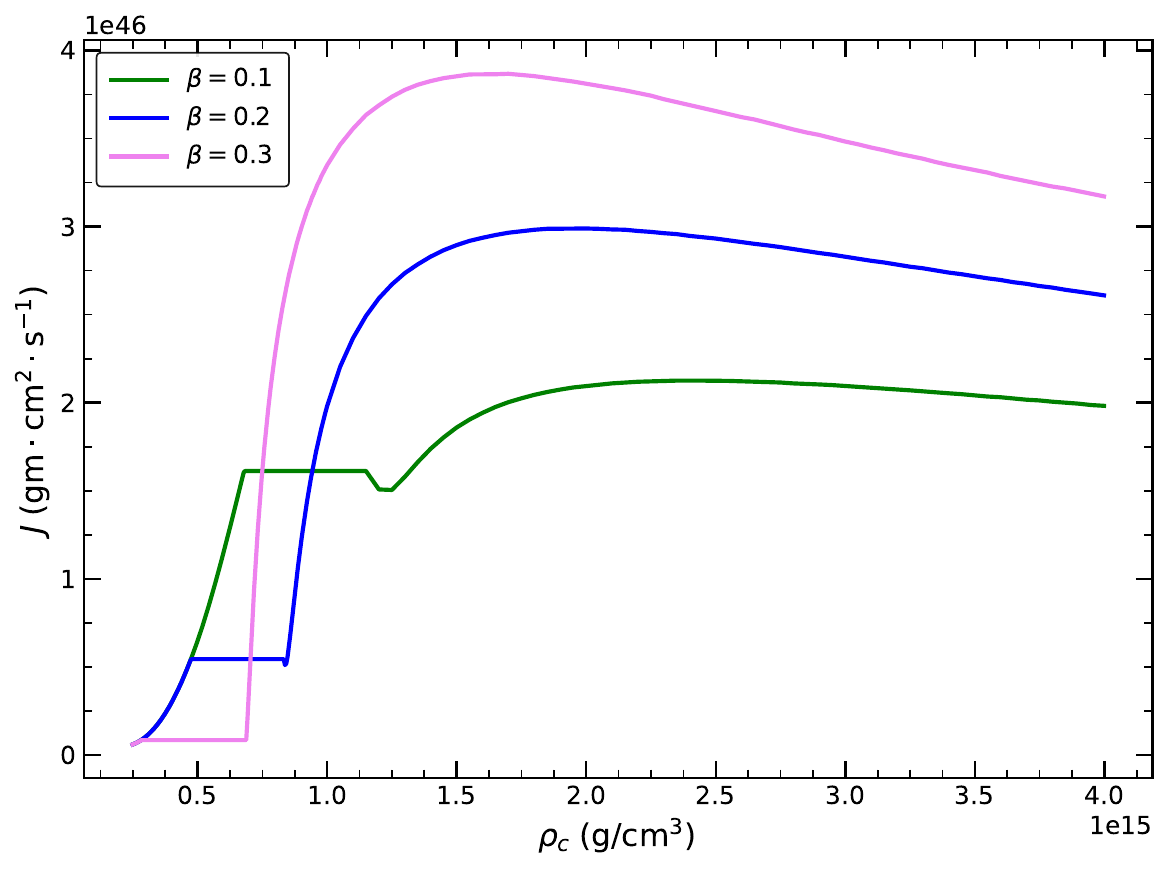}
            \caption{}
            \label{fig:13d}
        \end{subfigure}
    \end{tabular}
    \caption{(a) Moment of inertia as a function of mass for HSs obtained with a density-dependent bag pressure for several choices of $\beta$, with $B_{as}=10\,\mathrm{MeV\,fm^{-3}}$ and $\Delta B=550MeV.fm^{-3}$ held fixed. (b) Angular momentum vs mass for HS configurations for same set of models.  (c) Moment of inertia vs central density and (d) Angular momentum vs central density of HS configurations for same set of models. }
    \label{fig:13}
\end{figure}

\begin{figure}[H]
    \centering
    \includegraphics[width=0.8\textwidth]{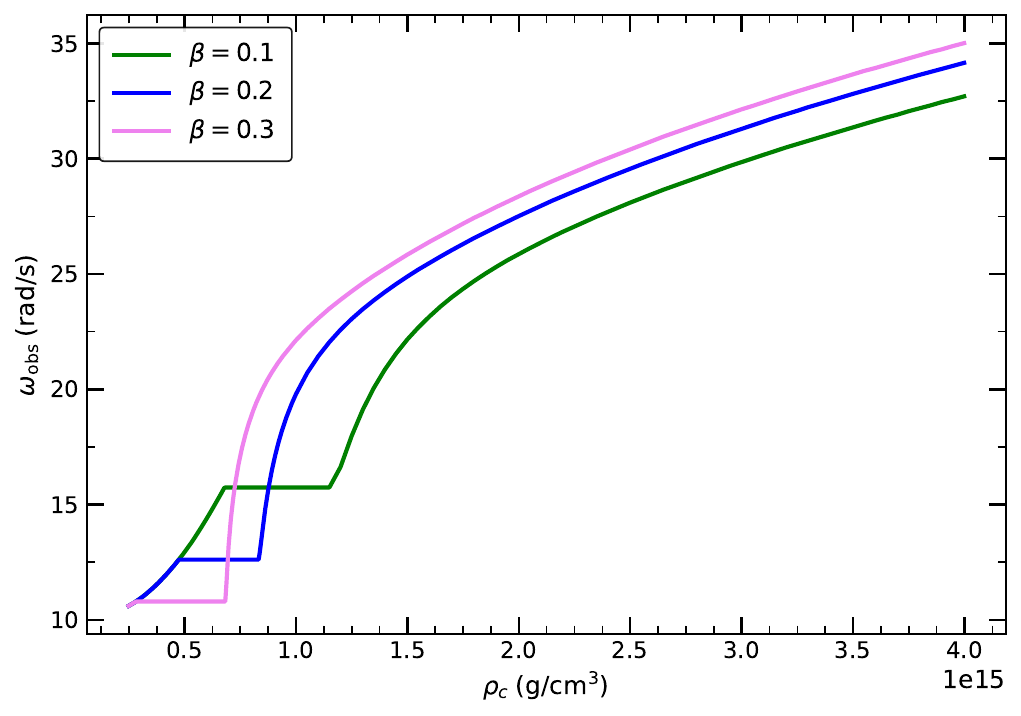}
    \caption{Observed angular frequency ($\omega_{obs}$) as a function of central density ($\rho_c$) of HS sequences with varying $\beta$ at fixed
             $B_{as} = 10\,\mathrm{MeV\,fm^{-3}}$ and $\Delta B=550 MeV.fm^{-3}$(for $\bar\omega(0)=10\,\mathrm{rad\,s^{-1}}$).}
    \label{fig:14}
\end{figure}

Finally, we constrain the parameter $\beta$ by constructing HS configurations at fixed $(B_{as},\Delta B)=(10,550)$. From the hybrid EoS in Fig.~\ref{fig:11} and the corresponding mass--radius relations in Fig.~\ref{fig:12a}, we find that increasing $\beta$ leads to a larger maximum mass, while both the transition density and the transition mass $M_t$ decrease. For $\beta=0.1$, the NICER constraint for PSR~J0740+6620 is violated, and the observational lower bound on the maximum mass is not satisfied. As shown in Fig.~\ref{fig:12b}, for fixed $(B_{as},\Delta B)=(10,550)$ the GW170817 constraint on $\Lambda_{1.4}$ is satisfied by all HS configurations across the considered values of $\beta$. From Fig.~\ref{fig:12d} we also see that, at fixed mass, smaller values of $\beta$ yield more compact HS configurations. In Figs.~\ref{fig:13a} and ~\ref{fig:13b} we see that, at a given mass, larger values of $\beta$ lead to larger moments of inertia and angular momenta, respectively. Figs.~\ref{fig:13c} and ~\ref{fig:13d} show that smaller values of $\beta$ correspond to a higher plateau level (indicating the hadron--quark transition), and that beyond the transition, larger  values of $\beta$ yield larger moments of inertia and angular momentum at fixed central density. Fig.~\ref{fig:14} also shows that smaller values of $\beta$ lead to a larger

 transition density. Beyond the transition, $w_{\mathrm{obs}}$ increases monotonically with $\rho_c$, and at fixed $\rho_c$, larger values of $\beta$ yield larger $w_{\mathrm{obs}}$.

\begin{figure}[H]
    \centering
    \begin{subfigure}{0.33\textwidth}
        \centering
        \includegraphics[width=\textwidth]{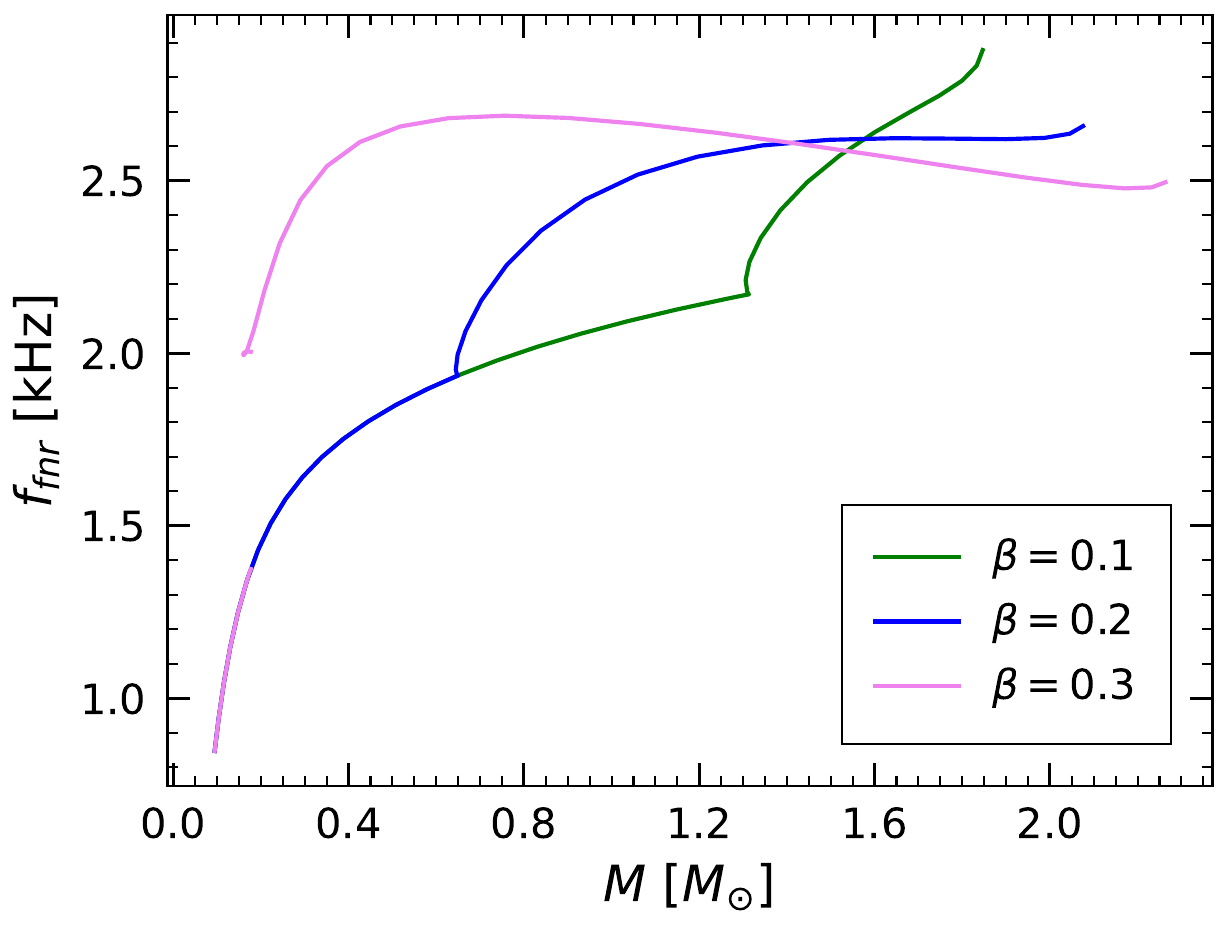}
        \caption{}
        \label{fig:15a}
    \end{subfigure}\hfill
    \begin{subfigure}{0.33\textwidth}
        \centering
        \includegraphics[width=\textwidth]{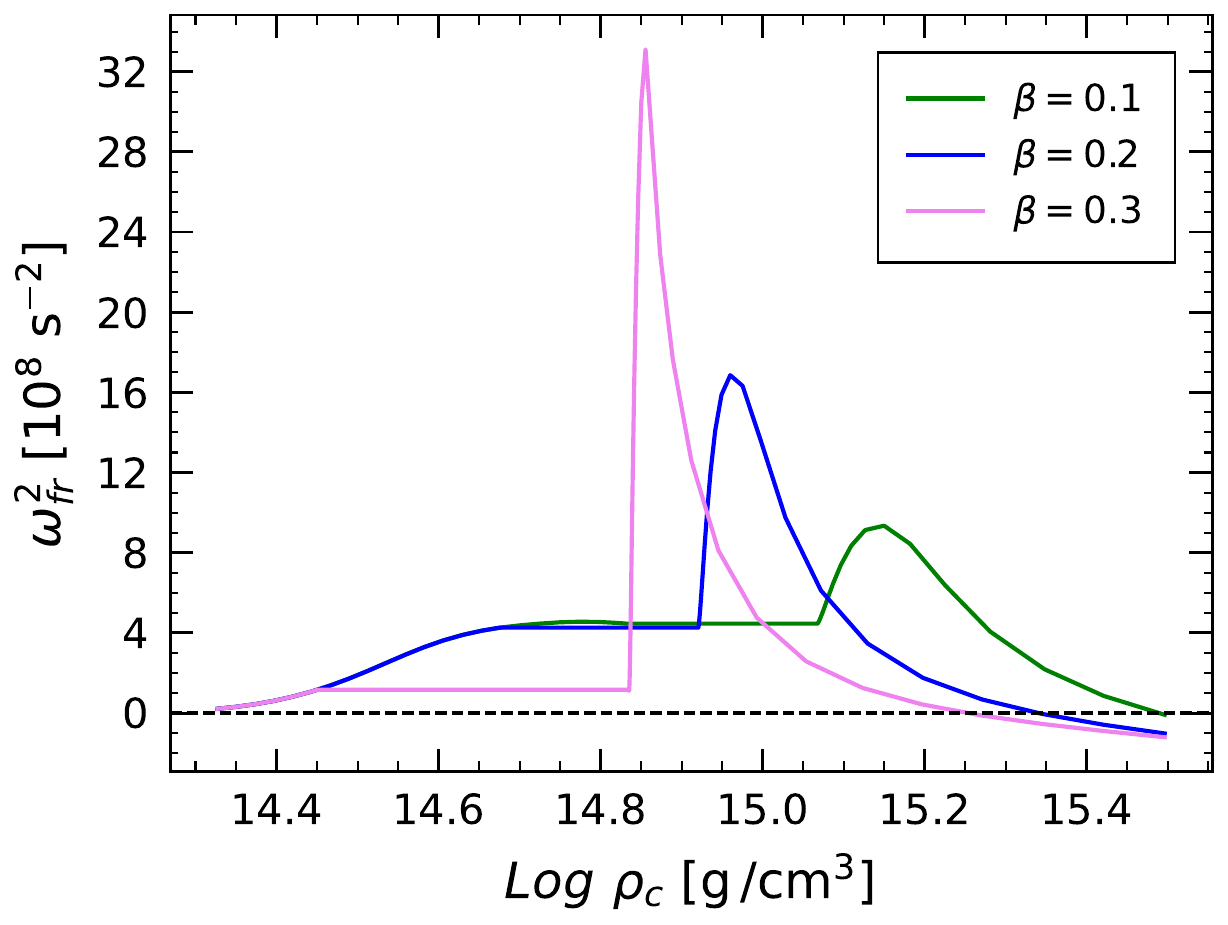}
        \caption{}
        \label{fig:15b}
    \end{subfigure}\hfill
    \begin{subfigure}{0.33\textwidth}
        \centering
        \includegraphics[width=\textwidth]{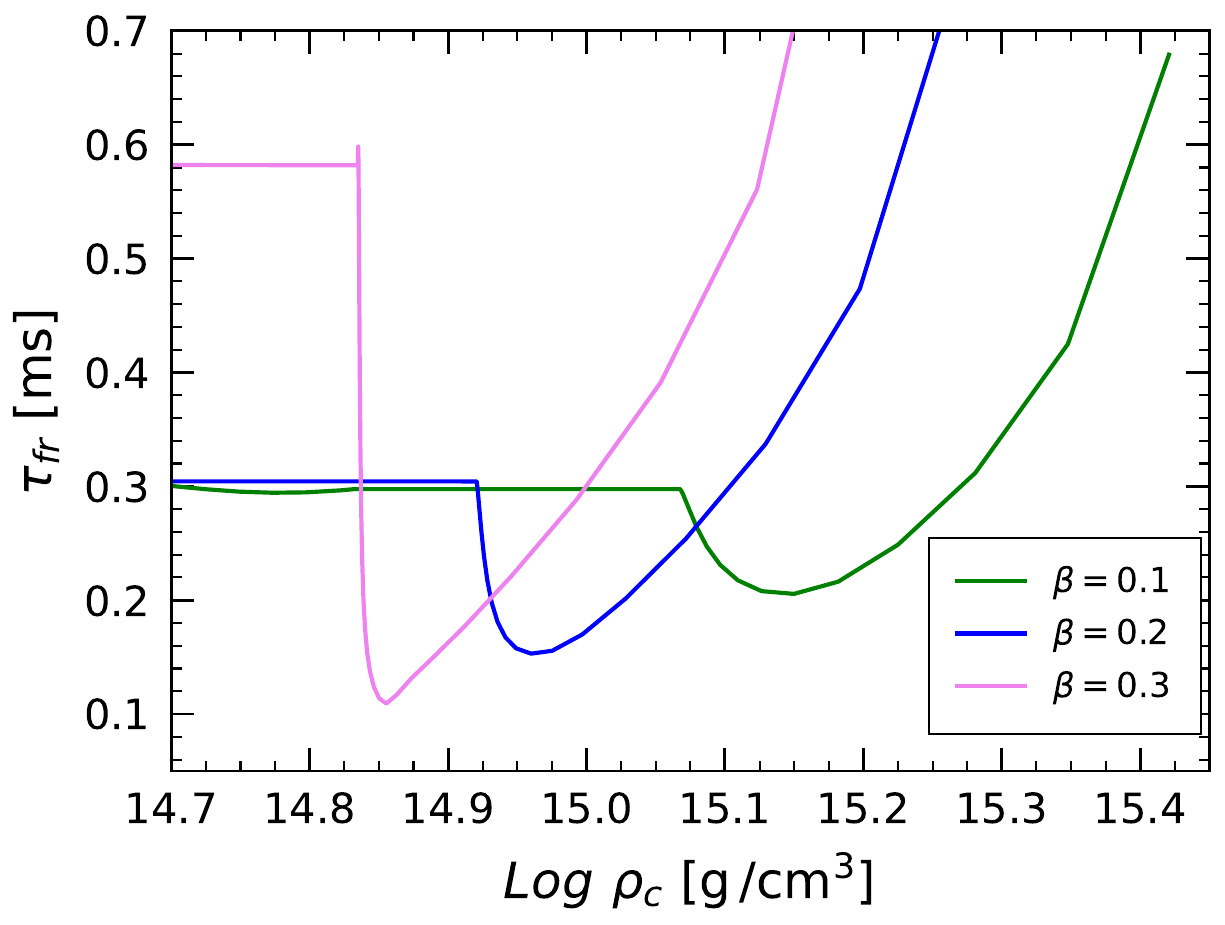}
        \caption{}
        \label{fig:15c}
    \end{subfigure}
    \caption{(a) Fundamental non-radial frequency as a function of mass for HSs obtained with a density-dependent bag pressure for several choices of $\beta$, with $\Delta B=550\,\mathrm{MeV\,fm^{-3}}$ and $B_{as}=10\, MeV.fm^{-3}$ held fixed.(b) Squared frequency of the fundamental radial pulsation mode ($w_{fr}^2$) as a function of central density $\rho_c$ for same choices of bag model parameters. (c) Radial oscillation period ($\tau_{fr}$) as a function of central density $\rho_c$ for same choices of bag model parameters. }
    \label{fig:15}
\end{figure}

Fig.~\ref{fig:15} shows how varying $\beta$ affects the oscillation characteristics along the HS sequence. In Fig.~\ref{fig:15a}, the fundamental non-radial frequency $f_{fnr}$ generally increases with mass and then saturates at $\sim 2.5$--$2.8\,\mathrm{kHz}$. The curve for $\beta=0.3$ reaches high frequencies already at low masses (e.g., $f_{fnr}\approx 2.7\,\mathrm{kHz}$ at $0.7\,M_{\odot}$) and then slightly flattens toward the high-mass end, decreasing slowly to $\approx 2.50\,\mathrm{kHz}$. The hadronic 

branch of the $\beta=0.1$ curve extends up to $\sim 2.2\,\mathrm{kHz}$ and then rises steeply to $2.88\,\mathrm{kHz}$ at $M_{\max}$. At $1.4\,M_{\odot}$, $f_{fnr}=2.43$, $2.61$, and $2.61\,\mathrm{kHz}$ for $\beta=0.1$, $0.2$, and $0.3$, respectively. The $\beta=0.1$ case thus differs from the other two by only about $7\%$, which is smaller than the typical accuracy of the Cowling approximation, so any such discrimination at $1.4\,M_{\odot}$ should be interpreted with caution. In Fig.~\ref{fig:15b}, the squared frequency of the fundamental radial mode, $\omega_{fr}^2$,
remains positive (stable) over a finite range of central densities. It exhibits a pronounced maximum, about 2-8 times the hadronic branch value. The location of this maximum shifts to higher $\rho_c$ as $\beta$ decreases.
Specifically, a sharp spike appears near $\log\rho_c\approx 14.8$ for $\beta=0.3$, a broader peak arises around $\log\rho_c\approx 15.0$ for $\beta=0.2$, and a smoother peak occurs near
$\log\rho_c\approx 15.2$ for $\beta=0.1$. At higher densities, $\omega_{fr}^2$ decreases and approaches the stability boundary, $\omega_{fr}^2=0$. Fig.~\ref{fig:15c} shows the radial oscillation period $\tau_{fr}$ (inversely related to $\omega_{fr}$) attaining a minimum near the densities where $\omega_{fr}^2$ peaks, and then increasing sharply as $\omega_{fr}^2\to 0$. Overall, larger $\beta$ yields the shortest-period oscillations and reaches the onset of instability at lower $\rho_c$, whereas smaller $\beta$ delays both to higher $\rho_c$.

\section{Conclusions}\label{sec:Conclusions}
We investigated the imprints of a density-dependent MIT bag model on the static, rotational, and oscillation properties of HSs by coupling the  quark phase to the stiff MPA1 hadronic EoS and implementing a sharp first-order hadron--quark transition through a Maxwell construction. The density dependence of the bag pressure, $B(\rho)=B_{as}+(B_0-B_{as})\exp[-\beta(\rho/\rho_0)^2]$, allowed us to disentangle how the asymptotic value $B_{as}$, the vacuum shift $\Delta B\equiv B_0-B_{as}$, and the decay parameter $\beta$ reshape the HS EoS, the onset of deconfinement, and the resulting macroscopic signatures. By confronting the computed sequences with the current multimessenger constraints from massive pulsars, GW170817, and NICER radius measurements, we identified the regions of parameter space that remain viable while also highlighting which observables are most sensitive to the presence and growth of a quark core.

For the static sector, the mass-radius and tidal deformability systematics show that all three bag-model parameters primarily act by shifting the transition point and by controlling the stiffness of the post-transition branch. At fixed values of $\Delta B$ and $\beta$, decreasing $B_{as}$ stiffens the quark-matter branch immediately after the deconfinement and tends to increase the maximum mass while producing less compact configurations at fixed gravitational mass. In contrast, varying $\Delta B$ more strongly modulates the transition density and the transition mass, with smaller $\Delta B$ favoring earlier onset of quark matter and larger supported maximum masses in our setup.
The parameter $\beta$ determines how rapidly the bag pressure decreases with density and therefore regulates the degree to which the quark phase approaches its asymptotic behavior across the density range relevant for stable stars. Increasing $\beta$ generally shifts the sequences toward larger maximum masses and lower transition densities. Across all investigated cases, the tidal deformability $\Lambda_{1.4}$ for a $1.4\,M_\odot$ configuration remained compatible with the GW170817 bound, while the $2\,M_\odot$ requirement and the NICER mass--radius credible regions provided the more discriminating constraints, excluding the softest combinations where the hybrid branch cannot sustain heavy pulsars.

In the slow-rotation regime, we computed the frame dragging and extracted the angular momentum, moment of inertia, and observed angular velocity for sequences normalized by a fixed central value of $\bar\omega(0)$. The rotational observables track the compactness changes induced by deconfinement in a characteristic way. The moment of inertia and angular momentum increase along the stable branch, develop a flattening associated with the transition region, and then peak near the maximum-mass configuration before turning back on the unstable branch. Parameter variations that yield more compact stars at a given mass systematically reduce the moment of inertia and angular momentum, while those that extend the stable hybrid branch to larger masses allow larger peak values. The appearance of plateaus and mild dips in $I(\rho_c)$ and $J(\rho_c)$ around the transition provides an additional, physically transparent diagnostic of a sharp interface, complementary to the static $M$--$R$ and $\Lambda$ trends. The observed angular velocity inferred at infinity rises monotonically with central density and exhibits a transition-related plateau followed by a sharper growth once a quark core develops, reflecting enhanced frame dragging in more compact configurations.

For stellar oscillations, we analyzed both the fundamental $\ell=2$ non-radial mode within the Cowling approximation and the fundamental radial mode that diagnoses dynamical stability. The non-radial $f$-mode frequency is continuous through the onset of deconfinement but typically steepens with mass after the transition, consistent with the increase in mean density as a quark core forms. This behavior indicates that, even in the simplified Cowling treatment, the $f$-mode can serve as a sensitive tracer of the presence of a high-density component when interpreted together with independent mass and radius information.
The fundamental radial mode exhibits the expected stability pattern, remaining real and positive along the stable branch and crossing zero at the maximum-mass configuration. A robust feature across the considered parameter variations is a pronounced post-transition enhancement of $\omega_{fr}^2$ over a narrow density interval, followed by a decrease toward marginal stability. Correspondingly, the radial period attains a minimum and then diverges as $\omega_{fr}^2\to 0$. The location and prominence of these features shift systematically with $(B_{as},\Delta B,\beta)$, demonstrating that the density dependence of the bag pressure leaves measurable imprints not only on bulk structure but also on dynamical response.

Taken together, our results emphasize that the density-dependent bag model provides a compact but flexible framework in which the onset density of quark matter, the stiffness of the hybrid branch, and the star's dynamical fingerprints can be tuned in correlated ways.  Within the present assumptions of a sharp interface and non-interacting quarks in the bag model, we find that multimessenger bounds already carve out a nontrivial allowed domain, while additional observables such as the moment of inertia and oscillation frequencies add orthogonal sensitivity to the microphysical parameters. This makes HS phenomenology in density-dependent bag models particularly well suited for joint inference studies that combine electromagnetic, gravitational-wave, and timing measurements.

Looking forward, several extensions would sharpen the robustness of the conclusions and enlarge the model's predictive reach.
A first priority is to broaden the hadronic input beyond MPA1 by systematically sampling modern nucleonic EoS spanning different stiffness, symmetry-energy slopes, and composition, including hyperons and $\Delta$ resonances when consistent with $2\,M_\odot$ constraints, to quantify the degeneracy between hadronic uncertainties and the inferred bag-model parameters.
 On the quark-matter side, incorporating perturbative QCD corrections, repulsive vector interactions, finite strange-quark mass effects beyond the simplest treatment, and possible color-superconducting gaps would allow one to assess which features attributed here to $(B_{as},\Delta B,\beta)$ remain stable under more microscopic descriptions. Because the Maxwell construction represents the large-surface-tension limit, it is also important to repeat the oscillation and rotation analysis under a Gibbs or mixed-phase treatment and to explore how interface physics, including surface tension, charge screening, and possible pasta phases, modifies the plateau features in $I(\rho_c)$ and the behavior of the fundamental modes.

From an observational perspective, the most direct near-term discriminator is likely the moment of inertia of PSR~J0737$-$3039A \cite{Lattimer2005}, which would provide a stringent constraint on compactness at a precisely known mass and could therefore strongly restrict combinations of $(B_{as},\Delta B,\beta)$ that otherwise satisfy $M_{\max}$ and $\Lambda_{1.4}$. Future gravitational-wave detections of NS mergers with improved tidal measurements, together with post-merger spectroscopy and possible constraints on dominant oscillation frequencies, could further probe the transition density and the stiffness of the hybrid branch. Finally, extending the present slow-rotation treatment to rapid rotation and calculating universal relations involving $I$--Love--$Q$ and mode frequencies for the density-dependent bag model would enable a more direct connection between the inferred hybrid-star parameters and the growing set of multimessenger observables expected from next-generation X-ray timing and gravitational-wave facilities.

\section*{Acknowledgements}
M. Kalam acknowledges ICARD, Aliah University, for research facilities, and the Inter-University Centre for Astronomy and Astrophysics (IUCAA), Pune, India, for support through its Associateship programme. M. Kalam also acknowledges partial funding from RDC, Aliah University (Project ID: AURDC/2024-25/PHY/07). M. Molla thanks IUCAA, Pune, India, for providing research facilities during a visit, and acknowledges financial support from the University Grants Commission (UGC) through the Senior Research Fellowship (SRF).

\section*{Data Availability Statement}
This manuscript has no measured data associated; the plots involve data generated by modelling.

\section*{Conflict of interest}
The authors declare no conflict of interest.
\begin{appendices}
\section{Robustness check with the FSU2R hadronic EoS}\label{sec:A}
\label{app:fsu2r}

The results presented in the main text were obtained by matching the density-dependent MIT bag model to the stiff hadronic EoS MPA1. Because the nucleonic EoS at suprasaturation densities is still uncertain, it is important to test whether our HS conclusions persist when the hadronic baseline is varied within a plausible range of stiffness. To this end,  we repeat the full calculation using the softer nucleonic EoS FSU2R~\cite{Tolos2017}. The quark phase, the set of bag-model parameters $(B_{as},\,\Delta B,\,\beta)$, and the Maxwell construction procedure are kept identical to the baseline analysis so that any differences can be attributed to the hadronic sector.

\subsection{Qualitative impact of changing the hadronic EoS}\label{sec:A1}
Using a softer hadronic EoS lowers the hadronic pressure at fixed baryon density and therefore shifts the Maxwell transition to a different location along the stellar sequence. In practice, this implies that the deconfinement onset (i) tends to occur at a different central density and (ii) can appear at a different gravitational mass compared to the MPA1-based sequences. Consequently, the degree to which a quark core is present at canonical masses (e.g., around $1.4\,M_{\odot}$) may change, which can modify radii and tidal deformabilities even when the post-transition quark-matter model is unchanged.

\subsection{What remains robust}\label{sec:A2}
Despite the change in the hadronic EoS, we find that the parameter ordering and the associated trends remain the same as in the MPA1 case:
\begin{itemize}
    \item \textbf{Maximum mass.} At fixed $(\Delta B,\beta)$, increasing $B_{as}$ reduces $M_{\max}$ (Fig.~\ref{fig:fsu2r_mr_a}), while at fixed $(B_{as},\beta)$ increasing $\Delta B$ also lowers $M_{\max}$ (Fig.~\ref{fig:fsu2r_mr_b}). Increasing $\beta$ shifts the sequences toward larger $M_{\max}$ (Fig.~\ref{fig:fsu2r_mr_c}).
    \item \textbf{Rotation.} The moment of inertia and angular momentum at fixed mass follow the same ordering with $(B_{as},\Delta B,\beta)$ as for MPA1(Figs.~\ref{fig:fsu2r_I}-\ref{fig:fsu2r_J}). Transition-related flattening features (plateaus/mild kinks) persist when plotted against central density (Figs.~\ref{fig:fsu2r_Irhoc}-\ref{fig:fsu2r_wrhoc}).
    \item \textbf{Oscillations.} The non-radial $f$-mode retains the same topology: a common hadronic branch at low masses, a visible kink or steepening at the onset of deconfinement, and a saturation at higher masses. The fundamental radial mode remains a faithful stability diagnostic, with $\omega_{fr}^2$ crossing zero at the maximum-mass configuration (Figs.~\ref{fig:fsu2r_fnr}-\ref{fig:fsu2r_radial_tau}).
\end{itemize}
These points indicate that the qualitative signatures discussed in the main text---in particular, the transition-induced features in $I(\rho_c)$ and in the mode-frequency curves---do not rely on the stiffness of MPA1.

\subsection{What is hadronic-EoS dependent}\label{sec:A3}
The main quantitative differences concern \emph{where} along the mass sequence the onset occurs and, therefore, which observable is most sensitive at a given mass scale. In the softer-FSU2R case, the onset may move to higher masses (relative to MPA1) for the same quark-model parameters, which can increase the radius and tidal deformability near canonical masses if a quark core is absent or smaller there. Conversely, parameter choices that trigger an unrealistically early onset remain disfavored, since they imply deconfinement at densities too close to saturation and yield hybrid configurations whose low-mass behavior is not physically credible.

\subsection{Figures for the FSU2R HS sequences}\label{sec:A4}
\begin{figure}[H]
    \centering
    \begin{subfigure}{0.33\textwidth}
        \centering
        \includegraphics[width=\textwidth]{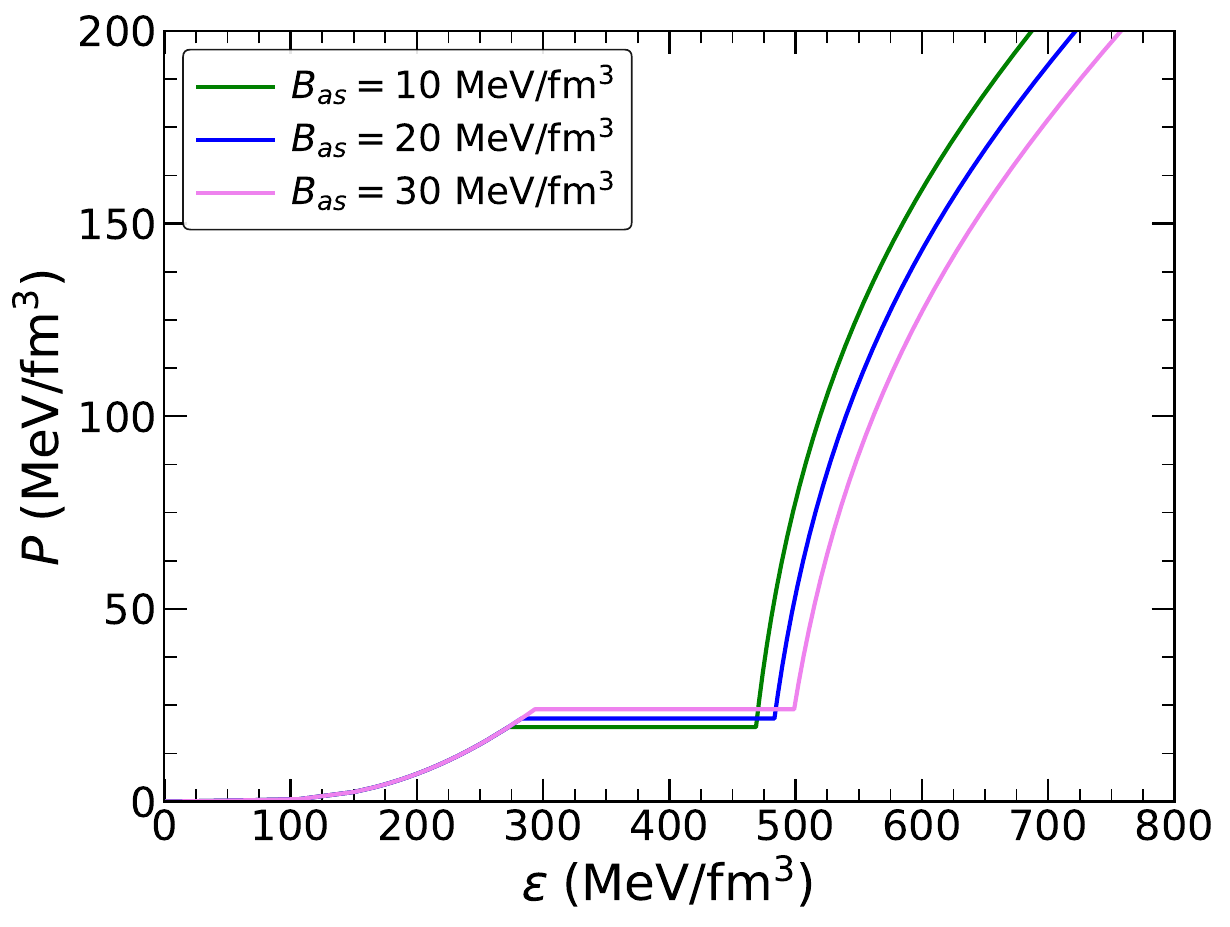}
        \caption{}
        \label{fig:fsu2r_eos_a}
    \end{subfigure}\hfill
    \begin{subfigure}{0.33\textwidth}
        \centering
        \includegraphics[width=\textwidth]{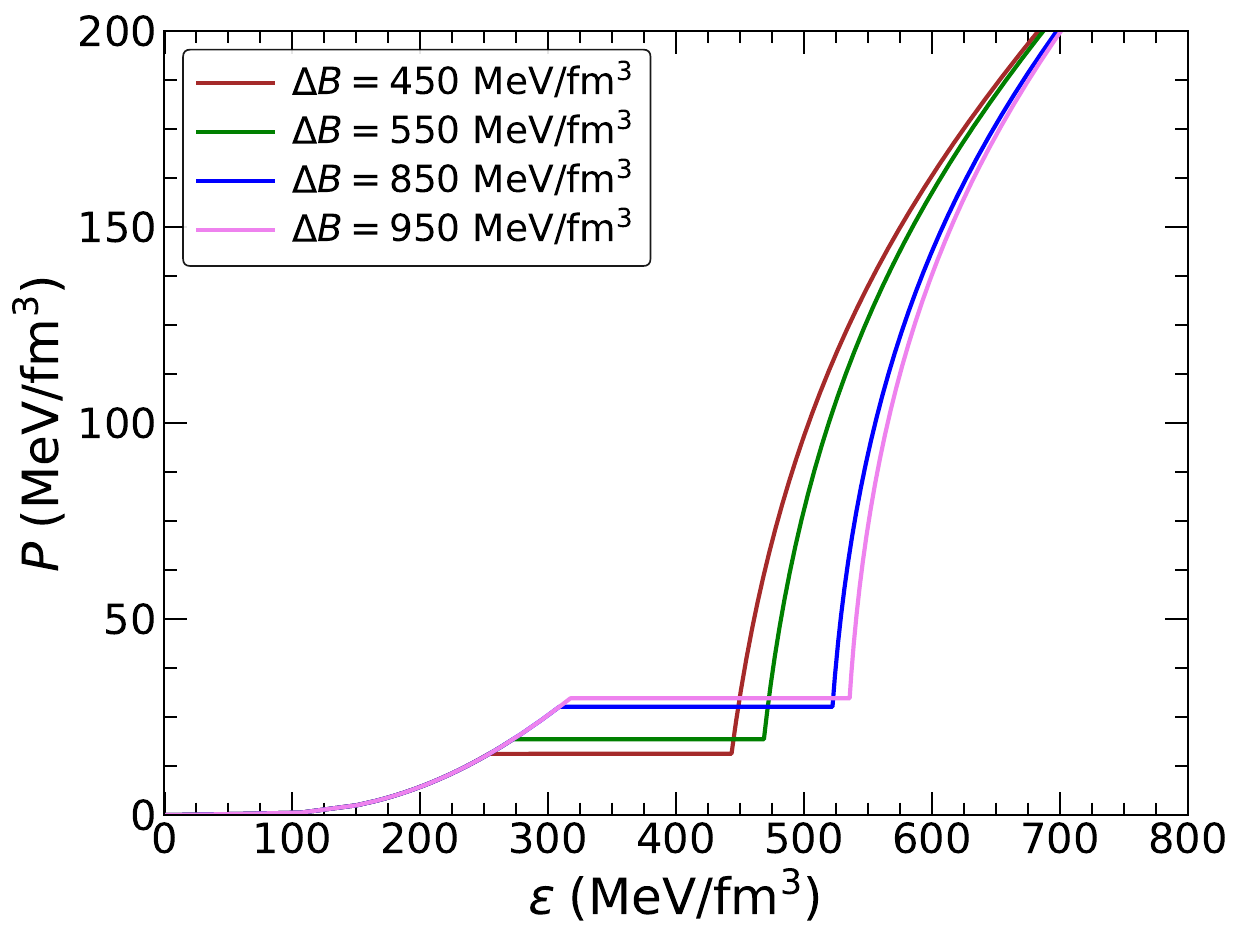}
        \caption{}
        \label{fig:fsu2r_eos_b}
    \end{subfigure}\hfill
    \begin{subfigure}{0.33\textwidth}
        \centering
        \includegraphics[width=\textwidth]{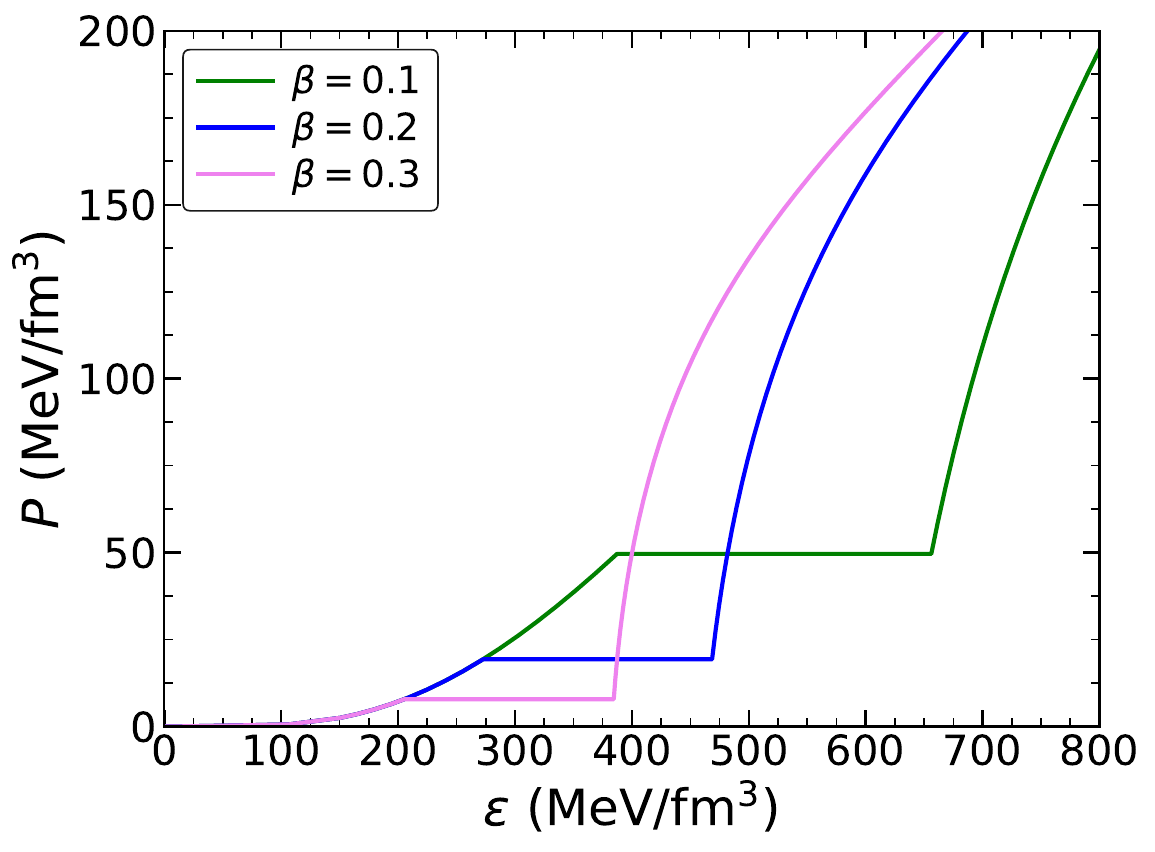}
        \caption{}
        \label{fig:fsu2r_eos_c}
    \end{subfigure}
    \caption{HS EoSs obtained with the FSU2R hadronic sector for (a) varying $B_{as}$, (b) varying $\Delta B$, and (c) varying $\beta$, while keeping the remaining parameters fixed as in the main text.}
    \label{fig:fsu2r_eos}
\end{figure}

\begin{figure}[H]
    \centering
    \begin{subfigure}{0.33\textwidth}
        \centering
        \includegraphics[width=\textwidth]{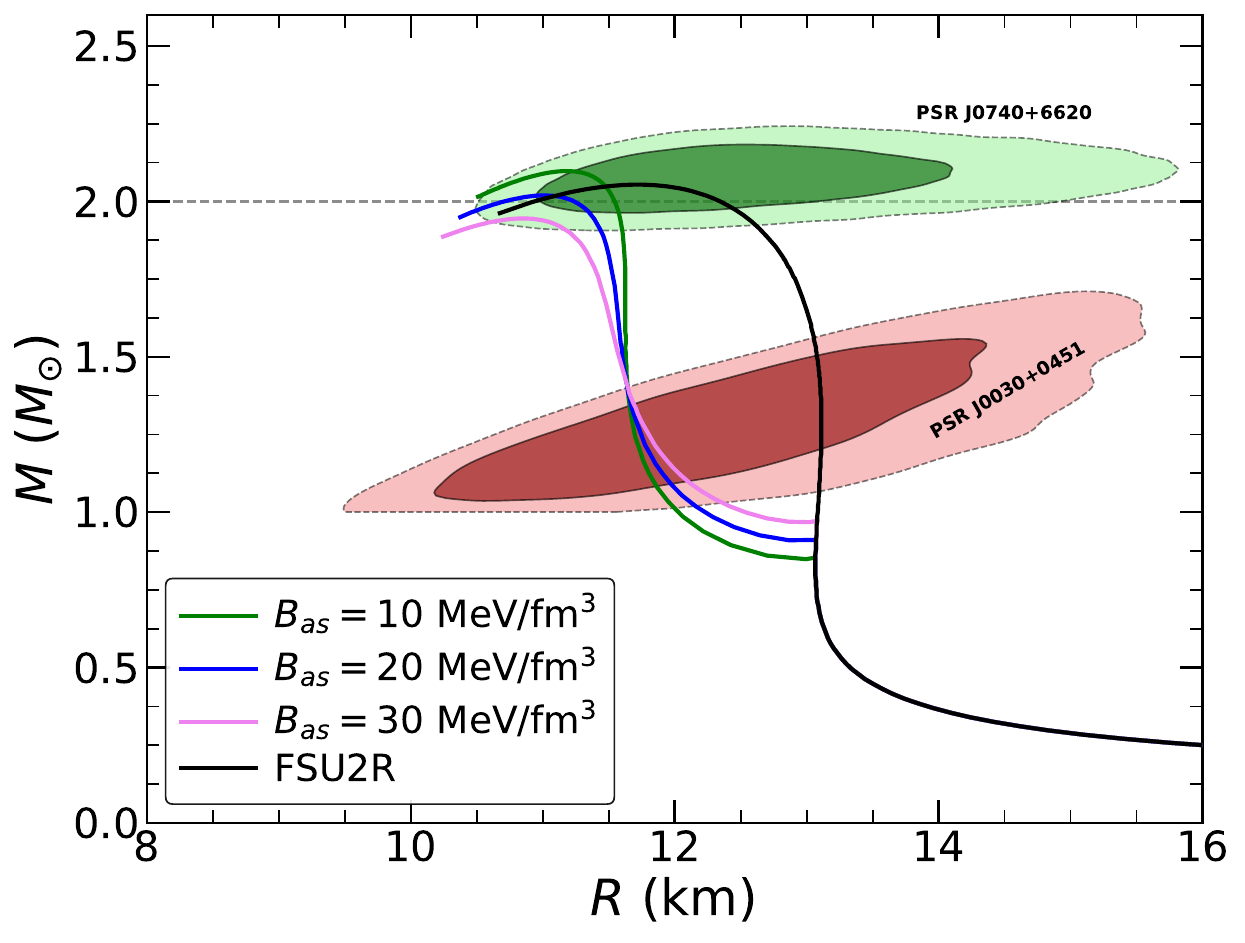}
        \caption{}
        \label{fig:fsu2r_mr_a}
    \end{subfigure}\hfill
    \begin{subfigure}{0.33\textwidth}
        \centering
        \includegraphics[width=\textwidth]{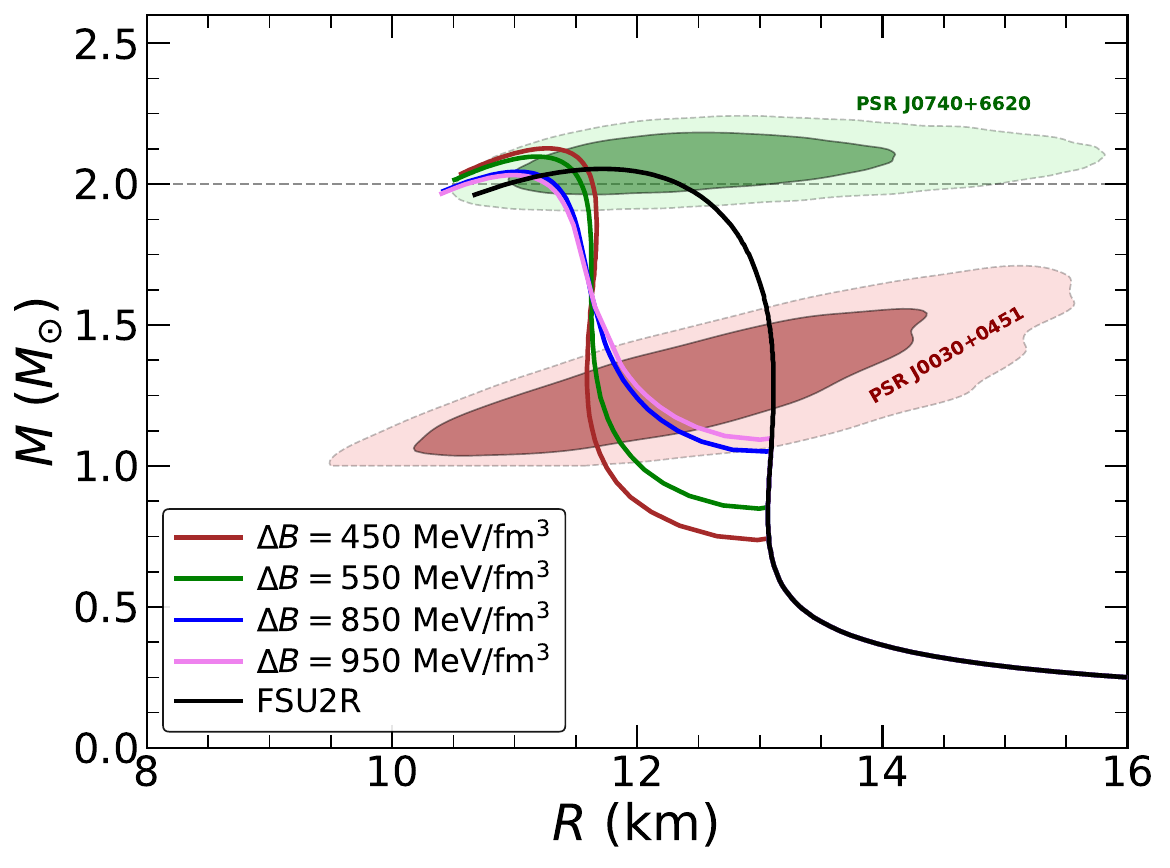}
        \caption{}
        \label{fig:fsu2r_mr_b}
    \end{subfigure}\hfill
    \begin{subfigure}{0.33\textwidth}
        \centering
        \includegraphics[width=\textwidth]{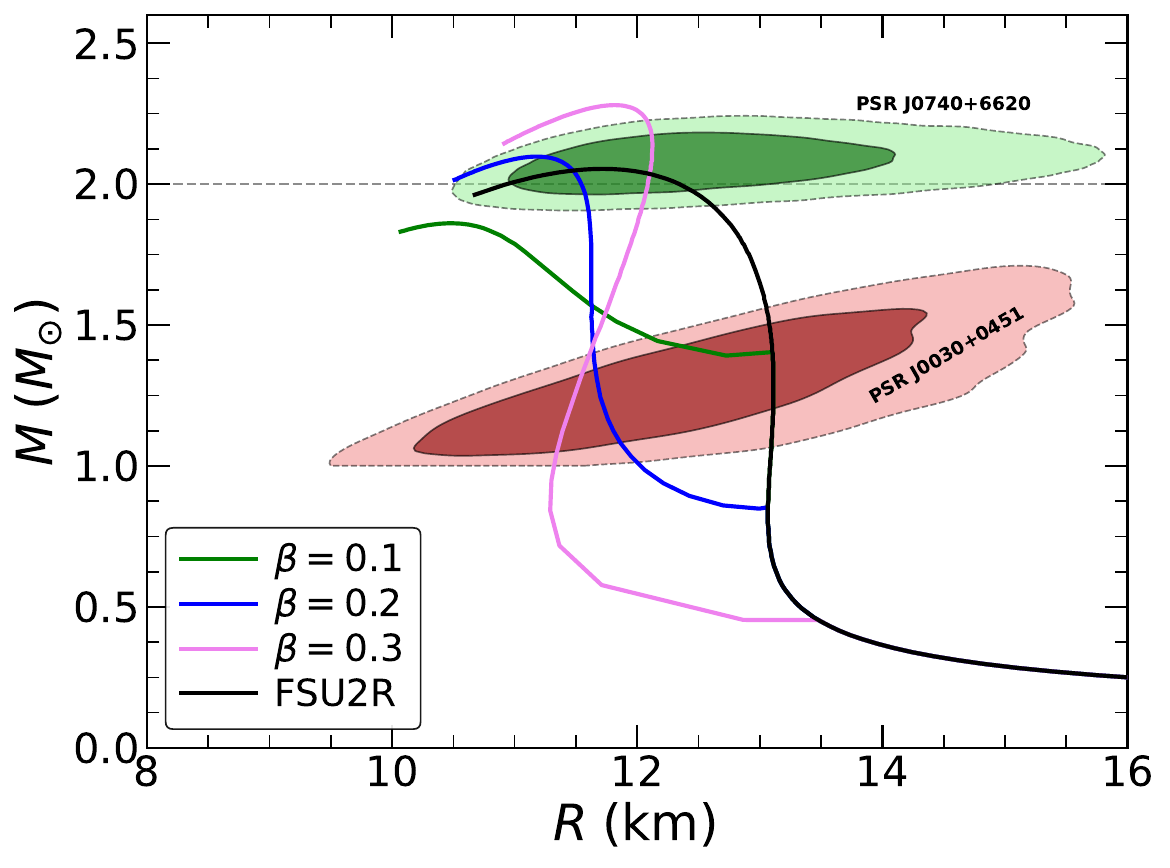}
        \caption{}
        \label{fig:fsu2r_mr_c}
    \end{subfigure}
    \caption{ Mass-radius relations of HS sequences obtained with the FSU2R hadronic sector for (a) varying $B_{as}$, (b) varying $\Delta B$, and (c) varying $\beta$, while keeping the remaining parameters fixed as in the main text.}
    \label{fig:fsu2r_mr}
\end{figure}

\begin{figure}[H]
    \centering
    \begin{subfigure}{0.33\textwidth}
        \centering
        \includegraphics[width=\textwidth]{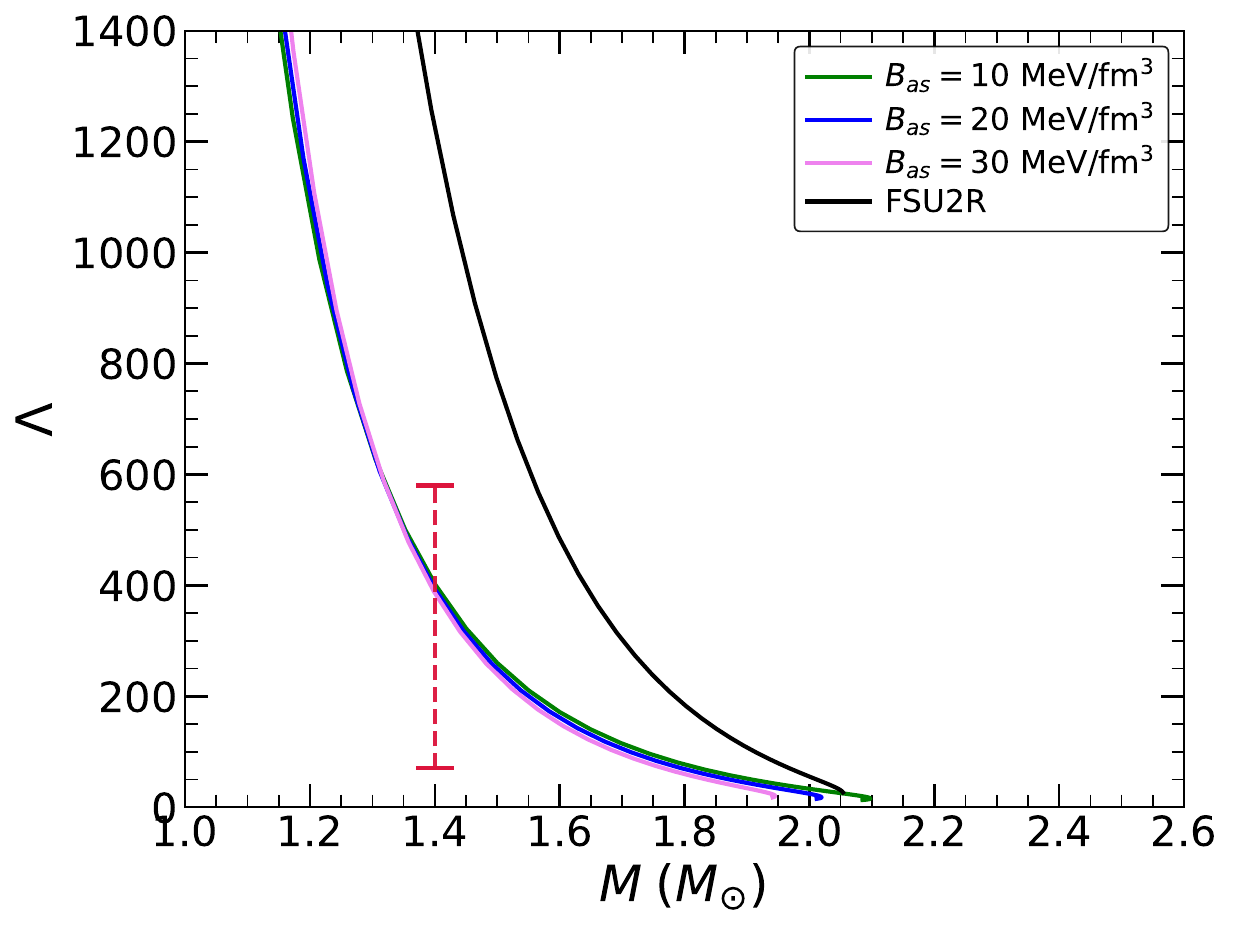}
        \caption{}
        \label{fig:fsu2r_lambda_a}
    \end{subfigure}\hfill
    \begin{subfigure}{0.33\textwidth}
        \centering
        \includegraphics[width=\textwidth]{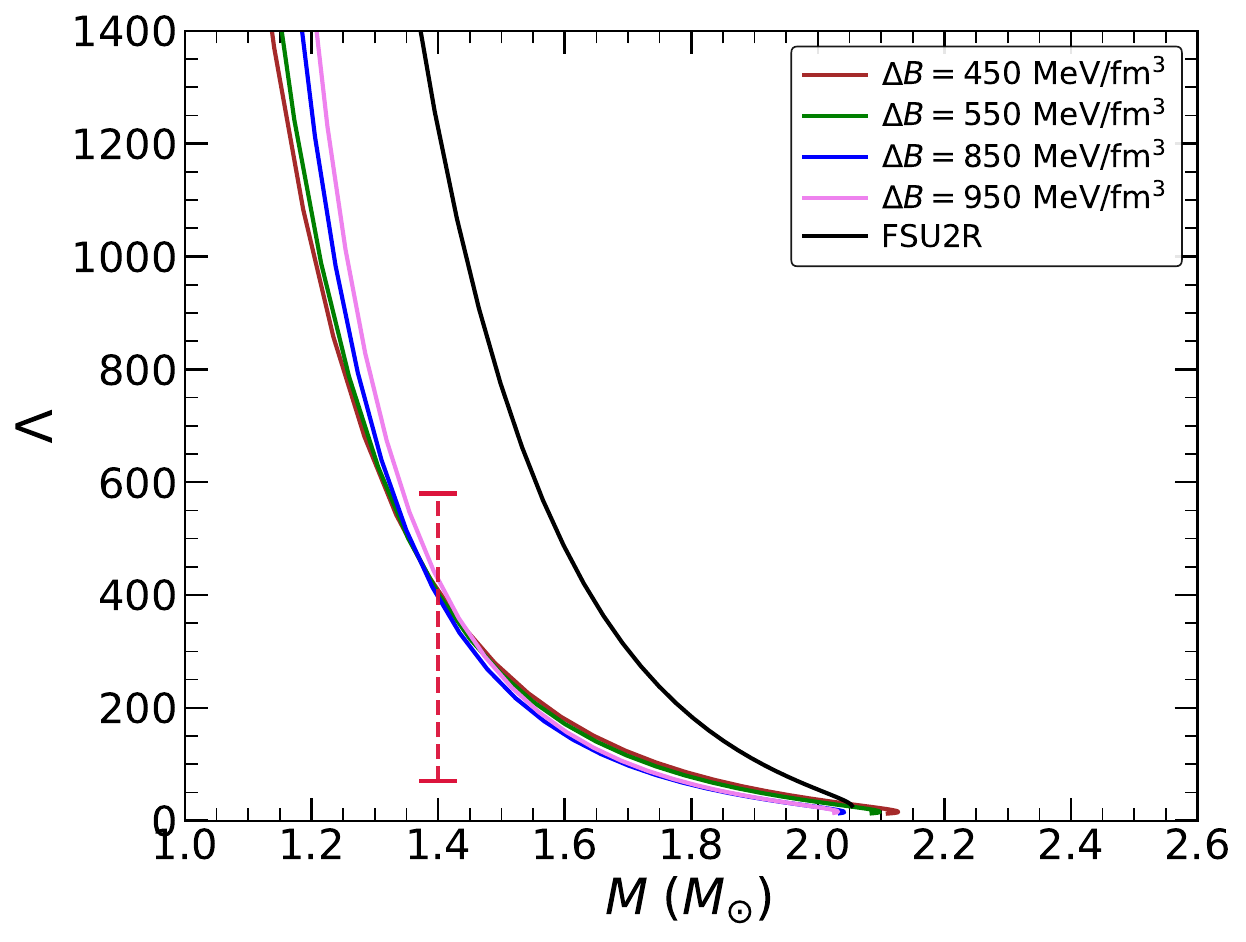}
        \caption{}
        \label{fig:fsu2r_lambda_b}
    \end{subfigure}\hfill
    \begin{subfigure}{0.33\textwidth}
        \centering
        \includegraphics[width=\textwidth]{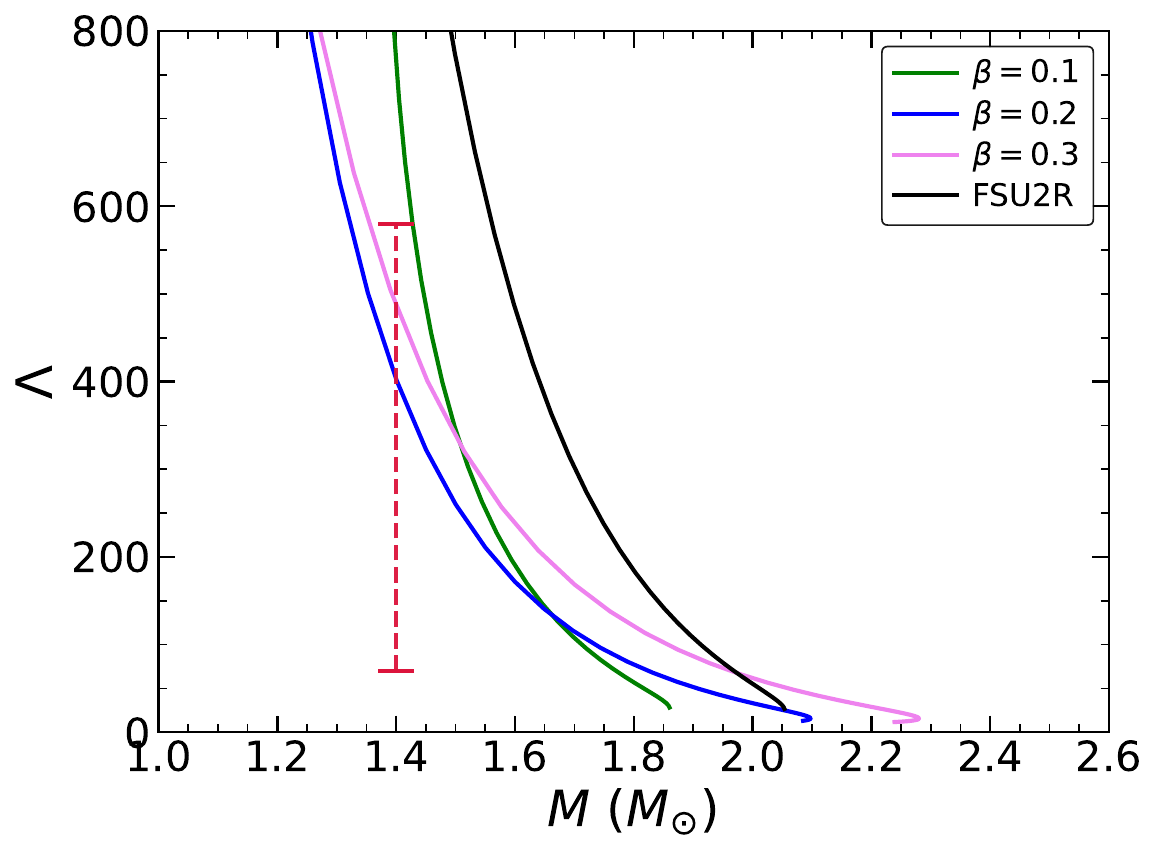}
        \caption{}
        \label{fig:fsu2r_lambda_c}
    \end{subfigure}
    \caption{Dimensionless tidal deformability $\Lambda$ as a function of mass of HS sequences with the FSU2R hadronic sector for (a) varying $B_{as}$, (b) varying $\Delta B$, and (c) varying $\beta$, while keeping the remaining parameters fixed as in the main text.}
    \label{fig:fsu2r_lambda}
\end{figure}

\begin{figure}[H]
    \centering
    \begin{subfigure}{0.33\textwidth}
        \centering
        \includegraphics[width=\textwidth]{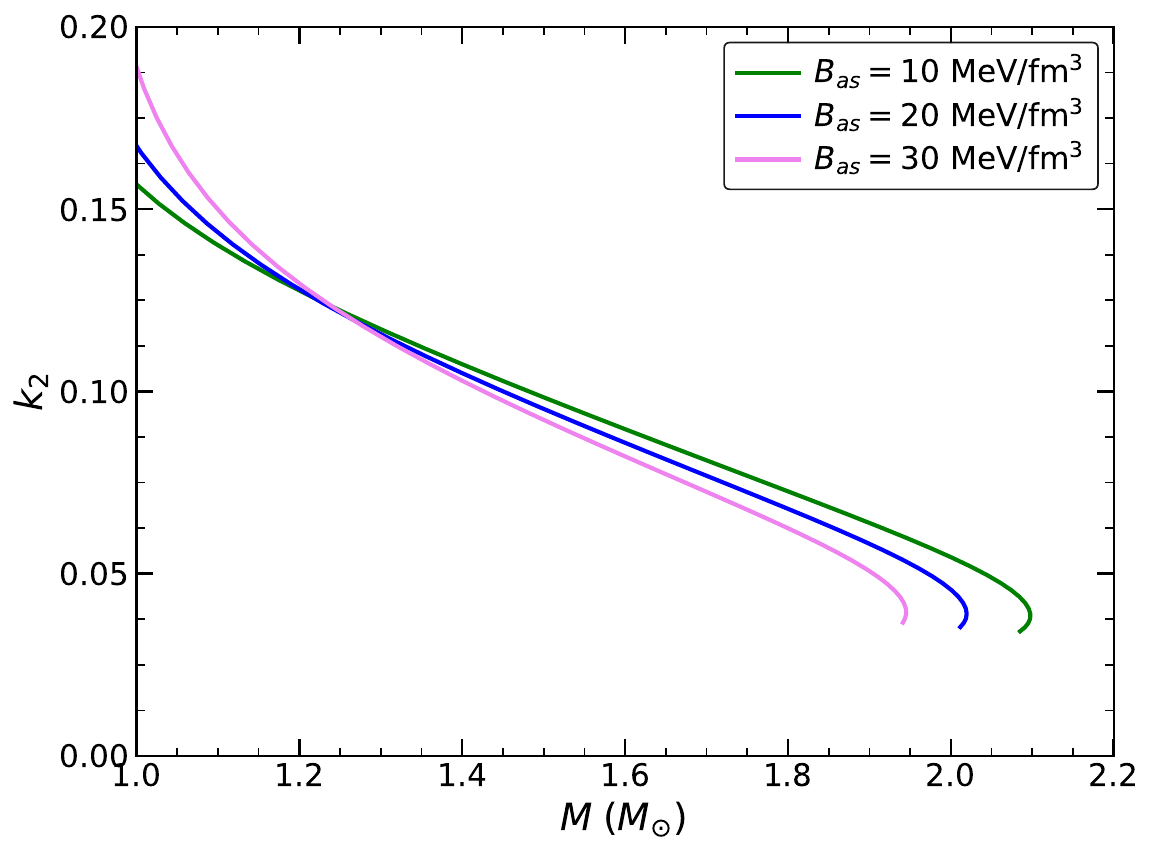}
        \caption{}
        \label{fig:fsu2r_k2_a}
    \end{subfigure}\hfill
    \begin{subfigure}{0.33\textwidth}
        \centering
        \includegraphics[width=\textwidth]{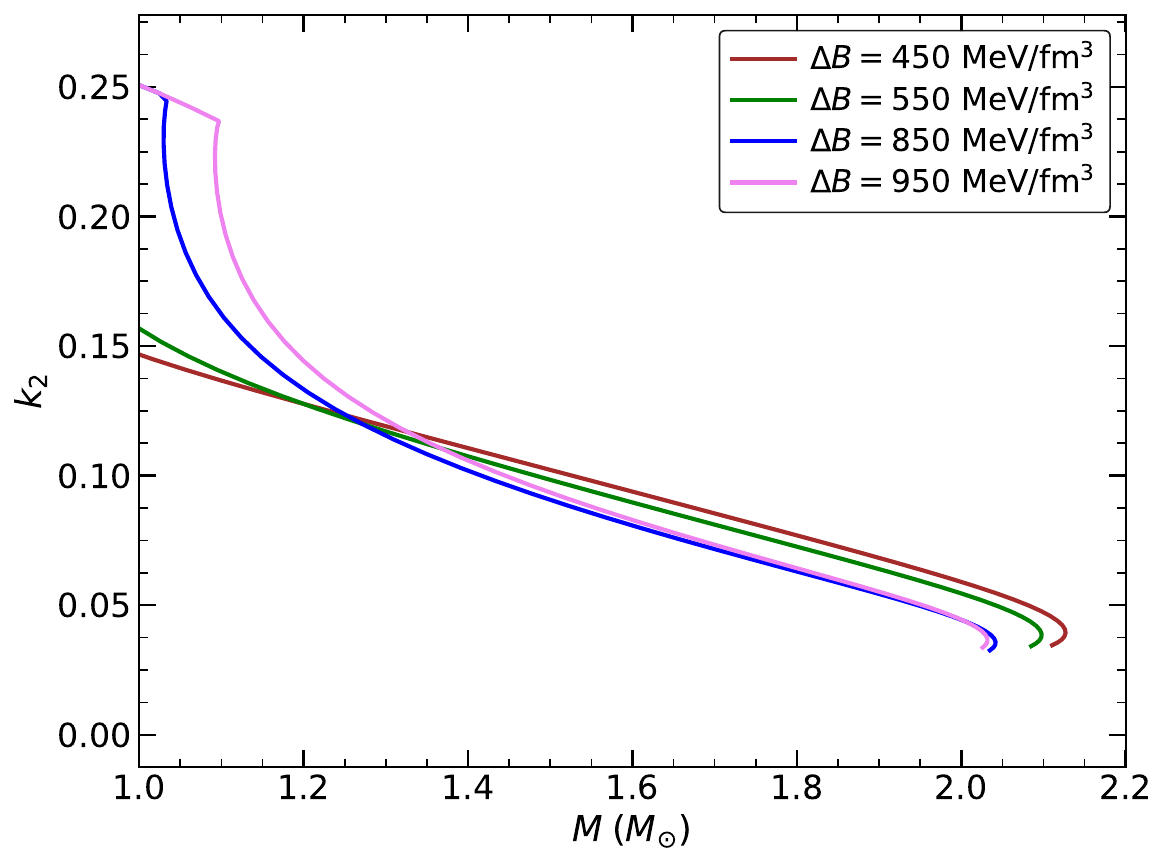}
        \caption{}
        \label{fig:fsu2r_k2_b}
    \end{subfigure}\hfill
    \begin{subfigure}{0.33\textwidth}
        \centering
        \includegraphics[width=\textwidth]{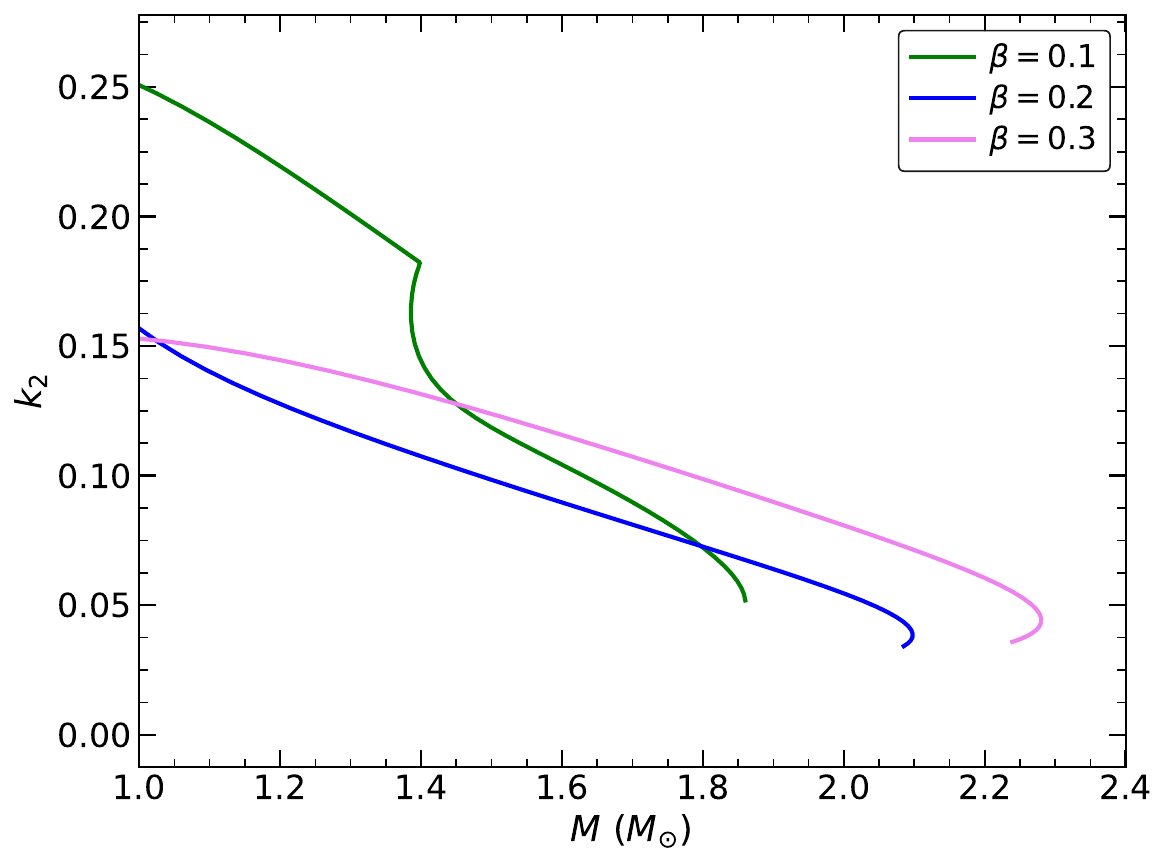}
        \caption{}
        \label{fig:fsu2r_lambda_c}
    \end{subfigure}
    \caption{Tidal Love number $k_2$ as a function of mass of HS sequences with the FSU2R hadronic sector for (a) varying $B_{as}$, (b) varying $\Delta B$, and (c) varying $\beta$, while keeping the remaining parameters fixed as in the main text.}
    \label{fig:fsu2r_k2}
\end{figure}

\begin{figure}[H]
    \centering
    \begin{subfigure}{0.33\textwidth}
        \centering
        \includegraphics[width=\textwidth]{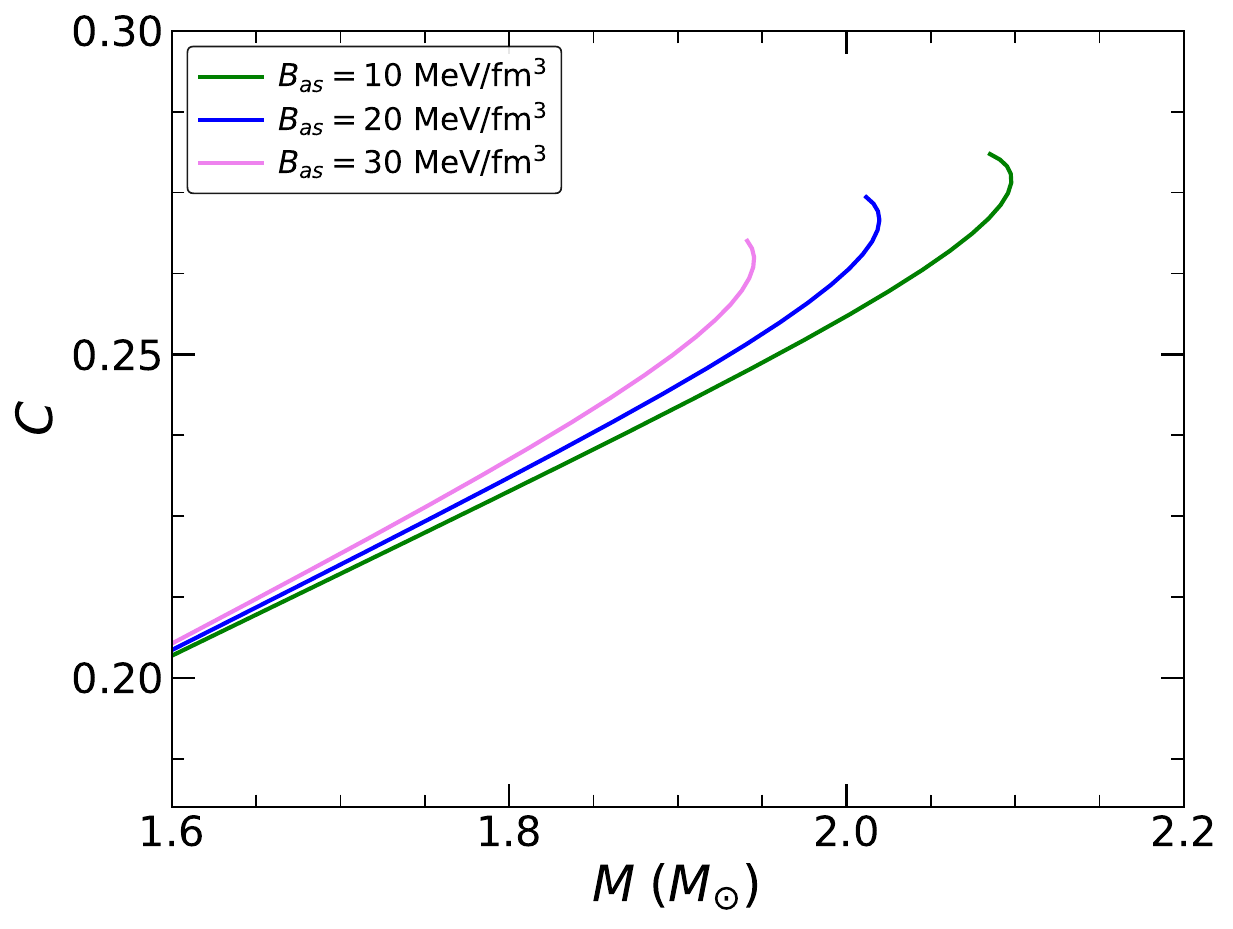}
        \caption{}
        \label{fig:fsu2r_C_a}
    \end{subfigure}\hfill
    \begin{subfigure}{0.33\textwidth}
        \centering
        \includegraphics[width=\textwidth]{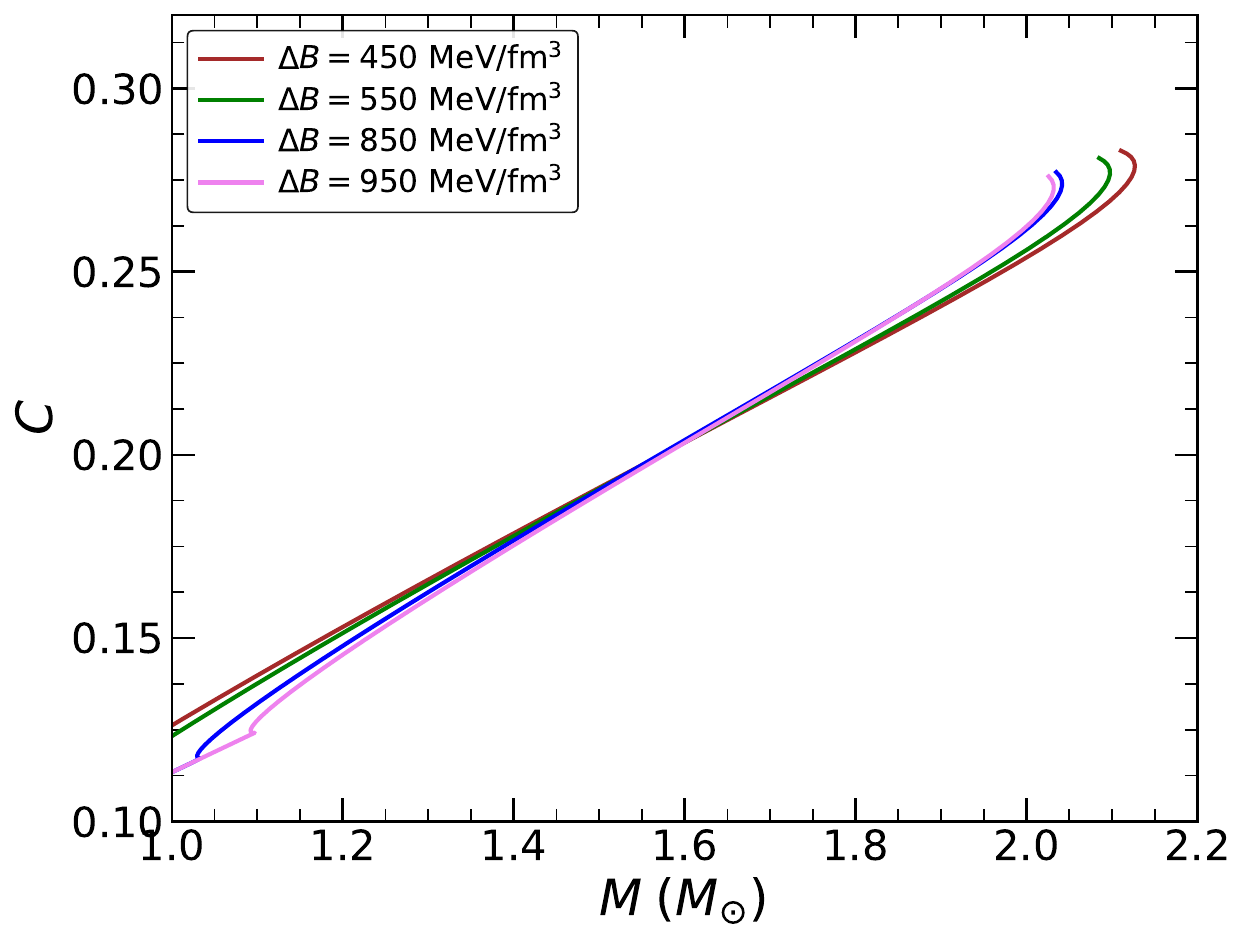}
        \caption{}
        \label{fig:fsu2r_C_b}
    \end{subfigure}\hfill
    \begin{subfigure}{0.33\textwidth}
        \centering
        \includegraphics[width=\textwidth]{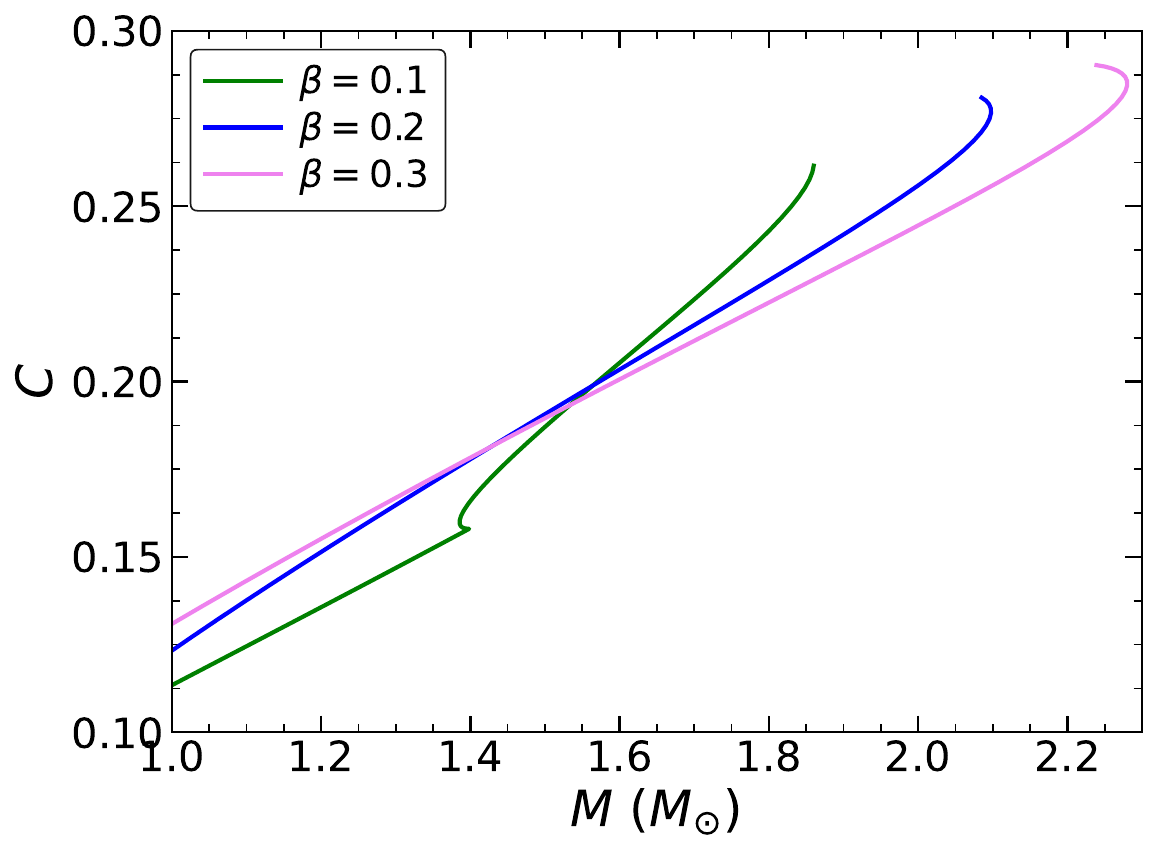}
        \caption{}
        \label{fig:fsu2r_C_c}
    \end{subfigure}
    \caption{Compactness $C$ as a function of mass of HS sequences with the FSU2R hadronic sector for (a) varying $B_{as}$, (b) varying $\Delta B$, and (c) varying $\beta$, while keeping the remaining parameters fixed as in the main text.}
    \label{fig:fsu2r_C}
\end{figure}

\begin{figure}[H]
    \centering
    \begin{subfigure}{0.33\textwidth}
        \centering
        \includegraphics[width=\textwidth]{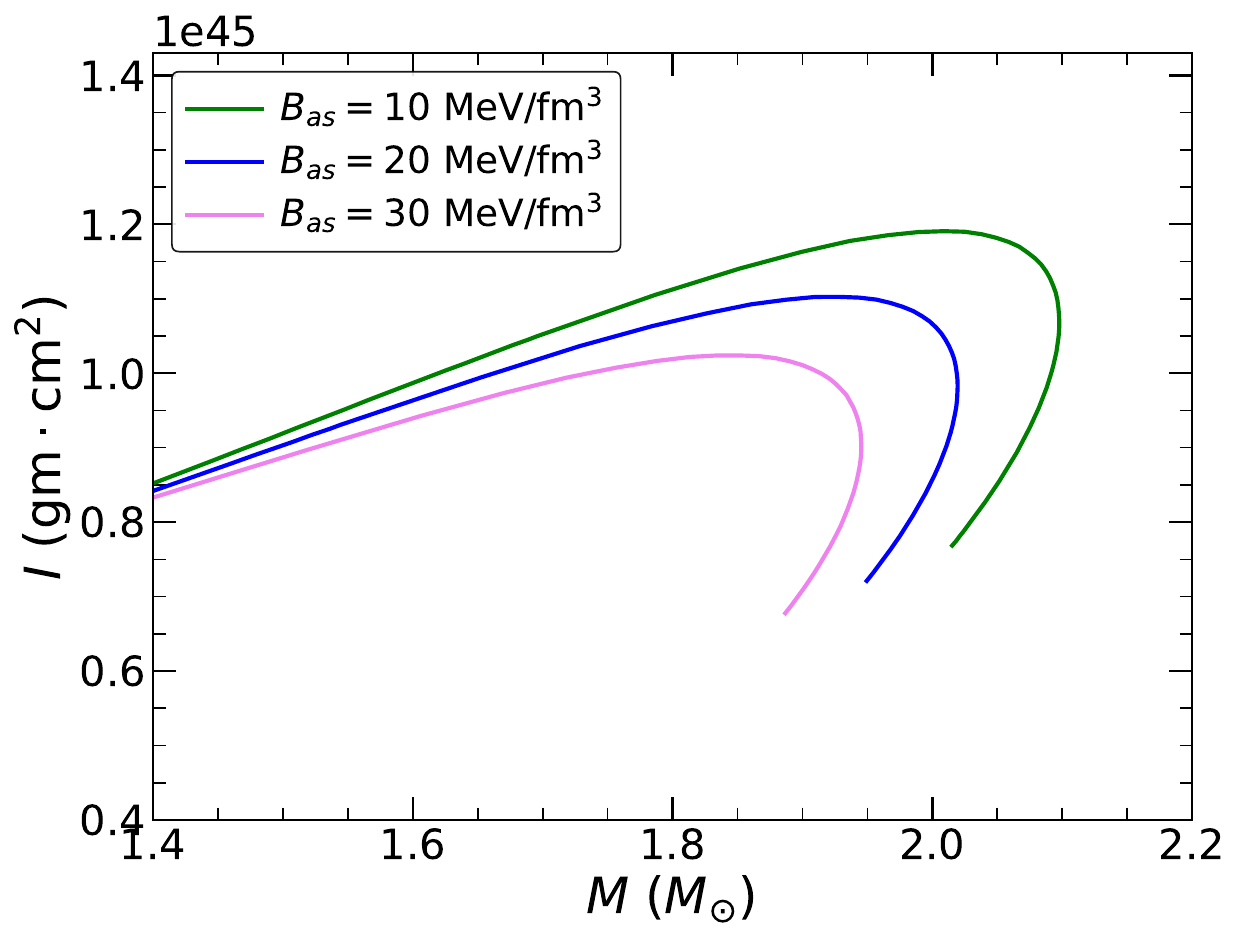}
        \caption{}
        \label{fig:fsu2r_I_a}
    \end{subfigure}\hfill
    \begin{subfigure}{0.33\textwidth}
        \centering
        \includegraphics[width=\textwidth]{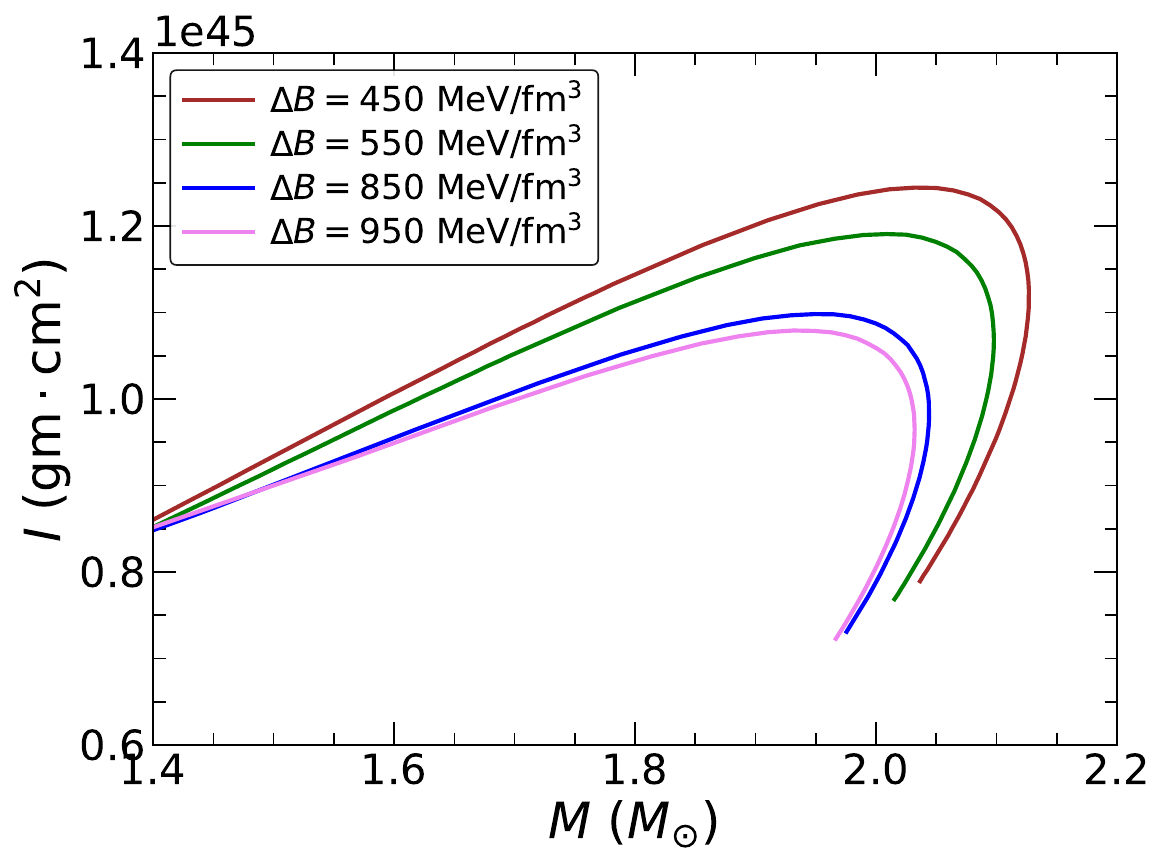}
        \caption{}
        \label{fig:fsu2r_I_b}
    \end{subfigure}\hfill
    \begin{subfigure}{0.33\textwidth}
        \centering
        \includegraphics[width=\textwidth]{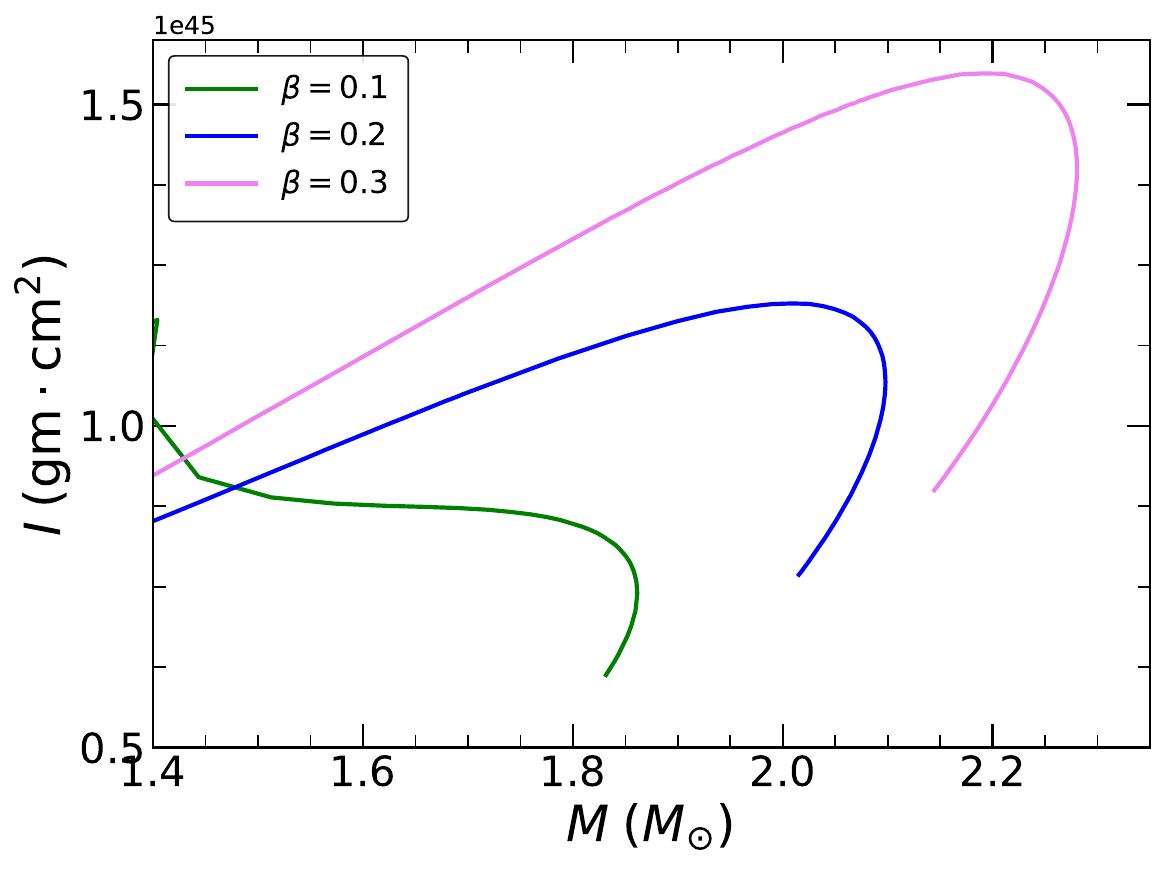}
        \caption{}
        \label{fig:fsu2r_I_c}
    \end{subfigure}
    \caption{Moment of inertia as a function of mass of HS sequences obtained with the FSU2R hadronic sector for (a) varying $B_{as}$, (b) varying $\Delta B$, and (c) varying $\beta$, while keeping the remaining parameters fixed as in the main text.}
    \label{fig:fsu2r_I}
\end{figure}

\begin{figure}[H]
    \centering
    \begin{subfigure}{0.33\textwidth}
        \centering
        \includegraphics[width=\textwidth]{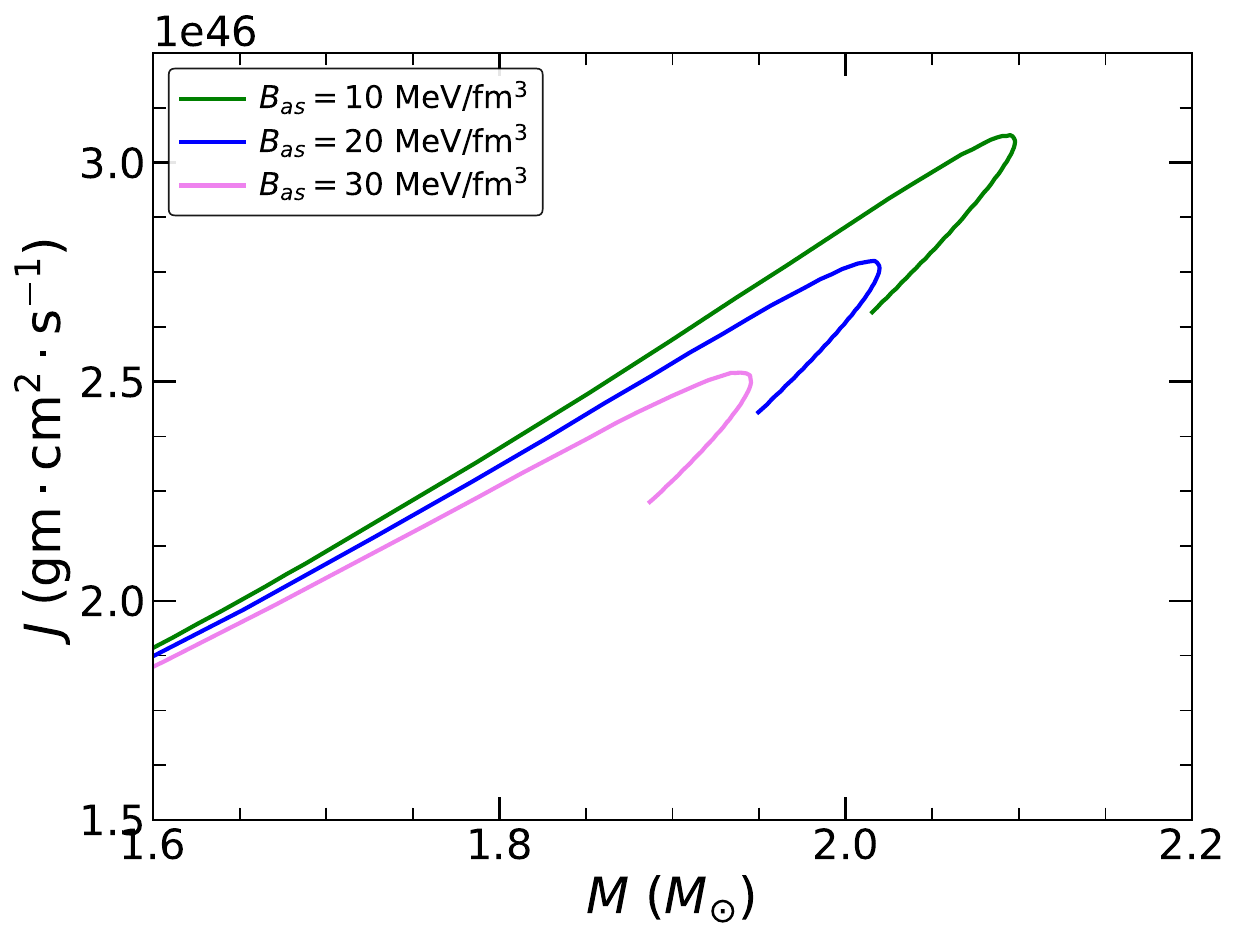}
        \caption{}
        \label{fig:fsu2r_J_a}
    \end{subfigure}\hfill
    \begin{subfigure}{0.33\textwidth}
        \centering
        \includegraphics[width=\textwidth]{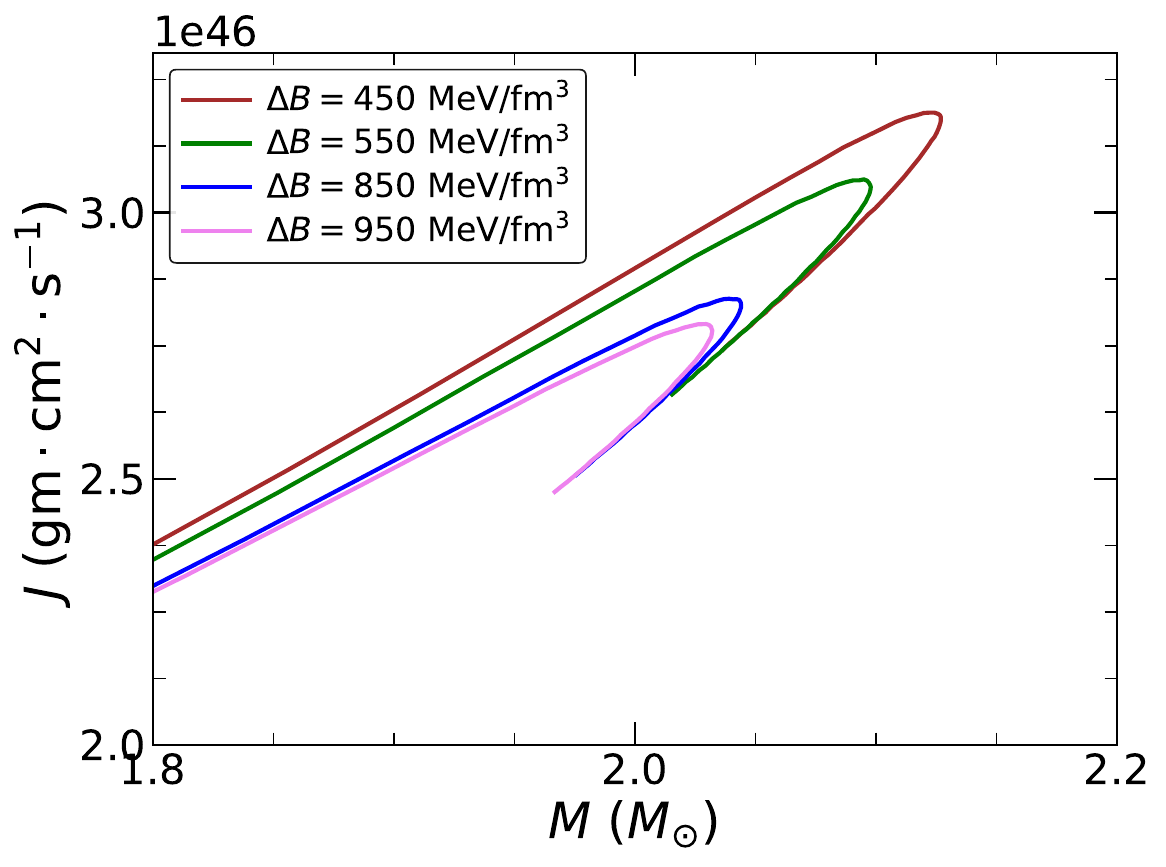}
        \caption{}
        \label{fig:fsu2r_J_b}
    \end{subfigure}\hfill
    \begin{subfigure}{0.33\textwidth}
        \centering
        \includegraphics[width=\textwidth]{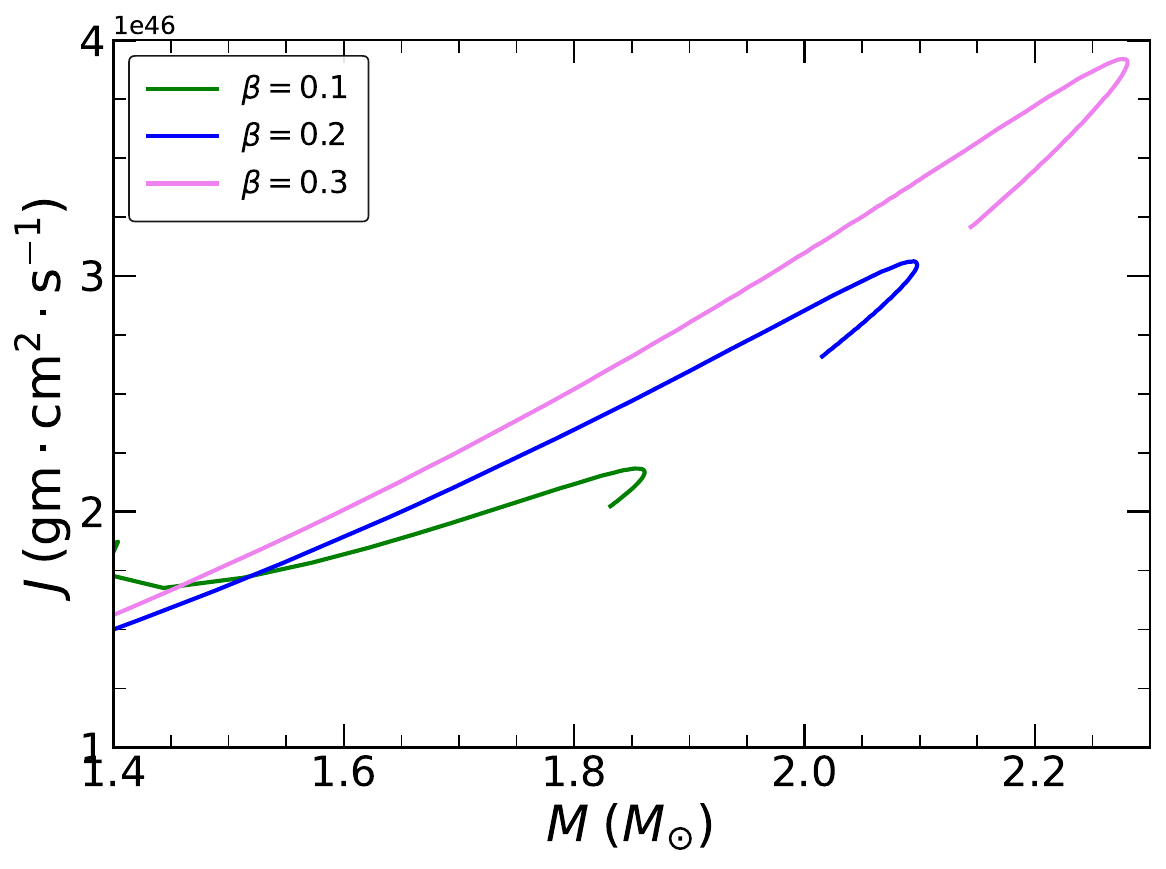}
        \caption{}
        \label{fig:fsu2r_J_c}
    \end{subfigure}
    \caption{Angular momentum as a function of mass of HS sequences obtained with the FSU2R hadronic sector for (a) varying $B_{as}$, (b) varying $\Delta B$, and (c) varying $\beta$, while keeping the remaining parameters fixed as in the main text.}
    \label{fig:fsu2r_J}
\end{figure}

\begin{figure}[H]
    \centering
    \begin{subfigure}{0.33\textwidth}
        \centering
        \includegraphics[width=\textwidth]{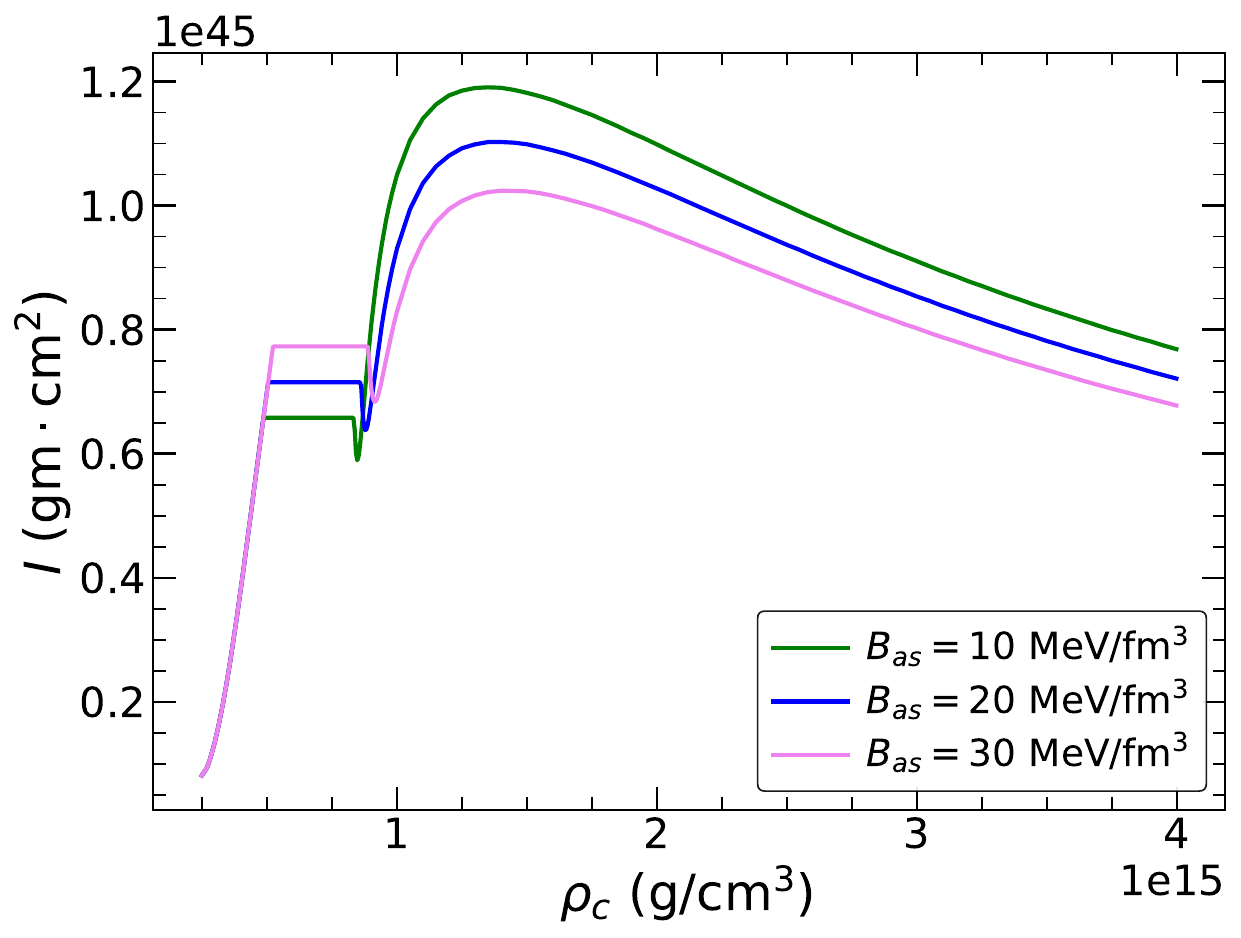}
        \caption{}
        \label{fig:fsu2r_Irhoc_a}
    \end{subfigure}\hfill
    \begin{subfigure}{0.33\textwidth}
        \centering
        \includegraphics[width=\textwidth]{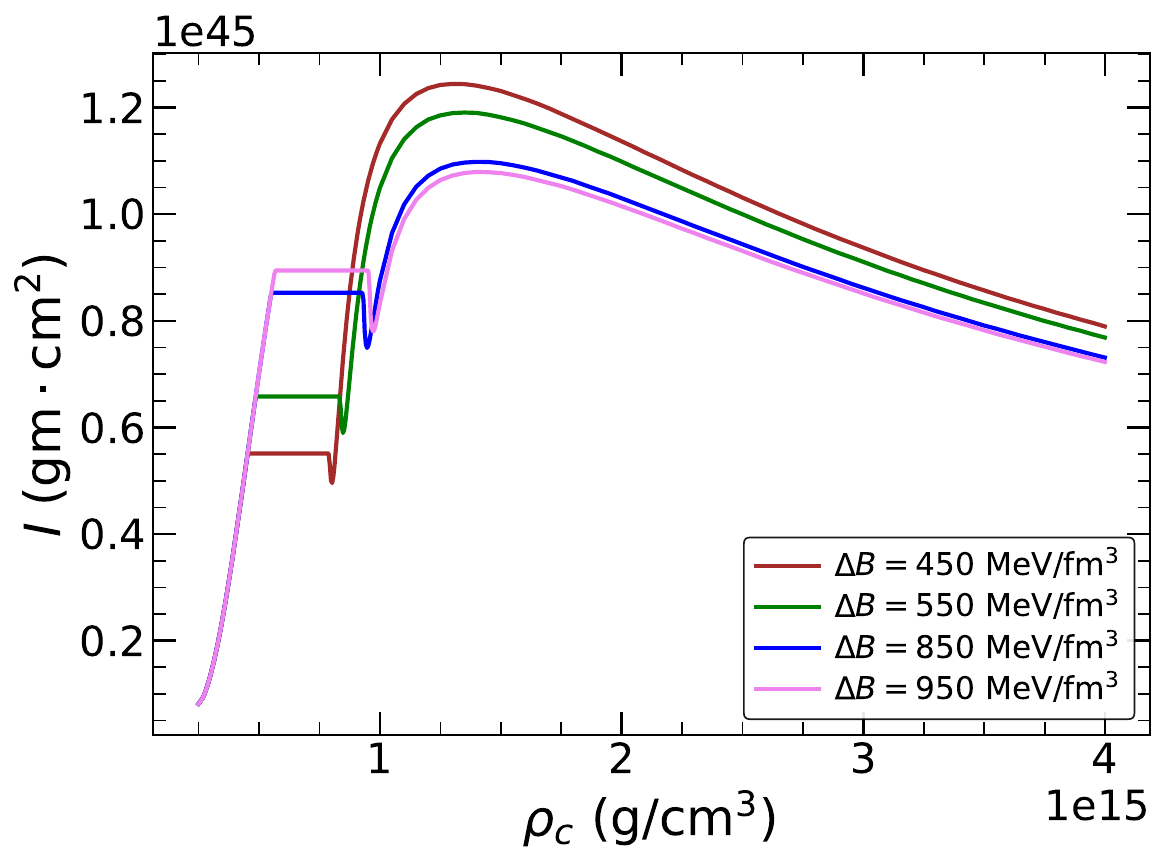}
        \caption{}
        \label{fig:fsu2r_Irhoc_b}
    \end{subfigure}\hfill
    \begin{subfigure}{0.33\textwidth}
        \centering
        \includegraphics[width=\textwidth]{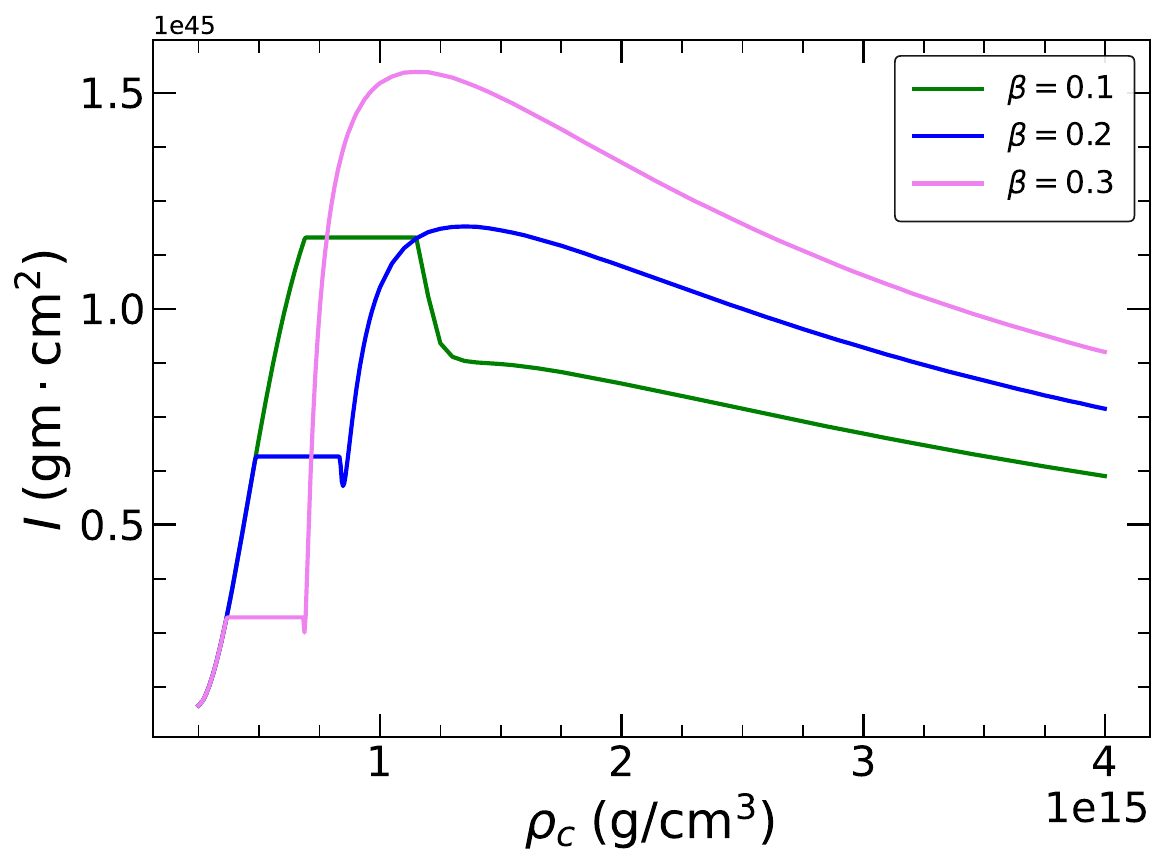}
        \caption{}
        \label{fig:fsu2r_Irhoc_c}
    \end{subfigure}
    \caption{Moment of inertia as a function of central density of HS sequences obtained with the FSU2R hadronic sector for (a) varying $B_{as}$, (b) varying $\Delta B$, and (c) varying $\beta$, while keeping the remaining parameters fixed as in the main text.}
    \label{fig:fsu2r_Irhoc}
\end{figure}

\begin{figure}[H]
    \centering
    \begin{subfigure}{0.33\textwidth}
        \centering
        \includegraphics[width=\textwidth]{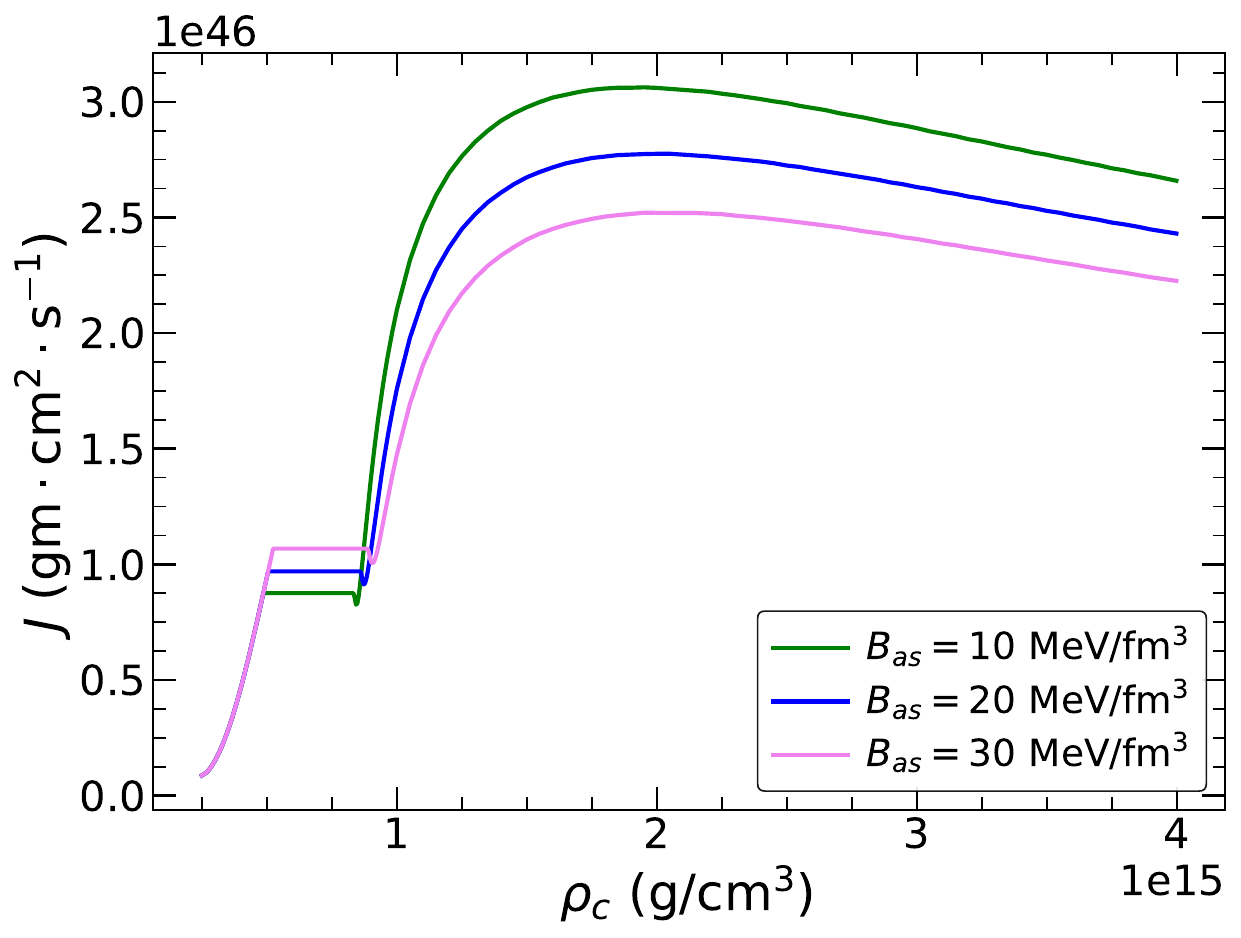}
        \caption{}
        \label{fig:fsu2r_Jrhoc_a}
    \end{subfigure}\hfill
    \begin{subfigure}{0.33\textwidth}
        \centering
        \includegraphics[width=\textwidth]{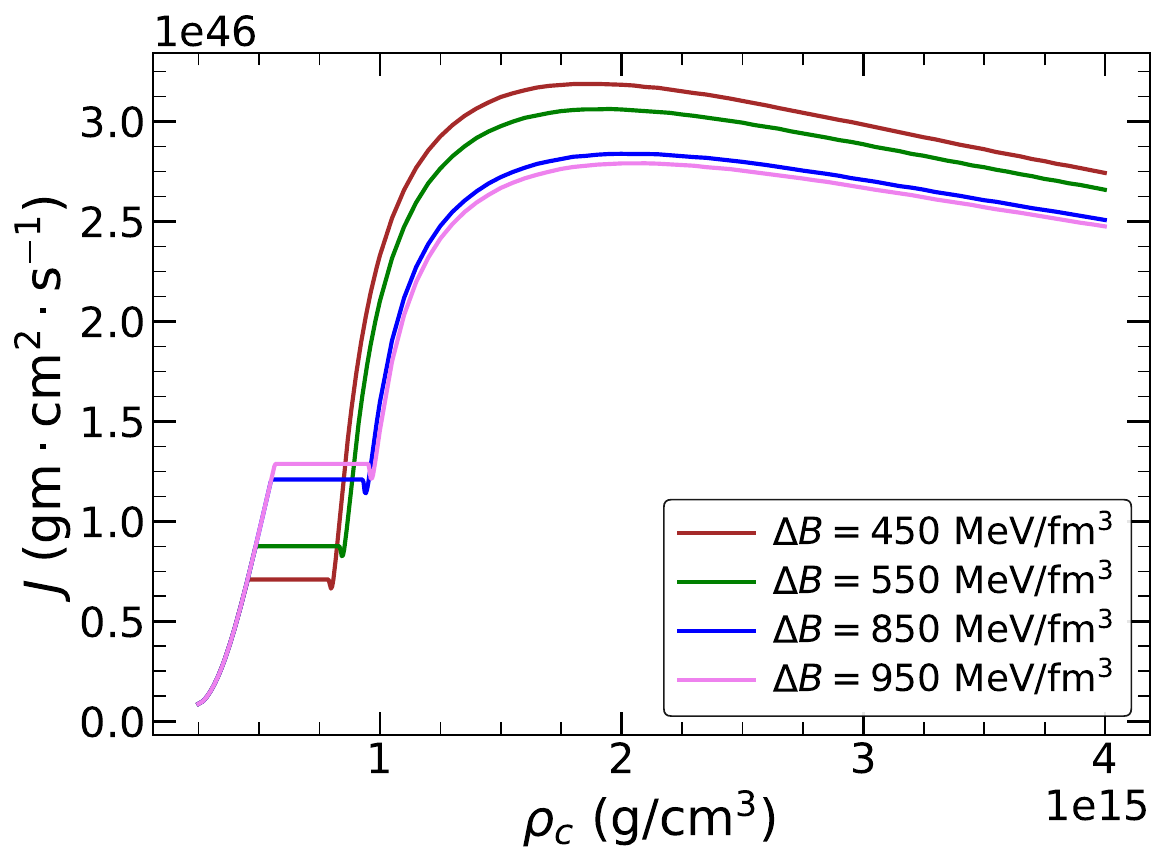}
        \caption{}
        \label{fig:fsu2r_Jrhoc_b}
    \end{subfigure}\hfill
    \begin{subfigure}{0.33\textwidth}
        \centering
        \includegraphics[width=\textwidth]{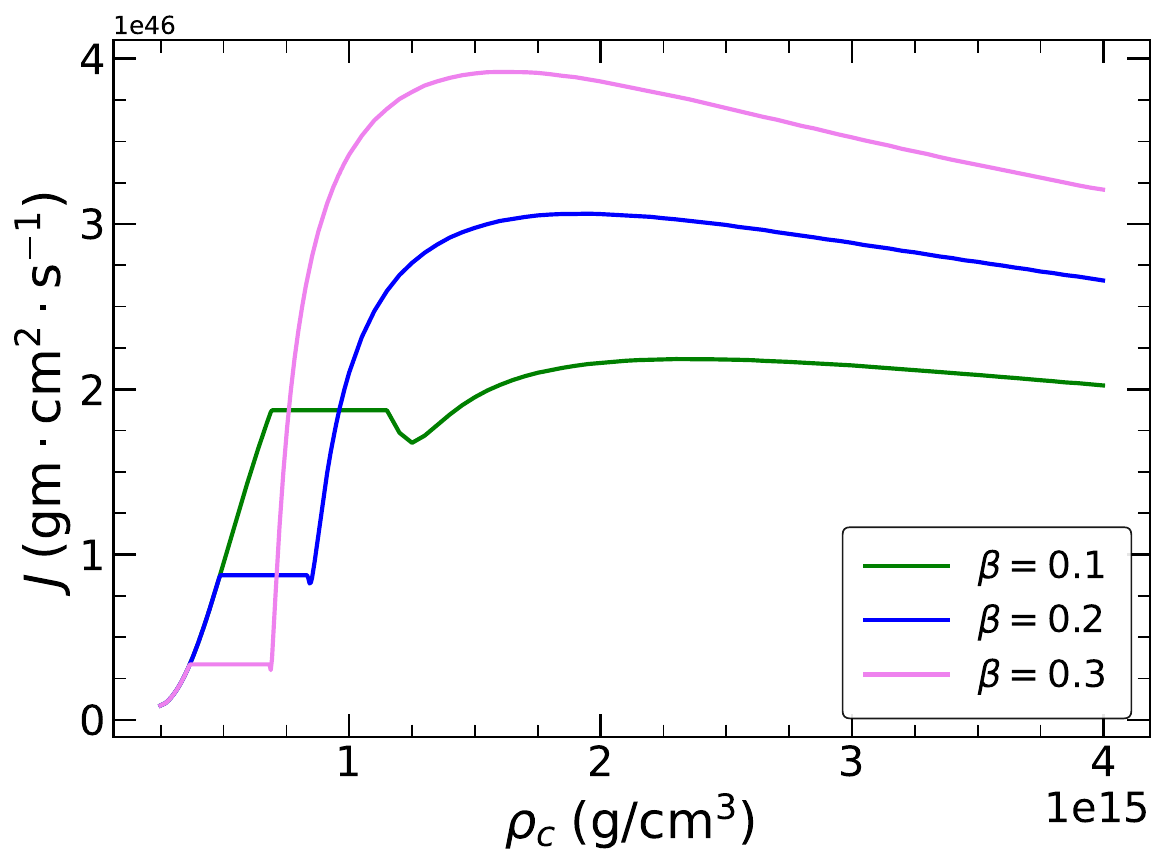}
        \caption{}
        \label{fig:fsu2r_Jrhoc_c}
    \end{subfigure}
    \caption{Angular momentum as a function of central density of HS sequences obtained with the FSU2R hadronic sector for (a) varying $B_{as}$, (b) varying $\Delta B$, and (c) varying $\beta$, while keeping the remaining parameters fixed as in the main text.}
    \label{fig:fsu2r_Jrhoc}
\end{figure}

\begin{figure}[H]
    \centering
    \begin{subfigure}{0.33\textwidth}
        \centering
        \includegraphics[width=\textwidth]{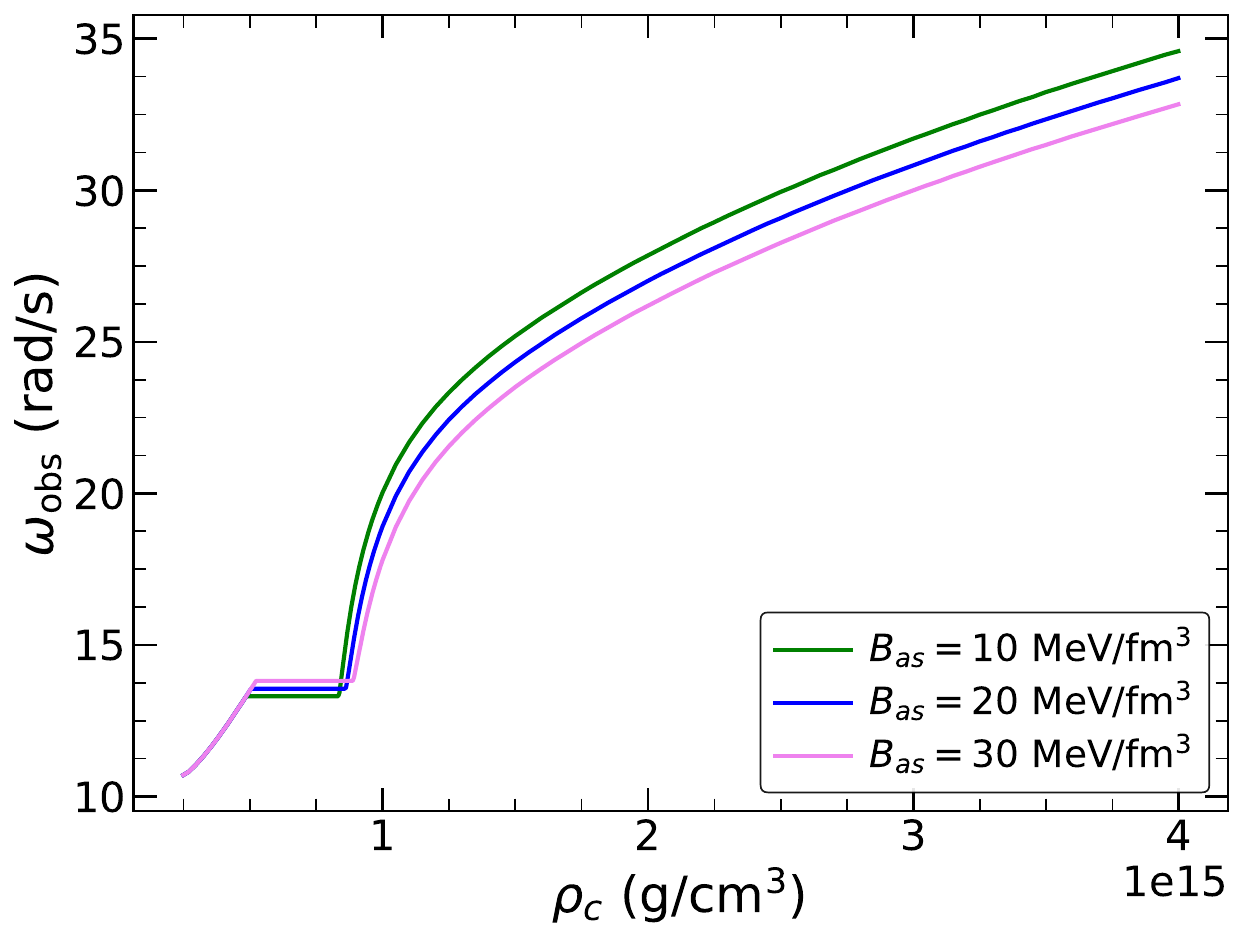}
        \caption{}
        \label{fig:fsu2r_wrhoc_a}
    \end{subfigure}\hfill
    \begin{subfigure}{0.33\textwidth}
        \centering
        \includegraphics[width=\textwidth]{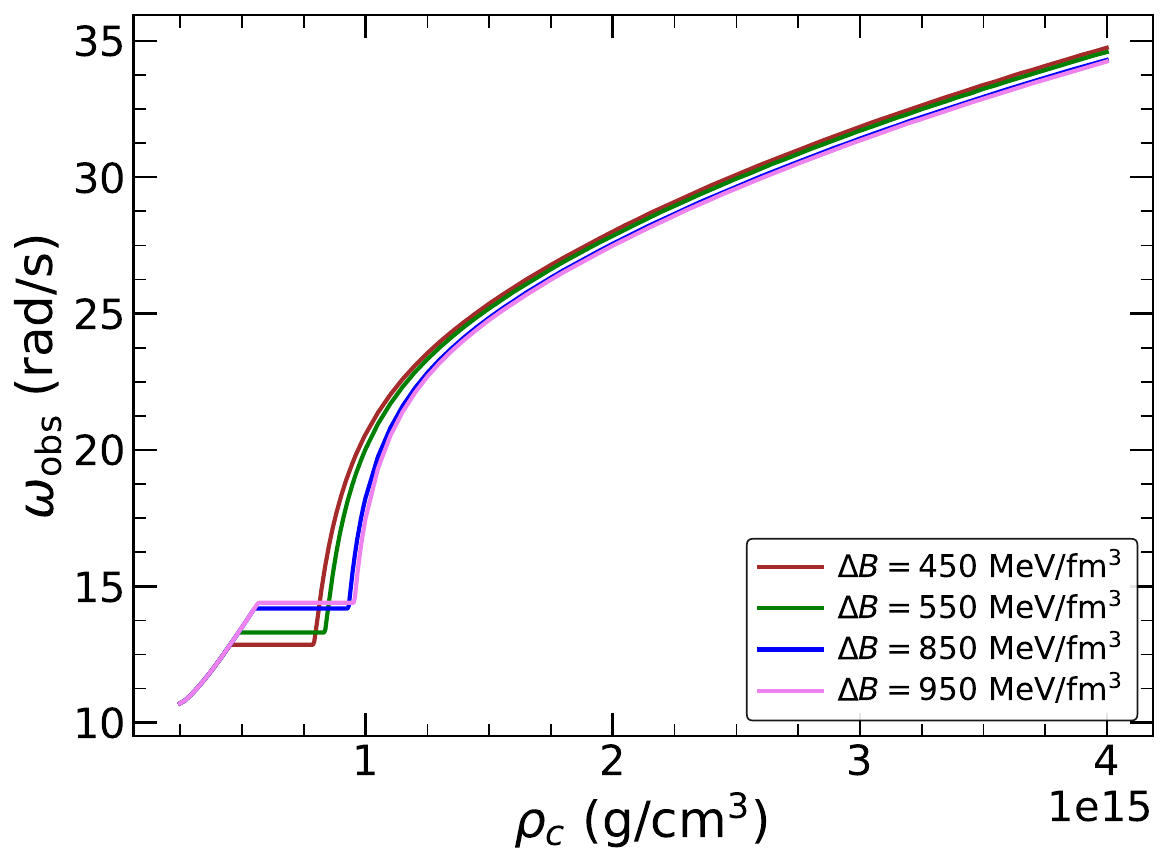}
        \caption{}
        \label{fig:fsu2r_wrhoc_b}
    \end{subfigure}\hfill
    \begin{subfigure}{0.33\textwidth}
        \centering
        \includegraphics[width=\textwidth]{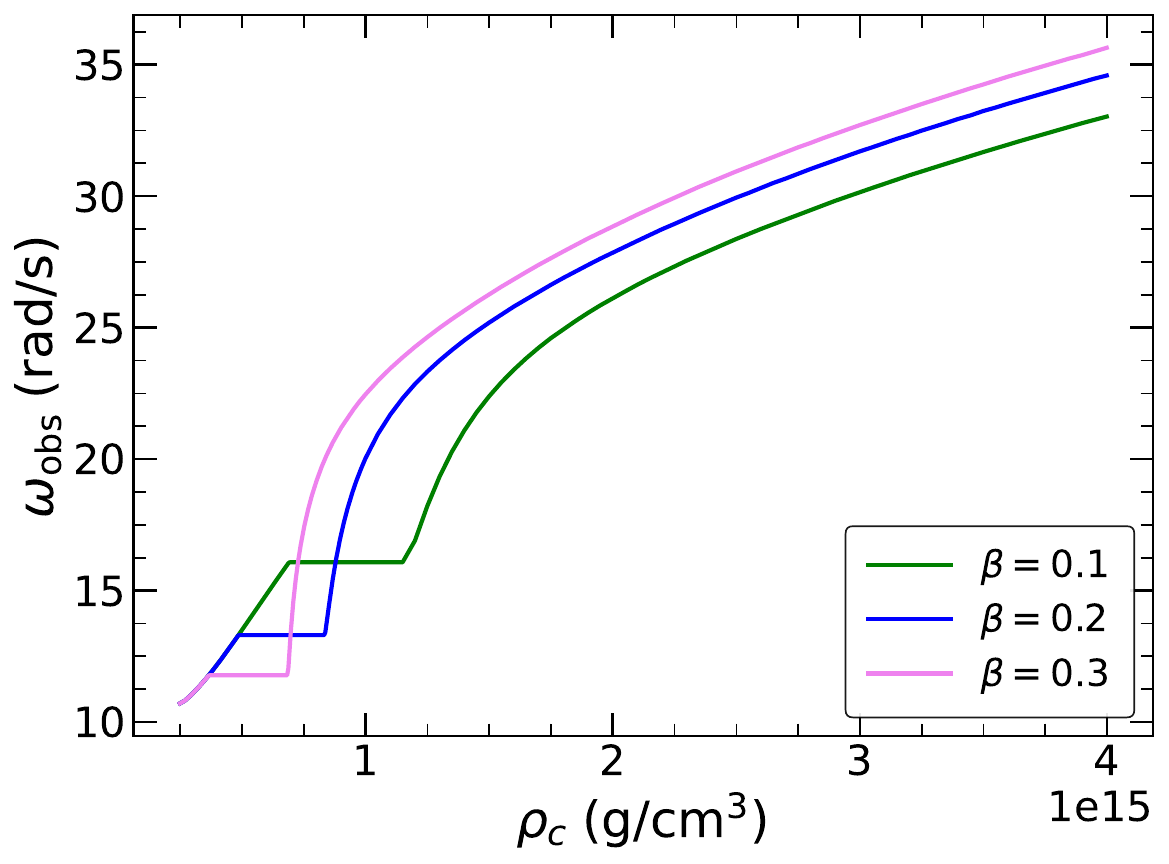}
        \caption{}
        \label{fig:fsu2r_wrhoc_c}
    \end{subfigure}
    \caption{Observed angular frequency as a function of central density of HS sequences obtained with the FSU2R hadronic sector for (a) varying $B_{as}$, (b) varying $\Delta B$, and (c) varying $\beta$, while keeping the remaining parameters fixed as in the main text.}
    \label{fig:fsu2r_wrhoc}
\end{figure}

\begin{figure}[H]
    \centering
    \begin{subfigure}{0.33\textwidth}
        \centering
        \includegraphics[width=\textwidth]{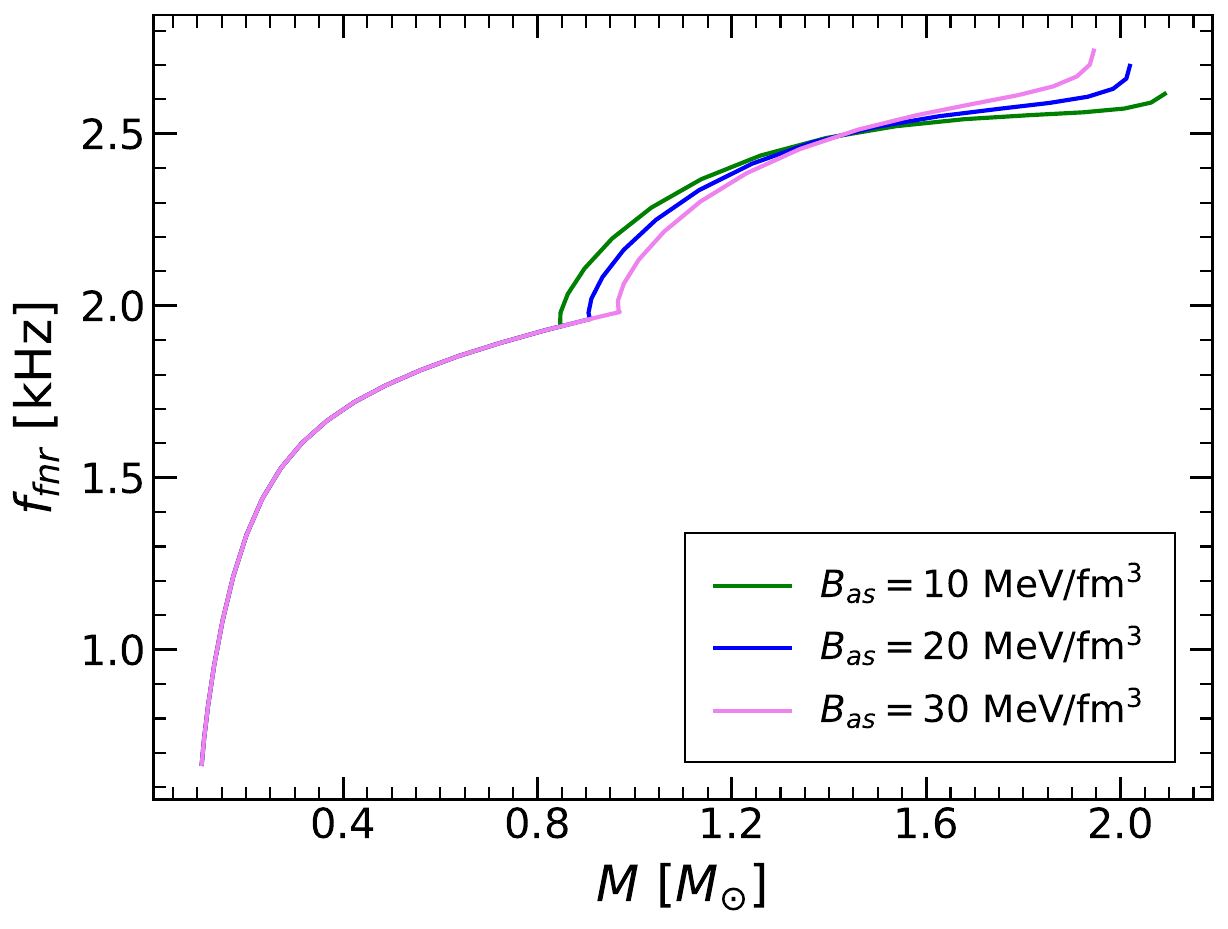}
        \caption{}
        \label{fig:fsu2r_fnr_a}
    \end{subfigure}\hfill
    \begin{subfigure}{0.33\textwidth}
        \centering
        \includegraphics[width=\textwidth]{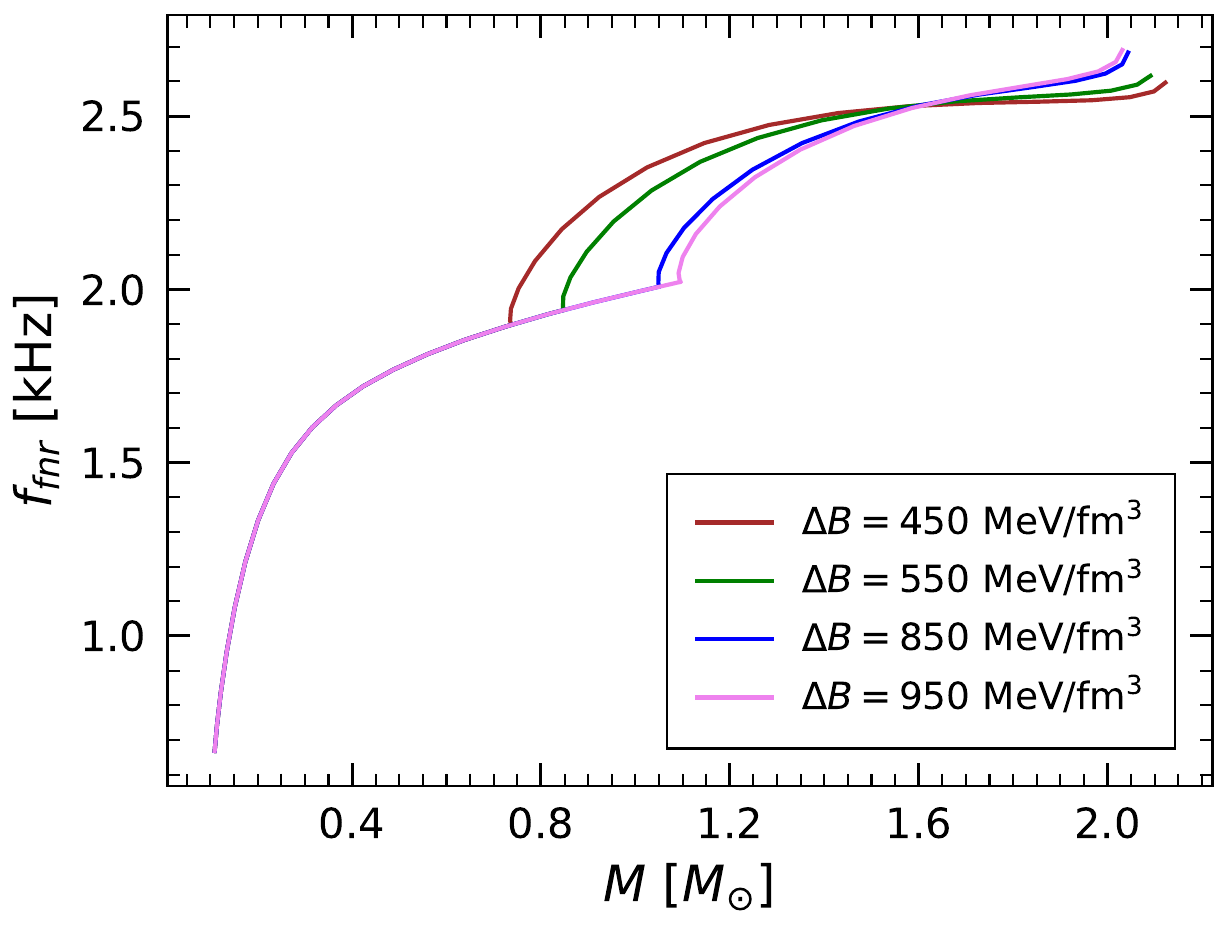}
        \caption{}
        \label{fig:fsu2r_fnr_b}
    \end{subfigure}\hfill
    \begin{subfigure}{0.33\textwidth}
        \centering
        \includegraphics[width=\textwidth]{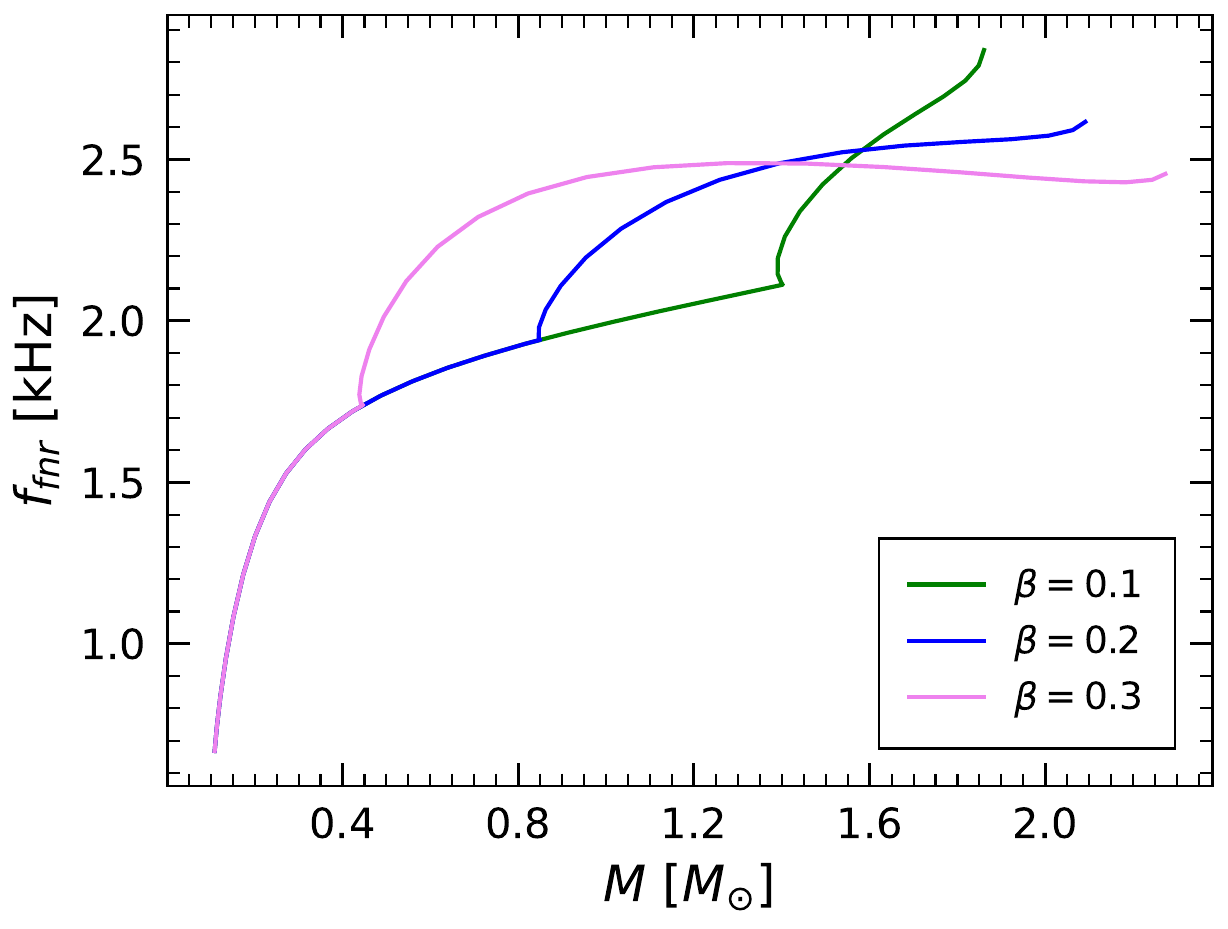}
        \caption{}
        \label{fig:fsu2r_fnr_c}
    \end{subfigure}
    \caption{Fundamental non-radial ($f$-mode) frequency as a function of mass of HS sequences obtained wih the FSU2R hadronic sector for (a) varying $B_{as}$, (b) varying $\Delta B$, and (c) varying $\beta$.}
    \label{fig:fsu2r_fnr}
\end{figure}

\begin{figure}[H]
    \centering
    \begin{subfigure}{0.33\textwidth}
        \centering
        \includegraphics[width=\textwidth]{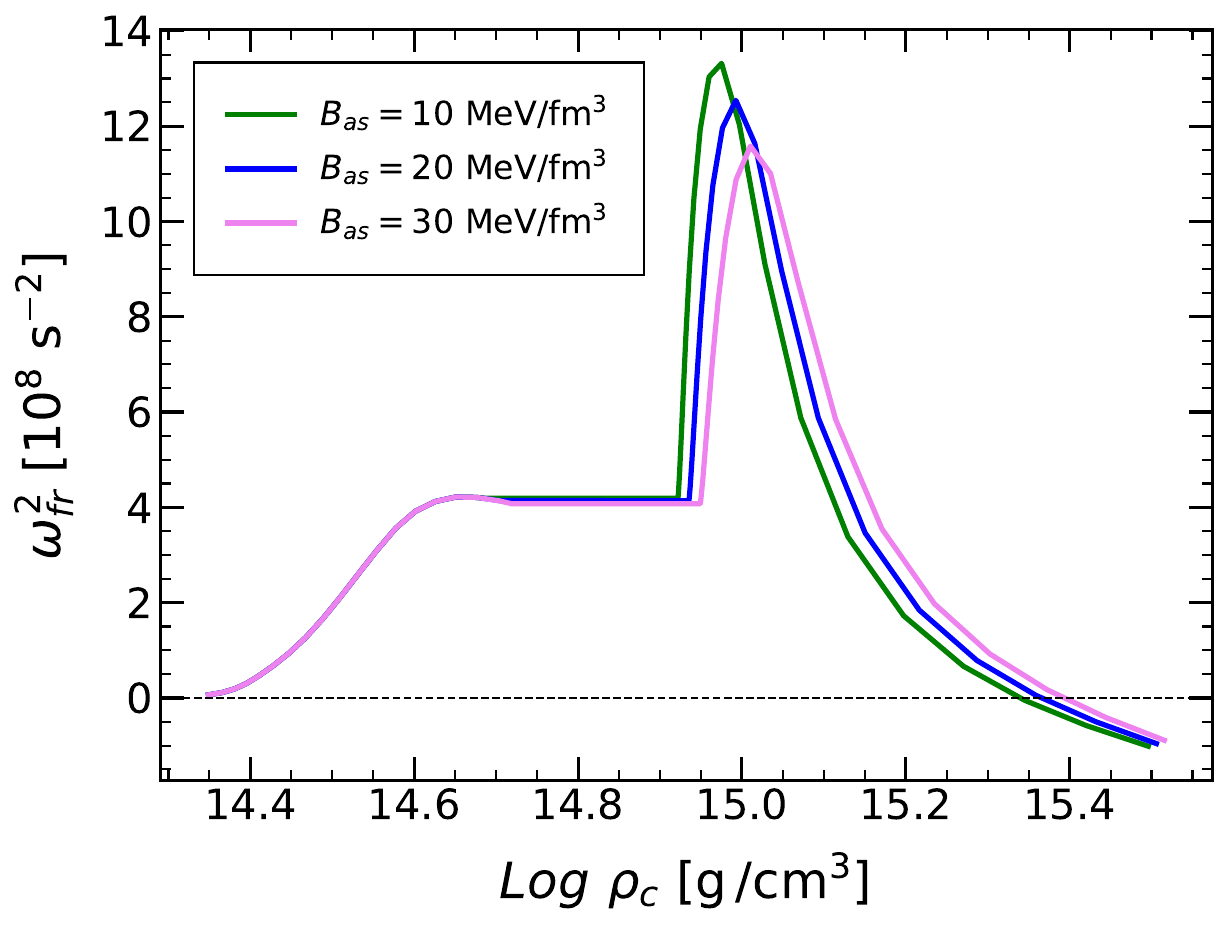}
        \caption{}
        \label{fig:fsu2r_radial_w2_a}
    \end{subfigure}\hfill
    \begin{subfigure}{0.33\textwidth}
        \centering
        \includegraphics[width=\textwidth]{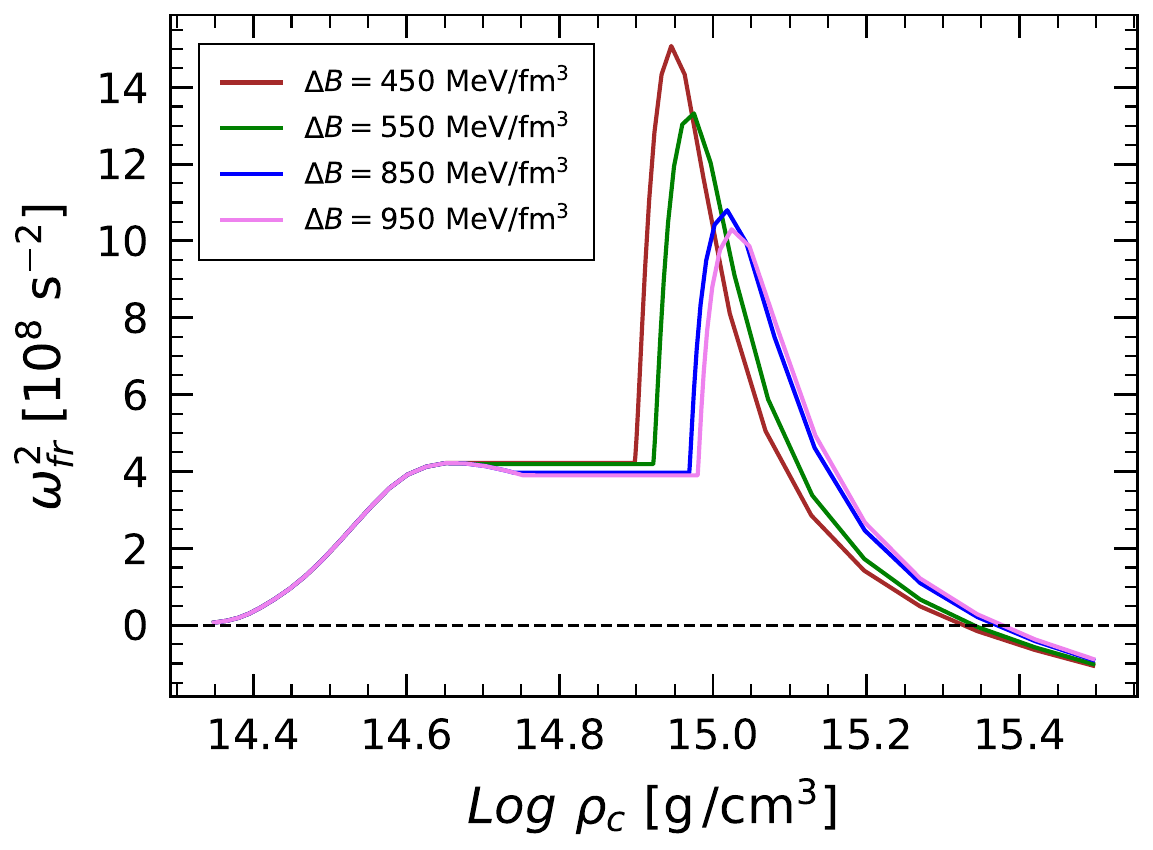}
        \caption{}
        \label{fig:fsu2r_radial_w2_b}
    \end{subfigure}\hfill
    \begin{subfigure}{0.33\textwidth}
        \centering
        \includegraphics[width=\textwidth]{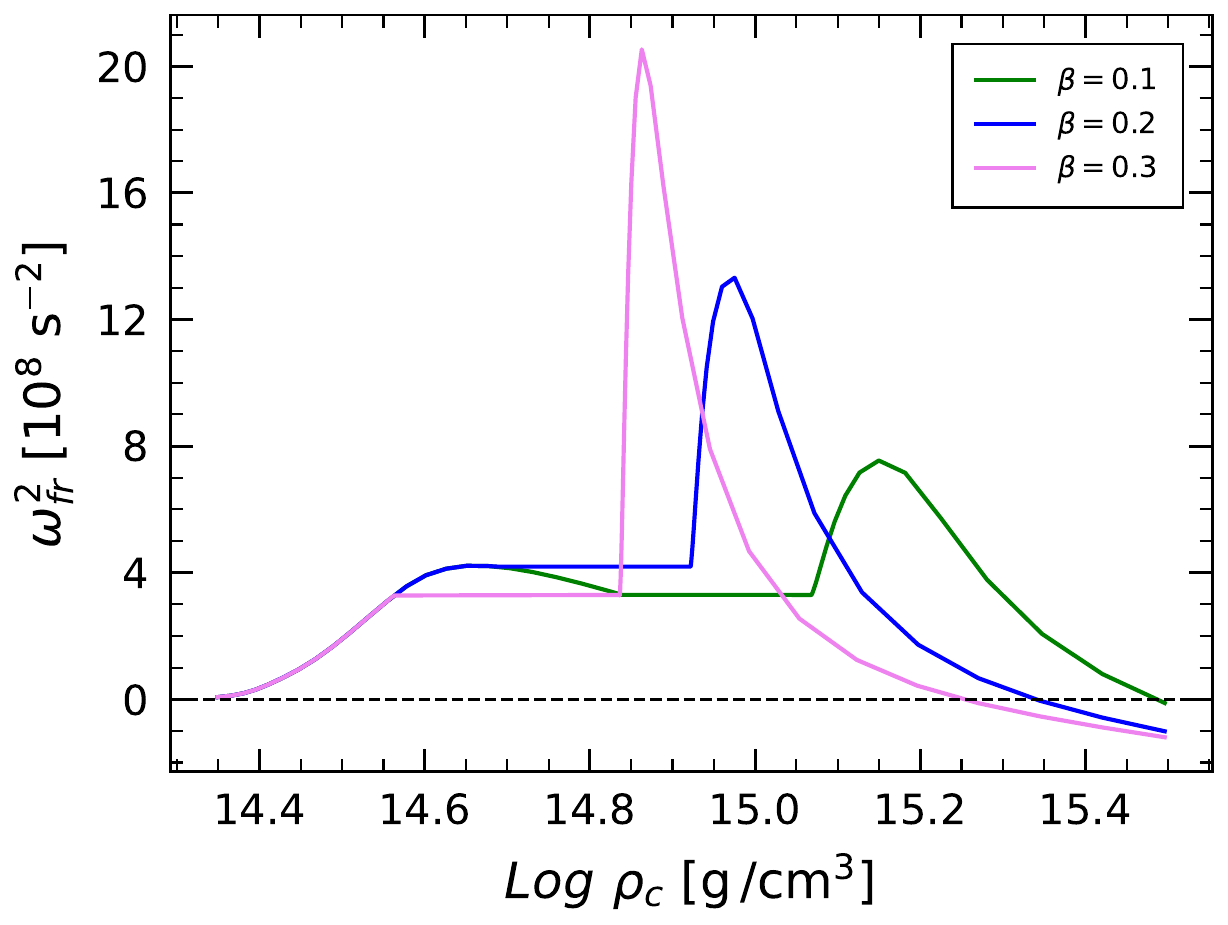}
        \caption{}
        \label{fig:fsu2r_radial_w2_c}
    \end{subfigure}
    \caption{Squared fundamental radial-mode frequency $\omega_{fr}^2$ as a function of central density of HS sequences obtained with FSU2R hadronic sector for (a) varying $B_{as}$, (b) varying $\Delta B$, and (c) varying $\beta$.}
    \label{fig:fsu2r_radial_w2}
\end{figure}

\begin{figure}[H]
    \centering
    \begin{subfigure}{0.33\textwidth}
        \centering
        \includegraphics[width=\textwidth]{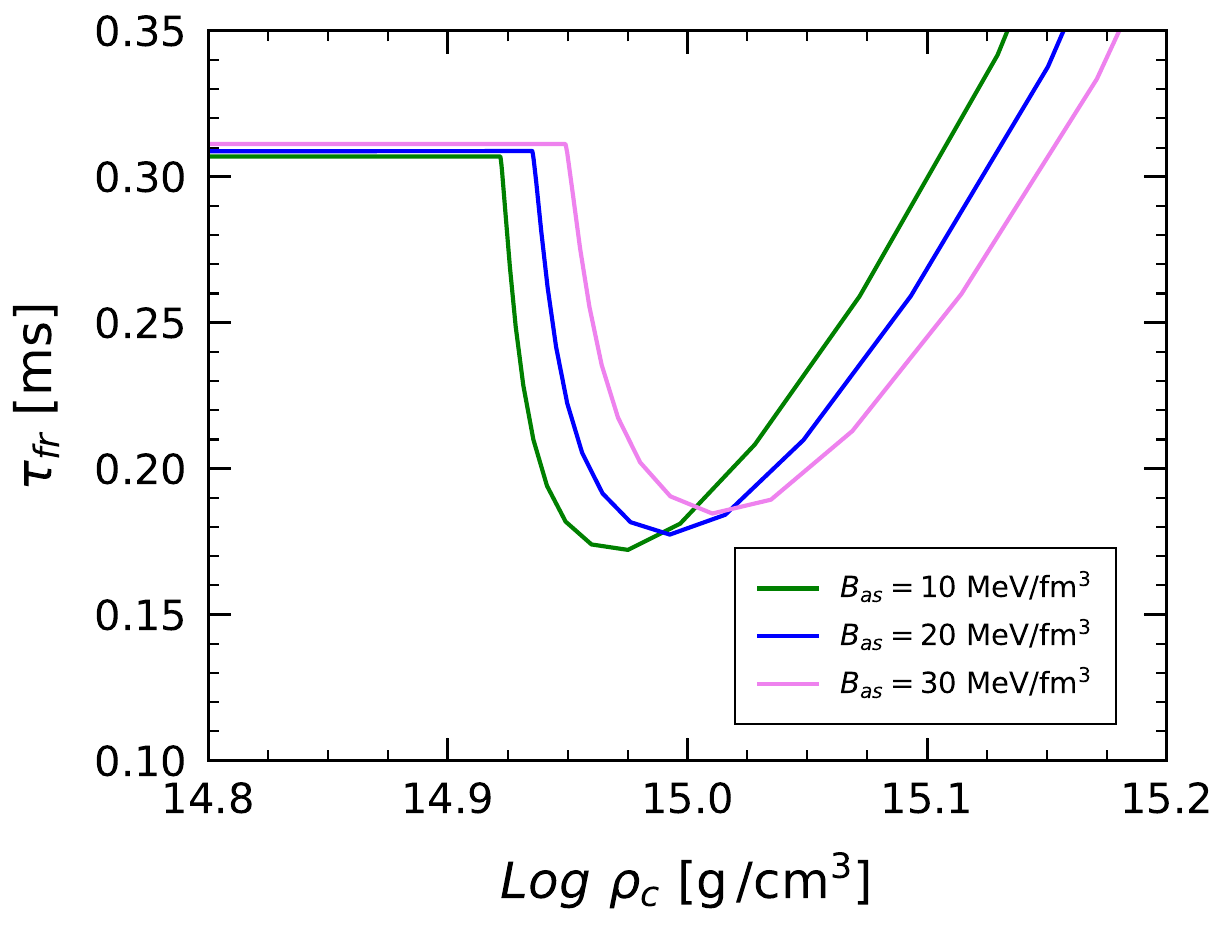}
        \caption{}
        \label{fig:fsu2r_radial_tau_a}
    \end{subfigure}\hfill
    \begin{subfigure}{0.33\textwidth}
        \centering
        \includegraphics[width=\textwidth]{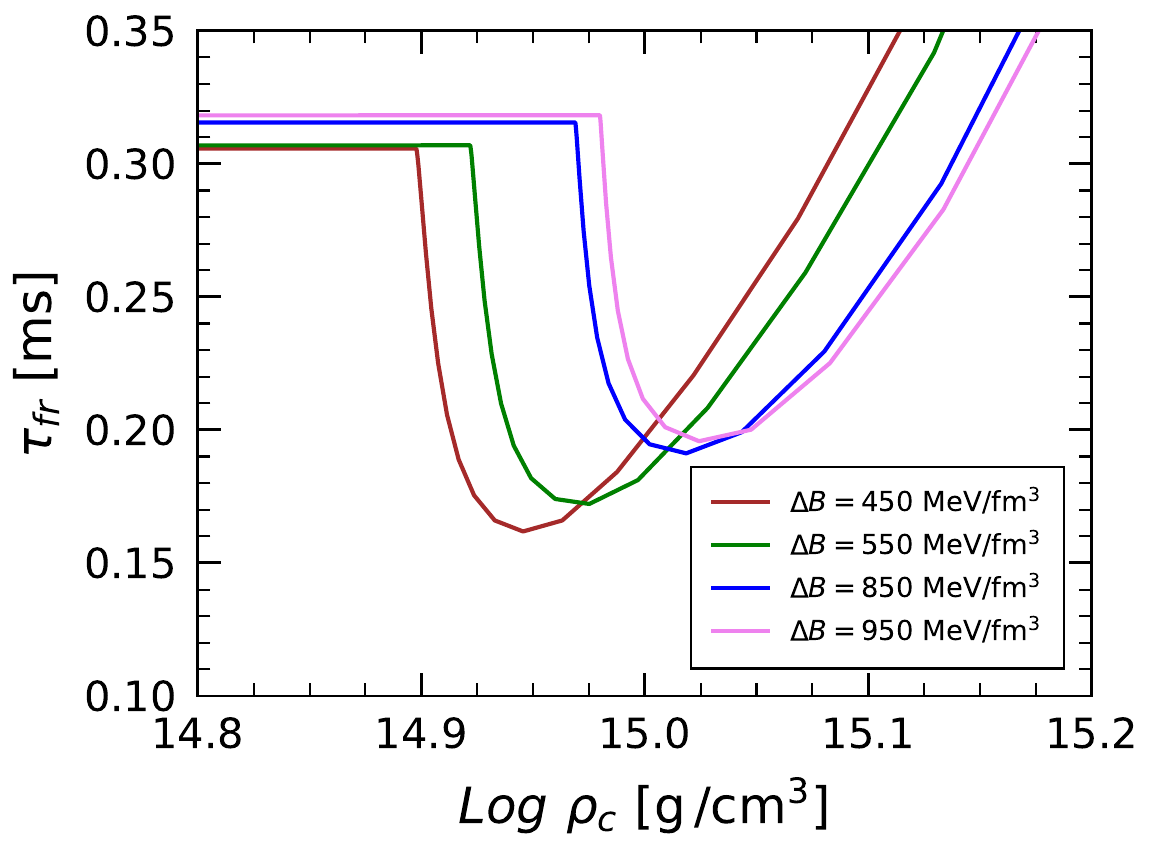}
        \caption{}
        \label{fig:fsu2r_radial_tau_b}
    \end{subfigure}\hfill
    \begin{subfigure}{0.33\textwidth}
        \centering
        \includegraphics[width=\textwidth]{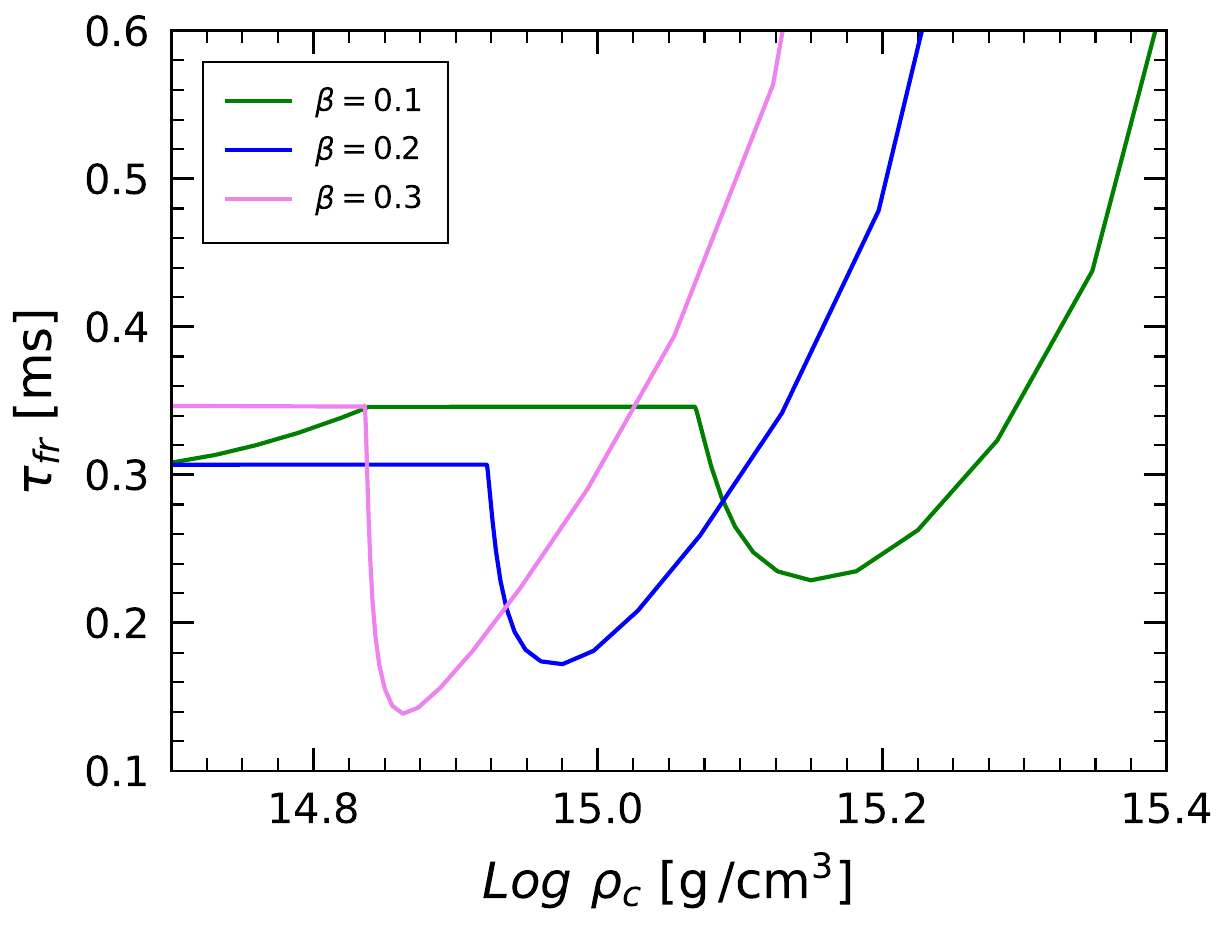}
        \caption{}
        \label{fig:fsu2r_radial_tau_c}
    \end{subfigure}
    \caption{Fundamental radial-mode period $\tau_{fr}$ as a function of central density of HS sequences obtained with FSU2R hadronic sector for (a) varying $B_{as}$, (b) varying $\Delta B$, and (c) varying $\beta$.}
    \label{fig:fsu2r_radial_tau}
\end{figure}

Figures~\ref{fig:fsu2r_eos}--\ref{fig:fsu2r_radial_tau} summarize the static, rotational, and oscillation properties obtained with FSU2R. 

\end{appendices}



\end{document}